%% file: PM_Fund_Style_Methods.tex
\documentclass[english]{article}

\usepackage[T1]{fontenc}
\usepackage[utf8]{inputenc} 
\usepackage{lmodern}
\usepackage{xcolor}
\definecolor{HermesOrange}{HTML}{F37021}
\usepackage{microtype}
\usepackage{subcaption}
\usepackage[english]{babel}
\usepackage{algorithm}

\usepackage[left=0.55in,right=0.55in,top=0.4in,bottom=0.5in,includeheadfoot]{geometry}

\usepackage{graphicx}
\usepackage{float}
\usepackage{booktabs}
\usepackage{multirow}
\usepackage{siunitx}
\usepackage{longtable}
\usepackage{amsmath,amssymb}
\usepackage{amsthm}

\theoremstyle{remark}

\theoremstyle{definition}

\theoremstyle{lemma}

\theoremstyle{corollary}

\theoremstyle{proposition}

\usepackage[numbers,sort&compress]{natbib}
\usepackage[hidelinks]{hyperref}

\title{Similar Returns, Similar Holdings?\\
A Partial Membership Approach to Comparing Mutual Funds}
\author{
Sonya Lakhani\\
  \textit{Department of Financial Management, University of Pretoria}\\
  \texttt{sonya.lakhani@up.ac.za}\\[20pt]
  Jared N. Lakhani\\
  \texttt{jaredlakhani@gmail.com}
}
\date{} 
\begin{document}

\maketitle

\begin{abstract}
Can a fund's past returns identify which other funds have similar holdings? We study 326
U.S.\ mutual fund portfolios from 34 fund families. A partial membership (PM) model
estimates latent profiles from monthly fund returns and represents each fund by its
membership weights on those profiles. We rank candidate peers by the overlap of their
membership weights and evaluate the rankings against subsequently disclosed holdings.
For fund families held out when estimating the profiles, PM correctly orders
68.4-71.4\% of peer comparisons by size-and-industry holdings overlap, compared with
63.7-66.0\% for long-only Sharpe style weights. Among returns-based measures, PM also
gives the most accurate ordering at the security level, and the peers it ranks least
similar have the lowest subsequent overlap. Adding PM similarity to five conventional
returns-based measures in a linear regression reduces root mean squared error for both
overlap measures in all three held-out quarters. The results support using PM to compare
funds when return histories are available but comparable holdings are not.
\end{abstract}

\section*{Introduction}

Assessing how similar two funds' investments are is a recurring problem
in asset management. Style groupings are widely used as a basis for
evaluating fund managers \citep{BrownGoetzmann1997}, and allocators
combining several funds seek managers whose positions do not duplicate
one another, since common holdings raise the correlation between funds
and reduce the benefits of diversifying across them
\citep{EltonGruberGreen2007}. Common holdings also indicate how far
funds crowd into the same stocks \citep{ArtigaGonzalezEtAl2024}.
The literature offers two routes to characterising a fund for such
comparisons. Holdings-based analysis describes a fund by the attributes
of the securities it owns, such as company size, book-to-market and
past stock returns \citep{DanielEtAl1997,ChanChenLakonishok2002}.
Returns-based style analysis infers comparable exposures from the
covariation of fund returns with a set of benchmark indices
\citep{Sharpe1992}. The two approaches often give similar conclusions
about style \citep{ChanChenLakonishok2002}, but estimated styles can
differ from the categories and benchmarks used to describe funds
\citep{DiBartolomeoWitkowski1997,Sensoy2009}. Similar returns may
indicate similar holdings, but they do not guarantee them. Two funds
may covary strongly because they own the same securities, or because
they own different securities exposed to common shocks.\\

Where contemporaneous holdings are observable for both funds, portfolio
similarity can be measured directly, by summing the smaller of the two
funds' weights in each security \citep{ArtigaGonzalezEtAl2024}.
For long-only portfolios whose weights each sum to one, this overlap
equals one minus Active Share when one portfolio serves as the other's
benchmark \citep{CremersPetajisto2009,Cremers2017}. In many settings
of practical interest, however, such holdings are unavailable or dated.
U.S.\ advisers report separately managed accounts only in aggregate,
by asset type \citep{SECFormADVGuide}, and hedge fund managers can seek
to delay disclosure of some equity positions \citep{AgarwalEtAl2013}.
UCITS funds must publish portfolio reports only twice a year
\citep{EUUCITS2009}. Even for U.S.\ mutual funds, public Form N-PORT
holdings covered only fiscal quarter-ends during our study period and
could be filed up to 60 days later
\citep{SEC2019NPORTTiming,SEC2025NPORTDelay}, and such snapshots miss
trades between reporting dates \citep{KacperczykSialmZheng2008}.
Returns, by contrast, are typically observed monthly and do not require
position-level disclosure. This raises the question of how much of the
similarity between two funds' portfolios can be recovered from their
returns alone.\\

The standard returns-based approach is Sharpe's~\citep{Sharpe1992}
style analysis, which projects fund returns onto a fixed set of
benchmark indices subject to long-only and budget constraints.
The resulting weights have been used to benchmark performance
\citep{Sharpe1992} and to form peer groups of hedge funds for
performance evaluation \citep{AmencCurtisMartellini2003}, and
\citet{FungHsieh1997} extend the approach to dynamic trading strategies.
For internationally diversified mutual funds, however,
\citet{TerHorstEtAl2004} find that returns-based style analysis is less
suitable than holdings-based analysis for predicting future portfolio
holdings, although it better predicts future returns. They suggest
that the gap between estimated exposures and reported holdings is more
likely to reflect correlations between the benchmark indices than the
betas of the stocks held. Correlated benchmarks also make the estimated
loadings imprecise, and the long-only constraint sets many of them to
zero \citep{BrownGoetzmann1997}. When two benchmarks move almost
identically, either fits a fund's returns about equally well, so two
funds with similar holdings may load on different benchmarks.
Their weights can then overlap little even though their portfolios
are alike.\\

\citet{BrownGoetzmann1997} estimate styles directly from mutual fund
returns and identify distinct groups even among funds classified as
growth funds. In their sample, groups formed directly on returns
explain about one-third of the cross-sectional variation in subsequent
fund returns, compared with about 8\% for groups formed on Sharpe
weights. Their method, however, assigns each fund to a single style
within a given estimation window, and they note that funds at the
margin between two styles can be difficult to allocate to either.
We relax this restriction with a partial membership (PM) model,
following \citet{HellerEtAl2008} and \citet{SeriEtAl2025}.
The model estimates $K$ latent return profiles, each a monthly return
pattern common to all funds, and approximates each fund's returns by
a weighted average of these profiles. The membership weights are
specific to each fund, are non-negative, sum to one and follow a scaled
Dirichlet distribution. A fund may therefore load on several styles
simultaneously. The model nests Sharpe's style analysis: fixing the
profiles at the centred benchmark returns and estimating the
memberships by constrained maximum likelihood recovers Sharpe's weights
exactly (Section~\ref{subsec:pmfund-comparison}). We measure the
similarity of two funds by the overlap of their membership weights,
computed within each posterior draw and averaged across draws, so that
estimation uncertainty carries through to the similarity score.\\

We divide the sample by fund family. The development sample contains
148 portfolios from 16 families, of which 145 and 144 have complete
return histories at our two decision dates. We use these funds to
estimate the latent profiles and the distribution of membership
weights, and first evaluate the similarity scores among them.
The held-out sample contains 178 portfolios from 18 other families,
of which 173 and 155 have complete return histories. These families
play no part in estimating the profiles. We estimate each held-out
fund's membership weights from its own past returns, taking the
development profiles as given. This design tests whether profiles
learned from one set of management companies can be used to compare
funds run by others.\\

We evaluate each returns-based measure against the funds' later
holdings, as reported on Form N-PORT. Because stock-level overlap
does not recognise that different stocks can be close substitutes
\citep{ArtigaGonzalezEtAl2024}, we measure holdings similarity in
two ways. The first groups each fund's stocks by company size and
industry, and credits two funds for investing in the same kinds of
companies, even if they hold different stocks. The second credits
them only for holding the same stocks.\\

We select peers in December 2024 and December 2025, and evaluate the
first selection against holdings in the first two quarters of 2025
and the second against holdings in the first quarter of 2026.
Among held-out families, PM orders peers more accurately than Sharpe's
style weights and historical return correlation in every quarter under
both definitions of holdings overlap. PM also gives the highest
average subsequent overlap among the returns-based measures for
shortlists of five and ten peers. For shortlists of three, return
correlation gives the highest overlap in four of the six comparisons.\\

The choice of measure also matters when the objective is to find a
fund with different holdings. In 2026~Q1, the least similar held-out
peers selected by PM had an average size-and-industry overlap of
9.76\% with their focal funds, compared with 14.13\% for those selected
by long-only Sharpe. PM's least similar peers also had the lowest
average exact-stock overlap among the returns-based measures.
Low overlap is not, however, the same as diversification. In the
held-out sample, two-fund portfolios formed with PM's least similar
peers are more concentrated than those formed using return correlation
(Appendix~\ref{app:peer-concentration}).\\

We then ask whether similarity scores can forecast the amount of
overlap, and not only its ranking. This question arises when returns
are available for many funds but usable historical holdings for only
some of them. We use the returns to learn the latent profiles and the
available holdings to estimate how the similarity scores relate to
overlap. We evaluate the forecasts for the fund pairs used to fit the
regression, for other development funds and for held-out families.
Adding PM similarity to five conventional returns-based measures
lowers root mean squared error under ordinary least squares for both
overlap measures in all three groups and all three quarters.
The gain depends on the regression specification, however.
Under a spline specification, adding PM raises the error for held-out
size-and-industry overlap in 2026~Q1. For the same overlap measure in
both 2025 quarters, PM similarity alone gives a lower error than the
linear model that combines all six measures.\\

Earlier public holdings provide a practical benchmark. Where usable
reports are available for both funds, their previously reported overlap
gives substantially more accurate rankings and forecasts than any
returns-based measure. The practical case for PM therefore rests on
comparisons where return histories are available and comparable
holdings are not. U.S.\ mutual funds allow us to assess that case,
because their later disclosures reveal how similar the portfolios
were.\\

Sections~\ref{sec:pmfund-models} and~\ref{sec:pmfund-estimation}
describe the models and their estimation.
Section~\ref{sec:data-study-design} presents the data and study
design, including the information available at each decision date.
Section~\ref{sec:pmfund-results} evaluates the peer rankings and
selections. Section~\ref{sec:holdings-overlap-prediction} evaluates
forecasts of the amount of holdings overlap. The final section
concludes.

\section{Fund Style Models}
\label{sec:pmfund-models}
Both models describe how a fund's returns move from month
to month. In Sharpe's model, the weights refer to benchmark
return series chosen in advance. In PM, the membership
weights refer to latent return patterns estimated from the funds.
We will compare two funds by looking at what their weights
have in common.\\

Let $r_{ij}$ be the monthly total return of fund $i$ in
month $j$, measured in percentage points. We observe $N$
funds over the same $J$ months. For each fund, we subtract
its own average return over the window. The resulting
$N\times J$ matrix $\boldsymbol Z$ has entries
\begin{equation}
    z_{ij}=r_{ij}-\bar r_i,
    \qquad
    \bar r_i=\frac{1}{J}\sum_{j=1}^{J}r_{ij}.
    \nonumber
\end{equation}
This lets us compare the month-to-month movements of the funds. We use the
same centring when comparing partial membership (PM) with Sharpe's
returns-based style analysis. 

\subsection{Scaled Dirichlet partial membership model}
\label{subsec:pmfund-sd}
Suppose that the population is characterised by \(K\) latent profiles. Rather than assigning each observation exclusively to a single latent profile, a partial membership model associates fund \(i\) with a vector of continuous membership weights,
\[
\boldsymbol{\tau}_i
=
(\tau_{i1},\ldots,\tau_{iK})^{\top},
\]
where $\tau_{ik}>0$ with $
\sum_{k=1}^{K}\tau_{ik}=1$.\\

Thus, \(\boldsymbol{\tau}_i\) lies on the \((K-1)\)-dimensional simplex: $\Delta_{K-1}=\left\{\boldsymbol{\tau}\in[0,1]^K:
    \sum_{k=1}^{K}\tau_k=1\right\}$, with \(\tau_{ik}\) representing the degree to which fund \(i\) exhibits the characteristics of latent profile \(k\). Unlike a conventional finite mixture model, in which each fund is associated with a single latent component, the partial membership model allows a fund to simultaneously exhibit characteristics associated with several latent profiles.\\

To model the distribution of the latent partial membership vectors, it is proposed that
\[
\boldsymbol{\tau}_i
\sim
\operatorname{ScaledDirichlet}_{K}
(\mathbf{a},\boldsymbol{\rho}),
\]
where $\mathbf{a}
=
(a_1,\ldots,a_K)^{\top}$, with $
a_k>0$, is the vector of shape parameters and $\boldsymbol\rho=(\rho_1,\ldots,\rho_K)^\top$, with $\rho_k>0$,  is the vector
of positive relative scale parameters. We fix $\rho_K=1$, leaving
$K-1$ freely estimated scales. \\

We can draw from this distribution in two steps \citep{NgTianTang2011}.
First draw an ordinary Dirichlet vector. Then multiply its components by
their scales and divide by their sum,
\begin{equation}
    \boldsymbol U_i\sim\operatorname{Dirichlet}_{K}(\boldsymbol a),
    \qquad
    \tau_{ik}=\frac{\rho_k U_{ik}}{\sum_{h=1}^{K}\rho_h U_{ih}},
    \qquad k=1,\ldots,K.
    \label{eq:pmfund-sd-transform}
\end{equation}
The shapes determine the distribution of the initial weights. The scales
reweight the components before normalisation. For a given $\boldsymbol U_i$,
increasing $\rho_k$ increases the share assigned to profile $k$ when the
other scales are held fixed. Multiplying every scale by the same positive
constant leaves the weights unchanged, so we fix $\rho_K=1$. Setting all
scales to one gives the ordinary Dirichlet model.

\subsection{Conditional model for returns}

For each fund, we subtract its average monthly return over the
estimation window from each of its monthly returns. We model these
centred returns using $K$ latent profiles. Each profile is
characterised by a latent return pattern, and each fund combines these
patterns using its own membership weights.\\

For profile $k$, let $\lambda_{kj}$ be the mean centred return
in month $j$ for a hypothetical fund with all its weight on that
profile,
\[
\lambda_{kj}\in\mathbb{R},
\qquad
k=1,\ldots,K,
\qquad
j=1,\ldots,J.
\]
The vector
$\boldsymbol{\lambda}_k=(\lambda_{k1},\ldots,\lambda_{kJ})^\top$
collects these means across the $J$ months. We call
$\boldsymbol{\lambda}_k$ the latent return pattern associated with
profile $k$. If a fund puts all its
weight on profile $k$, its expected centred return in month $j$ is
$\lambda_{kj}$. For example, $\lambda_{kj}=2$ means that the fund's
expected return that month is two percentage points above its
average over the estimation window. In this study, we estimate the latent return patterns solely from
the observed fund returns and impose
$\sum_{j=1}^{J}\lambda_{kj}=0$ for each profile\footnote{
Each fund's own membership weights stay constant across months.
Combining return patterns whose entries average zero therefore
gives fitted monthly returns that also average zero.}.\\

Conditional on the partial membership vector $\boldsymbol{\tau}_i$
and the $K$ return patterns
$\boldsymbol{\lambda}_1,\ldots,\boldsymbol{\lambda}_K$,
the expected centred return for fund $i$ in month $j$ is a
weighted average of the profile-specific mean centred returns
for that month,
\begin{equation}
\mu_{ij}
=
\sum_{k=1}^{K}\tau_{ik}\lambda_{kj}.
\nonumber
\end{equation}

Let $\boldsymbol z_i=(z_{i1},\ldots,z_{iJ})^\top$ collect the
observed centred returns for fund $i$, and let
$\boldsymbol\mu_i=(\mu_{i1},\ldots,\mu_{iJ})^\top$ collect its
fitted centred returns. Write $\boldsymbol\Lambda$ for the
$K\times J$ matrix whose $k^{th}$ row is
$\boldsymbol\lambda_k^\top$. Let $q_i=1/\sigma_i^2$ be the
residual precision for fund $i$. A lower precision allows larger
differences between its observed and fitted returns.\\

Both $\boldsymbol z_i$ and $\boldsymbol\mu_i$ sum to zero over
the $J$ months. Their $J$ differences therefore also sum to
zero: once $J-1$ differences are known, the remaining difference
is determined. To account for this, we use the matrix
$\boldsymbol B$ described in Section~\ref{subsec:pmfund-constraint}
to express the centred returns in $J-1$ coordinates. We assume
\[
\boldsymbol B^\top\boldsymbol z_i
\mid \boldsymbol\tau_i,\boldsymbol\Lambda,q_i
\sim
\mathcal N_{J-1}\!\left(
    \boldsymbol B^\top\boldsymbol\mu_i,\,
    q_i^{-1}\boldsymbol I_{J-1}
\right).
\]
Under this model, the $J-1$ coordinates are conditionally
independent given $\boldsymbol\tau_i$, $\boldsymbol\Lambda$ and
$q_i$. The original $J$ monthly values remain linked by the
zero-sum constraint.\\

Because the transformation preserves the sum of squared
differences, we can write fund $i$'s likelihood directly in
terms of its monthly returns:
\begin{equation}
    f_i(\boldsymbol\tau_i,\boldsymbol\Lambda,q_i
        \mid\boldsymbol z_i)
    =
    \left(\frac{q_i}{2\pi}\right)^{(J-1)/2}
    \exp\!\left\{
        -\frac{q_i}{2}
        \sum_{j=1}^{J}(z_{ij}-\mu_{ij})^2
    \right\}.
    \nonumber
\end{equation}
All $J$ months contribute to the sum of squared differences.\\

Let $\boldsymbol q=(q_1,\ldots,q_N)^\top$ and
$\boldsymbol\theta=(\boldsymbol a,\boldsymbol\rho,\boldsymbol\Lambda,
\boldsymbol q)$. The joint contribution of the returns and memberships
for fund $i$ is
\begin{equation}
    f_i(\boldsymbol z_i,\boldsymbol{\tau}_i\mid\boldsymbol\theta)
    =
    f_i(\boldsymbol z_i\mid\boldsymbol{\tau}_i,\boldsymbol\Lambda,q_i)
    f_{\mathrm{SD}}(\boldsymbol{\tau}_i\mid\boldsymbol a,\boldsymbol\rho).
    \nonumber
\end{equation}

Conditional on $\boldsymbol\theta$, we assume that the pairs
$(\boldsymbol z_i,\boldsymbol{\tau}_i)$ are independent across funds.
Let $\boldsymbol\tau_{1:N}$ denote all membership vectors and
$\boldsymbol z_{1:N}$ all observed return vectors. The posterior
under the model is
\begin{equation}
    p(\boldsymbol\theta,\boldsymbol\tau_{1:N}\mid\boldsymbol z_{1:N})
    \propto
    p(\boldsymbol\theta)
    \prod_{i=1}^{N}
    f_i(\boldsymbol z_i,\boldsymbol{\tau}_i\mid\boldsymbol\theta).
    \label{eq:pmfund-joint-all}
\end{equation}
The prior $p(\boldsymbol\theta)$ includes the independent priors
for the fund-specific precisions $q_i$, which we estimate along
with the other unknowns.

\subsection{Sharpe's returns-based style analysis}
\label{subsec:pmfund-sharpe}

Sharpe estimates a fund's style by finding a combination of benchmark
returns that moves with the fund \citep{Sharpe1992}. Let $f_{\ell j}$
be the return on benchmark $\ell$ in month $j$ for $\ell=1,\ldots,L$.
In our application, the benchmarks are ETFs. The return on the fitted
benchmark portfolio in month $j$ is $\sum_{\ell=1}^{L}w_{i\ell}f_{\ell j}$.
For example, a weight of $0.6$ on a growth ETF means that the ETF makes up
60\% of the fitted benchmark portfolio. This describes the fund's return
exposure during the estimation window.\\

We use nonnegative weights that sum to one. Sharpe chooses the weights
to minimise the sample variance of the difference between the fund's
return and the benchmark portfolio return,
\begin{equation}
    \widehat{\boldsymbol w}_i =
    \operatorname*{arg\,min}_{\boldsymbol w\in\Delta_{L-1}}
    \widehat{\operatorname{Var}}_{j=1,\ldots,J}\!
    \left(r_{ij}-\sum_{\ell=1}^{L}w_\ell f_{\ell j}\right).
    \nonumber
\end{equation}
Write $\bar f_\ell=J^{-1}\sum_{j=1}^{J}f_{\ell j}$ and
$\tilde f_{\ell j}=f_{\ell j}-\bar f_\ell$.
Calculating the sample variance centres the tracking differences,
giving
\[
\widehat{\operatorname{Var}}_{j=1,\ldots,J}
\left(r_{ij}-\sum_{\ell=1}^{L}w_\ell f_{\ell j}\right)
=
\frac{1}{J-1}\sum_{j=1}^{J}
\left(z_{ij}-\sum_{\ell=1}^{L}w_\ell\tilde f_{\ell j}\right)^2,
\]
where $z_{ij}=r_{ij}-\bar r_i$ is the centred fund return.
The positive constant $1/(J-1)$ does not affect the minimising
weights, so the problem becomes
\begin{equation}
    \widehat{\boldsymbol w}_i =
    \operatorname*{arg\,min}_{\boldsymbol w\in\Delta_{L-1}}
    \sum_{j=1}^{J}\left(z_{ij}
        -\sum_{\ell=1}^{L}w_\ell\tilde f_{\ell j}\right)^2.
    \label{eq:pmfund-sharpe-ls}
\end{equation}
This is a constrained least-squares problem. It also gives the same
weights as fitting the raw returns by least squares with a free
intercept. For fixed weights that intercept equals
$\bar r_i-\sum_\ell w_\ell\bar f_\ell$.
\subsection{Partial Membership vs Sharpe}
\label{subsec:pmfund-comparison}

Both methods fit a fund's centred monthly returns by taking a
weighted average of several return series. Each fund has its own
weights, which are non-negative, sum to one, and stay constant
across the estimation window.\\

In Sharpe's method, we choose the benchmark return series before
estimating the weights. The fitted centred return for fund $i$
in month $j$ is
\[
\mu_{ij}^{\mathrm{Sharpe}}
=
\sum_{\ell=1}^{L}w_{i\ell}\tilde f_{\ell j},
\]
where $\tilde f_{\ell j}$ is the centred return of benchmark $\ell$
in month $j$, and $w_{i\ell}$ is fund $i$'s weight on that benchmark.
For example, weights of $0.6$ and $0.4$ combine 60\% of the first
benchmark's centred return with 40\% of the second benchmark's
centred return in every month.\\

In PM, we use the observed fund returns to estimate both the latent
return patterns $\boldsymbol\lambda_k$ and each fund's membership
weights $\boldsymbol\tau_i$. The fitted
centred return is
\[
\mu_{ij}^{\mathrm{PM}}
=
\sum_{k=1}^{K}\tau_{ik}\lambda_{kj},
\]
where $\lambda_{kj}$ is the mean centred return associated with
profile $k$ in month $j$, and $\tau_{ik}$ is fund $i$'s membership
weight on profile $k$. All funds use the same estimated return
patterns, with their own membership weights. \\

We can show the mathematical connection by setting $K=L$ and
fixing each PM latent return pattern $\boldsymbol\lambda_k$ equal to
one of Sharpe's centred benchmark return series. This means setting $\lambda_{kj}=\tilde f_{kj}$.
The PM fitted return then becomes
\[
\mu_{ij}^{\mathrm{PM}}
=
\sum_{\ell=1}^{L}\tau_{i\ell}\tilde f_{\ell j}.
\]
It has exactly the same form as Sharpe's fitted return, with
$\tau_{i\ell}$ taking the place of $w_{i\ell}$.\\

With the return patterns fixed at the centred benchmark series, the Gaussian log-likelihood for fund $i$ is
\begin{equation}
\log L_i
=
C_i-\frac{q_i}{2}
\sum_{j=1}^{J}
\left(
z_{ij}-\sum_{\ell=1}^{L}\tau_{i\ell}\tilde f_{\ell j}
\right)^2,
\nonumber
\end{equation}
where $C_i$ does not depend on the membership weights. For any fixed precision $q_i>0$, suppose that we estimate the
membership weights by maximising the Gaussian likelihood,
subject only to the weights being non-negative and summing to one.
The resulting constrained maximum likelihood estimates
solve exactly the same least-squares problem as Sharpe's weights
in Equation \eqref{eq:pmfund-sharpe-ls}.\\

In our Bayesian PM fit, we estimate the latent return patterns,
membership weights, and other model parameters jointly using MCMC.
The posterior distribution incorporates the Gaussian likelihood, the scaled Dirichlet distribution for the memberships,
and the parameter priors. The PM membership weights can differ from Sharpe's weights because
PM learns the return patterns from the data and uses a prior on the
memberships. To rank peers, we take the two funds' membership
vectors from the same posterior draw and calculate their overlap.
We then average the overlaps across draws. We describe this
calculation for development funds in Section~\ref{subsec:rank_develop}
and for held-out funds in Section~\ref{subsec:membership-overlap}.\\

The interpretation of a weight depends on the series it multiplies.
For example, a weight of $0.6$ on profile $k$ means that
$0.6\lambda_{kj}$ contributes to the fund's fitted centred return
in month $j$. Similarly, a weight of $0.6$ on benchmark $\ell$
means that $0.6\tilde f_{\ell j}$ contributes that month.
The same numerical weight can therefore give different
contributions to the fitted centred return, depending on the
PM return pattern or benchmark series to which it applies.

\section{Estimation}
\label{sec:pmfund-estimation}
To compare funds using PM, we estimate a shared set of latent return patterns and a membership vector for each fund.
We estimate these quantities from the development funds'
returns. Posterior draws also let us account for uncertainty
in the membership weights when calculating similarity
between two funds.

\subsection{Imposing the zero-sum constraint}
\label{subsec:pmfund-constraint}

As stated earlier, we require the entries of each return pattern
$\boldsymbol\lambda_k$ to sum to zero: $\sum_{j=1}^{J}\lambda_{kj}=0$. We impose this constraint
by expressing each return pattern using $J-1$ freely varying
coefficients. Only $J-1$ coefficients are needed because the
zero-sum constraint determines one entry once the others are known.\\

Let $\boldsymbol B$ be a fixed $J\times(J-1)$ matrix whose columns
each sum to zero and are orthonormal. This means that each column
has length one and is perpendicular to the other columns.
Mathematically,
\[
\boldsymbol 1_J^\top\boldsymbol B=\boldsymbol 0^\top,
\qquad
\boldsymbol B^\top\boldsymbol B=\boldsymbol I_{J-1},
\]
where $\boldsymbol 1_J$ is a vector of $J$ ones and
$\boldsymbol I_{J-1}$ is the $(J-1)\times(J-1)$ identity matrix.
Together, these columns provide a basis for all vectors whose
entries sum to zero: every vector whose entries sum to zero can be written as a
weighted sum of these columns.\\

For each profile $k$, we introduce a vector of coefficients
$\boldsymbol\beta_k=(\beta_{k1},\ldots,\beta_{k,J-1})^\top$
and define
\begin{equation}
    \boldsymbol\lambda_k=\boldsymbol B\boldsymbol\beta_k.
 \label{eq:pmfund-profile-basis}
\end{equation}
These coefficients can take any real values and have no
sum-to-one constraint. Every choice of
$\boldsymbol\beta_k$ gives a return pattern satisfying
\[
\sum_{j=1}^{J}\lambda_{kj}
=
\boldsymbol 1_J^\top\boldsymbol B\boldsymbol\beta_k
=
0.
\]
Every zero-sum return pattern can also be represented in this way.\\

We construct $\boldsymbol B$ once and hold it fixed throughout
estimation. At each MCMC draw, we sample the coefficients
$\boldsymbol\beta_k$ and calculate
$\boldsymbol\lambda_k=\boldsymbol B\boldsymbol\beta_k$.
The constraint therefore holds at every draw. 

\subsection{Bayesian estimation}
\label{subsec:pmfund-estimation}

We estimate the model using the posterior distribution in
Equation \eqref{eq:pmfund-joint-all}. Each fund's joint contribution
$f_i(\boldsymbol z_i,\boldsymbol\tau_i\mid\boldsymbol\theta)$
combines the Gaussian likelihood for its centred returns
with the scaled Dirichlet density for its membership vector.
Multiplying these contributions across funds and including the
parameter prior $p(\boldsymbol\theta)$ gives the posterior
distribution, up to a normalising constant.
We use the prior distributions
\[
a_k\sim\operatorname{Gamma}(2,1),
\quad k=1,\ldots,K,
\qquad
\log\rho_k\sim\mathcal N(0,0.75^2),
\quad k=1,\ldots,K-1,
\]
with $\rho_K=1$ fixing the reference scale. For the fund-specific
residual precisions and the profile coefficients, we use
\[
q_i\sim\operatorname{Gamma}(2,2),
\qquad
\beta_{kd}\sim\mathcal N(0,5^2),
\quad d=1,\ldots,J-1.
\]
The Gamma distributions use the shape-rate parameterisation.
We assume that the shape parameters $a_k$, free log-scale parameters
$\log\rho_k$, fund
precisions $q_i$ and profile coefficients $\beta_{kd}$ are mutually independent under the prior.\\

We use Markov chain Monte Carlo (MCMC) to obtain draws from the
posterior distribution in Equation \eqref{eq:pmfund-joint-all}.
During each iteration, we update the latent vectors
$\boldsymbol U_i$, the shape parameters $\boldsymbol a$,
the free log-scale parameters $\log\rho_1,\ldots,\log\rho_{K-1}$,
the profile coefficients $\beta_{kd}$, and the fund precisions $q_i$.
We calculate the membership vectors $\boldsymbol\tau_i$
from the current values of $\boldsymbol U_i$ and
$\boldsymbol\rho$ using the normalisation in Equation \eqref{eq:pmfund-sd-transform}.
We calculate the return patterns $\boldsymbol\lambda_k$
from the profile coefficients using
Equation \eqref{eq:pmfund-profile-basis}.\\

We implement the model in R using NIMBLE
\citep{DeValpineEtAl2017}. We use custom Gibbs samplers to draw
the profile coefficients $\beta_{kd}$ jointly from their Gaussian conditional
posterior distributions and the fund precisions $q_i$ from their
Gamma conditional posterior distributions\footnote{%
Under the Gaussian likelihood and our chosen priors,
the profile coefficients and fund precisions have known
conditional posterior distributions. Let
$\boldsymbol T=(\tau_{ik})$ be the $N\times K$ membership matrix,
$\boldsymbol Q=\operatorname{diag}(q_1,\ldots,q_N)$, and
$\boldsymbol b_d=(\beta_{1d},\ldots,\beta_{Kd})^\top$.
Let $\boldsymbol y_d$ be the vector whose $i$th entry is
$(\boldsymbol B^\top\boldsymbol z_i)_d$.
For each $d=1,\ldots,J-1$,
\[
\boldsymbol b_d\mid\text{rest}
\sim
\mathcal N_K\!\left(
\boldsymbol V\boldsymbol T^\top\boldsymbol Q\boldsymbol y_d,
\boldsymbol V
\right),
\qquad
\boldsymbol V=
\left(
\boldsymbol T^\top\boldsymbol Q\boldsymbol T
+\frac{1}{25}\boldsymbol I_K
\right)^{-1}.
\]
The term $1/25$ comes from the
$\mathcal N(0,5^2)$ prior on each coefficient.
For each fund $i$,
\[
q_i\mid\text{rest}
\sim
\operatorname{Gamma}\!\left(
2+\frac{J-1}{2},
\;
2+\frac12\sum_{j=1}^{J}(z_{ij}-\mu_{ij})^2
\right),
\]
using the shape-rate parameterisation.
Here, ``rest'' means the observed data and the current values
of all remaining unknown quantities. We draw directly from
these distributions using Gibbs sampling.}. For each development fit
used in the peer analysis, we run four chains of 20,000 iterations.
We discard the first 10,000 iterations of each chain and retain
every 50th draw thereafter, giving 200 retained draws per chain
and 800 in total. The profile labels can change order during MCMC. We therefore align the profile labels\footnote{%
Using the retained draw with the highest likelihood as
the reference, we relabel each draw $s$ by $\widehat\pi_s
=
\operatorname*{arg\,min}_{\pi\in\mathcal S_K}
\sum_{k=1}^{K}\sum_{j=1}^{J}
\left(\lambda_{\pi(k)j}^{(s)}
-\lambda_{kj}^{\mathrm{ref}}\right)^2$, where $\mathcal S_K$ contains all permutations of the profile
labels. We reorder the corresponding weights and parameters
accordingly and rescale $\boldsymbol\rho$ to retain $\rho_K=1$.} across retained draws
before calculating posterior means of $\boldsymbol{\theta}$ and the membership weights $\boldsymbol{\tau}_i$.

\section{Data and study design}
\label{sec:data-study-design}
At each decision date, historical returns tell us how similar
two funds look when we choose peers. Their later holdings
reports tell us how much they actually owned in common.
We keep all funds run by the same management company (family) in
the same sample. This lets us test the rankings both within
the development sample and on funds from companies that
played no part in learning the shared latent return patterns.

\subsection{Fund sample and return windows}
\label{subsec:fund-sample}

We start with the June 2022 SEC investment company roster
\citep{SEC2022SeriesClass}.
We select open-end U.S. equity mutual funds with at least USD~100 million
in net assets and at least \(80\%\) of net assets in U.S. common stocks
in their first-quarter 2022 filings. We exclude index, exchange-traded,
variable-insurance, target-date and allocation products identified by
name. Some funds offer several share classes that invest in the same
portfolio. We use the returns of one share class per portfolio
so that each portfolio appears only once in the sample. Among classes with the required 30-month history at the
original December 2022 screening date, we choose the one with the
longest available history and break ties by SEC class identifier.
We retain up to 12 portfolios per family. If more than 12 qualify,
we order them using a fixed hash of their SEC portfolio identifiers
and keep the first 12. We use the same approach with family names
to divide whole families into development and test samples. \\

The sample contains 326 portfolios from 34 fund families.
The development sample contains 148 portfolios from 16 families,
and the held-out sample contains 178 portfolios from 18 families.
Each family stays in the same sample at both decision dates.
Table~\ref{tab:fund-roster} in Appendix~\ref{app:fund-roster}
lists the portfolios by fund family and identifies each portfolio
by the ticker of its selected share class. The development
families supply the returns used to learn the PM profiles and select
their number $K$. For each posterior draw, we hold the learned profiles and
membership-distribution parameters fixed while estimating each test
fund's membership weights from its own returns (expounded in Section \ref{subsec:held-out-memberships}). Each test fund's Sharpe
weights are fitted to the same return window using 20 benchmark index-tracking exchange-traded funds (ETFs). \citet{Sharpe1992} uses index returns to represent different asset
classes. We apply his method using the monthly returns of 20
index-tracking ETFs. An index measures
the performance of a basket of securities. An ETF is a fund that
investors can buy to follow that basket. For example, IWF tracks
the Russell 1000 Growth Index. In our regression, the benchmark
return \(f_{\ell j}\) is the monthly return of the ETF.\\

Table~\ref{tab:sharpe-etf-benchmarks} lists the ETFs and what they
represent. We use the same set of ETFs at both decision dates and
fit each fund's Sharpe weights using the same 30 months of fund
returns as in the PM analysis.

\begin{table}[htbp]
\centering
\small
\begin{tabular}{ll}
\hline
Benchmark exposure & ETF ticker \\
\hline
Large U.S. companies & IWF (growth), IWD (value) \\
Mid-sized U.S. companies & IWP (growth), IWS (value) \\
Small U.S. companies & IWO (growth), IWN (value) \\
Short-term U.S. Treasury bills & BIL \\
Stocks outside the U.S. & IXUS \\
Nasdaq-100 stocks & QQQ \\
U.S. real estate stocks & VNQ \\
Materials & XLB \\
Energy & XLE \\
Financials & XLF \\
Industrials & XLI \\
Technology & XLK \\
Consumer staples & XLP \\
Utilities & XLU \\
Health care & XLV \\
Consumer discretionary & XLY \\
Semiconductors & SOXX \\
\hline
\end{tabular}
\caption{ETF benchmarks used in Sharpe's style analysis}
\label{tab:sharpe-etf-benchmarks}
\end{table}

For the 2025 evaluations, we use monthly ETF returns from March
2022 to August 2024. The panel combines 19 archived ETF return
series with monthly total returns for SOXX from SEC Form N-PORT
filings \citep{SECFormNPORT}. For the 2026 evaluation, we use the same 20 ETFs from
March 2023 to August 2025. We calculate monthly returns as
percentage changes in month-end adjusted closing prices from
Yahoo Finance \citep{YahooFinanceETF}.\\

At each decision date, we require 30 consecutive monthly total
returns for each fund's selected share class. We obtain these
returns from SEC Form N-PORT filings \citep{SECFormNPORT}\footnote{%
We use a filing only if it was public by the decision date and at
least 60 calendar days had passed since the end of the period
covered by the filing.}. Table~\ref{tab:study-timeline} shows how
many funds meet this return requirement.\\

In each evaluation quarter, we form peer pairs within the
development and held-out samples separately. Both funds must
have complete return histories, belong to different families,
and have later holdings reports for the same holdings date.
Both reports must meet the coverage rule in
Section~\ref{subsec:holdings-overlap}. The last two columns of
Table~\ref{tab:study-timeline} give the held-out fund and pair
counts for the size-and-industry comparison.

\begin{table}[H]
\centering
\small
\setlength{\tabcolsep}{4pt}
\begin{tabular}{lcccccc}
\hline
Decision date &
\shortstack{Monthly\\return window} &
\shortstack{Development funds\\with returns} &
\shortstack{Test funds\\with returns} &
\shortstack{Holdings\\quarter} &
\shortstack{Test funds\\compared} &
\shortstack{Fund\\pairs} \\
\hline
31 Dec.\ 2024 & Mar.\ 2022--Aug.\ 2024 & 145 & 173 & 2025 Q1 & 155 & 3,681 \\
31 Dec.\ 2024 & Mar.\ 2022--Aug.\ 2024 & 145 & 173 & 2025 Q2 & 154 & 3,290 \\
31 Dec.\ 2025 & Mar.\ 2023--Aug.\ 2025 & 144 & 155 & 2026 Q1 & 141 & 2,917 \\
\hline
\end{tabular}
\caption{Return windows, sample sizes, and later holdings comparisons.
The return counts include funds with all 30 monthly returns.
The comparison counts include test funds that appear in at least
one pair in the given quarter. Each pair is counted once.}
\label{tab:study-timeline}
\end{table}

From Table \ref{tab:study-timeline}, the two 2025 quarters use the same peer similarity scores (explained in Section \ref{subsec:membership-overlap}) calculated at
the December 2024 cutoff. The second quarter checks those scores against
a later set of holdings. At the December 2025 cutoff, we refit the models
using the new return window shown.

\subsubsection{Earlier holdings available at the decision date}
\label{subsec:peer-information}

For the benchmark based on earlier holdings, we select each fund's
most recent holdings snapshot among reports that were public by
the decision date. If several versions
cover that date, we use the last version filed by the cutoff. \\

At the 31 December 2024 cutoff, the selected reports show what
funds held from August to October 2024 and were filed from October
to December 2024. At the 31 December 2025 cutoff, the selected
reports show what funds held from August to October 2025 and were
filed from October to December 2025. For this benchmark comparison, we evaluate all ranking methods
on the same subset of eligible pairs. Both funds' earlier reports
must meet the coverage rule in
Section~\ref{subsec:holdings-overlap}.

\subsection{Ranking peers using PM on development families}
\label{subsec:rank_develop}
The development fit jointly estimates the shared parameters
\(\boldsymbol{\Lambda}\), \(\boldsymbol{a}\) and \(\boldsymbol{\rho}\)
and the membership vectors of the development funds. Let
\(\boldsymbol{\tau}_i^{(s)}\) denote the membership vector for
development fund \(i\) in posterior draw \(s\). At each decision date, we use all \(S_{\mathrm{dev}}=800\)
retained draws from the development fit, with 200 from each
of four chains\footnote{For a point estimate of fund $i$'s membership vector,
we align the profile labels across draws and take the posterior mean
$\widehat{\boldsymbol{\tau}}_i
= S_{\mathrm{dev}}^{-1}\sum_{s=1}^{S_{\mathrm{dev}}}
\boldsymbol{\tau}_i^{(s)}$.
Each entry is the fund's average weight on that profile.}. For two development
funds \(i\) and \(i'\), we calculate the overlap between their
membership vectors from the same draw and then average the overlaps:
\begin{equation}
s_{ii'}^{\mathrm{PM,dev}}
=
\frac{1}{S_{\mathrm{dev}}}
\sum_{s=1}^{S_{\mathrm{dev}}}
\sum_{k=1}^{K}
\min\!\left\{\tau_{ik}^{(s)},\tau_{i'k}^{(s)}\right\}.
\nonumber
\end{equation}
We use this
score to rank eligible peers from other development families
and evaluate the rankings against their later holdings.

\subsection{Ranking peers using Sharpe's weights}
\label{subsec:rank_sharpe}
For long-only Sharpe, let \(\widehat w_{i\ell}\) be fund \(i\)'s
estimated weight on ETF \(\ell\). We calculate similarity by
summing the smaller of the two funds' weights on each ETF:
\[
s^{\mathrm{Sharpe}}_{ii'}
=
\sum_{\ell=1}^{20}
\min\{\hat w_{i\ell},\hat w_{i'\ell}\}.
\]

\subsection{Estimating memberships and ranking peers on held-out families}
\label{subsec:held-out-memberships}

We use the development funds to learn the return patterns
$\boldsymbol{\Lambda}$ and the shape and scale parameters
$\boldsymbol{a}$ and $\boldsymbol{\rho}$ of the scaled Dirichlet
distribution. For a given return window, we assume that the same
patterns and the same distribution of membership weights apply to
the development and test families. Each fund still has its own
membership vector $\boldsymbol{\tau}_i$.\\

Let $s$ index a selected posterior draw from the development fit.
We hold $\boldsymbol{\Lambda}^{(s)}$, $\boldsymbol{a}^{(s)}$ and
$\boldsymbol{\rho}^{(s)}$ fixed while estimating the weights of a
test fund. Its prior for this draw is
\[
\boldsymbol{\tau}_i
\mid \boldsymbol{a}^{(s)},\boldsymbol{\rho}^{(s)}
\sim
\operatorname{ScaledDirichlet}_K
\!\left(\boldsymbol{a}^{(s)},\boldsymbol{\rho}^{(s)}\right).
\]
For a candidate weight vector $\boldsymbol{\tau}_i$, the fitted
centred return in month $j$ is
\[
\mu_{ij}^{(s)}(\boldsymbol{\tau}_i)
=
\sum_{k=1}^{K}\tau_{ik}\lambda_{kj}^{(s)}.
\]
We use the same weights for all 30 months. To see how well those
weights fit the fund, we compare the fitted return with the fund's
observed centred return $z_{ij}$ in each month and sum the squared
differences:
\[
S_i^{(s)}(\boldsymbol{\tau}_i)
=
\sum_{j=1}^{30}
\left(
z_{ij}-\sum_{k=1}^{K}\tau_{ik}\lambda_{kj}^{(s)}
\right)^2.
\]

The 30 centred monthly returns sum to zero, leaving 29 free
dimensions. We evaluate the Gaussian likelihood in 29 orthonormal
coordinates, which preserve the sum of squared differences above\footnote{%
Let $\boldsymbol e_i=\boldsymbol z_i-\boldsymbol\mu_i^{(s)}$ be
the vector of 30 monthly differences. It sums to zero because
both return vectors are centred. The 29 columns of
$\boldsymbol B$ form an orthonormal basis for these zero-sum
vectors, so $\boldsymbol c_i=\boldsymbol B^\top\boldsymbol e_i$
gives the 29 coordinates and
$\boldsymbol e_i=\boldsymbol B\boldsymbol c_i$ reconstructs
all 30 differences. Since
$\boldsymbol B^\top\boldsymbol B=\boldsymbol I_{29}$,
the sum of squares is preserved:
\[
\sum_{j=1}^{30}e_{ij}^2
=
\boldsymbol c_i^\top\boldsymbol B^\top\boldsymbol B\boldsymbol c_i
=
\sum_{d=1}^{29}c_{id}^2.
\]}.
Writing $\boldsymbol{z}_i=(z_{i1},\ldots,z_{i,30})^\top$ and
letting $q_i$ denote the fund's return precision, the likelihood is
\[
p\!\left(
\boldsymbol{z}_i
\mid \boldsymbol{\tau}_i,q_i,\boldsymbol{\Lambda}^{(s)}
\right)
\propto
q_i^{29/2}
\exp\!\left(-\tfrac{q_i}{2}S_i^{(s)}(\boldsymbol{\tau}_i)\right).
\]
Under the prior $q_i\sim\operatorname{Gamma}(2,2)$,
we integrate out $q_i$. Combining the resulting likelihood with
the scaled Dirichlet prior gives the conditional posterior
\begin{align}
&p\!\left(
\boldsymbol{\tau}_i
\mid \boldsymbol{z}_i,\boldsymbol{\Lambda}^{(s)},
     \boldsymbol{a}^{(s)},\boldsymbol{\rho}^{(s)}
\right) \nonumber \\[2pt]
&\quad\propto
\underbrace{f_{\mathrm{SD}}\!\left(
\boldsymbol{\tau}_i\mid\boldsymbol{a}^{(s)},\boldsymbol{\rho}^{(s)}
\right)}_{\text{prior density of the weights}} \quad
\underbrace{\left(
2+\tfrac12 S_i^{(s)}(\boldsymbol{\tau}_i)
\right)^{-(2+29/2)}}_{\text{likelihood after integrating out }q_i}. \label{eq:tau_cond}
\end{align}
This is how the fund's own returns inform its weights. If two
candidate weight vectors have the same prior density, the one
with the smaller sum of squared differences has the higher conditional
posterior density.\\

At each decision date, we select \(S=300\) draws from the
development fit, taking 75 evenly spaced draws from each chain.
For each selected draw \(s\), we fix \(\boldsymbol{\Lambda}^{(s)}\),
\(\boldsymbol{a}^{(s)}\) and \(\boldsymbol{\rho}^{(s)}\). We use a
Metropolis sampler to draw each held-out fund's membership weights
from the conditional posterior in Equation~\eqref{eq:tau_cond},
using that fund's own historical returns. Let
\(\boldsymbol{\tau}_i^{(s,m)}\) denote the \(m\)th retained
membership draw for fund \(i\), with \(m=1,\ldots,M\) and \(M=8\).

\subsubsection{Ranking peers using PM on held-out families}
\label{subsec:membership-overlap}

For two held-out funds \(i\) and \(i'\), we calculate their
membership overlap at each \((s,m)\), pairing weights sampled
under the same development draw \(s\). We average the overlaps
across the \(M\) membership draws for each of the \(S\)
development draws to obtain
\begin{equation}
s_{ii'}^{\mathrm{PM,test}}    =
    \frac{1}{SM}
    \sum_{s=1}^{S}\sum_{m=1}^{M}
    \sum_{k=1}^{K}
    \min\!\left\{
        \tau_{ik}^{(s,m)},\,
        \tau_{i'k}^{(s,m)}
    \right\}.
    \nonumber
\end{equation}
The score ranges from zero to one. A higher score means the
two funds tend to put similar weights on the same latent return patterns\footnote{For a point estimate of a held-out fund's membership
vector, we align the profile labels across development draws and
average its sampled weights over both $s$ and $m$:
$\widehat{\boldsymbol{\tau}}_i
= (SM)^{-1}\sum_{s=1}^{S}\sum_{m=1}^{M}
\boldsymbol{\tau}_i^{(s,m)}$.
We use these mean weights to display the fund's memberships.
The peer similarity score averages the overlaps calculated
within each draw.}.

\subsection{Measuring holdings overlap}
\label{subsec:holdings-overlap}

We obtain the funds' reported holdings from the SEC Form N-PORT
data sets \citep{SECFormNPORT}. The holdings date is the date on
which the fund held the reported positions. We calculate later
holdings overlap for each pair of funds in two ways.

\paragraph{Size-and-industry overlap.}
We group long common-stock positions by company size and industry.
We use holdings of ETFs that track Russell large-, mid- and
small-cap indices to assign company size. We use each company's
Standard Industrial Classification (SIC) code to assign it to
one of the 49 Fama--French industry groups
\citep{FamaFrench49Industries}. Two funds can overlap in a category
such as large software companies even if they hold different
stocks in that category.

\paragraph{Exact-stock overlap.}
We use CUSIPs to identify individual stocks. Two funds overlap
on a stock only if both report holding that same stock.\\

For either measure, we require enough information to use at
least \(80\%\) of the value of each fund's long common-stock
holdings. A position needs both a size and an industry label
for the first measure, and a usable CUSIP for the second. For size-and-industry overlap, we divide the value of each
category by the total value of stocks we can classify by both
size and industry. For exact-stock overlap, we divide the
value of each stock by the total value of stocks with usable
CUSIPs. The weights sum to one within each fund for each measure.\\

Let \(h_{ig}\) be fund \(i\)'s weight in size-and-industry
category \(g\), and let \(v_{ic}\) be its weight in stock \(c\).
A category or stock absent from a fund's usable holdings has
weight zero. The two measures are
\begin{align*}
H_{ii'}^{\mathrm{group}}
    &= \sum_{g=1}^{G} \min\{h_{ig},h_{i'g}\}, \\
H_{ii'}^{\mathrm{stock}}
    &= \sum_{c\in\mathcal C_{ii'}} \min\{v_{ic},v_{i'c}\},
\end{align*}
where \(G\) is the number of size-and-industry categories and
\(\mathcal C_{ii'}\) contains the stocks with usable CUSIPs in
either fund. In both cases, the smaller weight is the share the
funds have in common. Table~\ref{tab:holdings-overlap-example}
illustrates the calculation for size-and-industry categories.
\begin{table}[htbp]
\centering
\small
\begin{tabular}{lrrr}
\hline
Category & Fund A & Fund B & Smaller weight \\
\hline
Large software companies & 50\% & 35\% & 35\% \\
Large banks              & 30\% & 45\% & 30\% \\
Small retailers          & 20\% & 20\% & 20\% \\
\hline
Total                    & 100\% & 100\% & 85\% \\
\hline
\end{tabular}
\caption{Example of holdings overlap.}
\label{tab:holdings-overlap-example}
\end{table}

\section{Peer ranking and selection}
\label{sec:pmfund-results}

\subsection{Do the rankings identify funds with similar holdings?}
\label{subsec:peer-ranking-results}

Take one fund and two candidate peers. Using information
available at the decision date, which peer would we expect
to have more holdings in common with that fund? We rank
eligible peers from other families, first in the development
sample and then in the held-out sample. We check our choices
against both measures of later holdings overlap in
Section~\ref{subsec:holdings-overlap}.

\subsubsection{How we rank the peers}

\paragraph{Partial membership.}
We rank peers by their membership similarity to the focal fund
using the scores in Section \ref{subsec:rank_develop} and Section~\ref{subsec:membership-overlap}.
At each decision date, we fit models with $K=2,\ldots,15$ return
patterns and select the model with the lowest membership-marginal
WAIC ($\mathrm{WAIC}_{\mathrm{m}}$) on the development funds,
following \citet{SeriEtAl2025}. At each posterior draw, we average
each fund's return likelihood over its possible membership weights
while holding the shared model parameters and the fund's residual
precision fixed. The December 2024 fit selects $K=11$ and supplies
the scores for both 2025 quarters. The December 2025 fit selects
$K=8$ and supplies the scores for the first quarter of 2026.

\paragraph{Sharpe's method with long-only weights.}
We fit each fund's returns using the 20 benchmark ETFs, with
nonnegative weights that sum to one. We rank peers by how much
their ETF weights overlap with the focal fund's weights, using
the score in Section~\ref{subsec:rank_sharpe}.

\paragraph{Sharpe's method with signed weights.}
We fit Sharpe's model allowing negative ETF weights and still
requiring the weights to sum to one. To define the ranking score,
we start with the long-only overlap score in
Section~\ref{subsec:rank_sharpe}. Using the identity
$\min(a,b)=(a+b-|a-b|)/2$ and the fact that each fund's weights
sum to one, we can write that score as
\[
\sum_{\ell=1}^{20}\min\{\hat w_{i\ell},\hat w_{i'\ell}\}
=
1-\frac12\sum_{\ell=1}^{20}
\left|\hat w_{i\ell}-\hat w_{i'\ell}\right|.
\]
The constant $1$ is the same for every peer, so removing it
preserves the ranking. We apply the remaining expression to
the signed weights:
\[
s^{\mathrm{Signed \ Sharpe}}_{ii'}=
-\frac12\sum_{\ell=1}^{20}
\left|\hat w_{i\ell}^{\mathrm{signed}}
      -\hat w_{i'\ell}^{\mathrm{signed}}\right|.
\]
A peer with weights closer to the focal fund's weights receives
a higher score and ranks ahead of a peer with larger differences.

\paragraph{Historical return correlation.}
We rank peers by the Pearson correlation between their monthly
returns and the focal fund's monthly returns over the same
30-month window. Peers with higher correlations rank first.

\paragraph{Random ranking.}
We assign every eligible peer the same score. The tie rules below
then give the average results of ranking the peers uniformly at random.

\paragraph{Previously public holdings.}
We rank peers by how much their holdings overlap with the focal
fund's holdings using the most recent reports that were public
at the decision date. We select the reports as described in
Section~\ref{subsec:peer-information} and measure overlap using
the formula in Section~\ref{subsec:holdings-overlap}. We report this benchmark separately because our main question is
how well an analyst can rank peers using past returns when recent
holdings reports are unavailable.\\

For the main comparison, every method uses the same eligible fund
pairs within each quarter.
\subsubsection{How we check the rankings}

\paragraph{Accuracy of peer ordering.}
For each focal fund $i$, we take two eligible peers, $i'$ and $i''$,
from the set $\mathcal P_i$: the set of eligible peers for focal fund $i$. We use their later holdings reports to
decide which peer should rank higher. For example, if peer $i'$ has
$60\%$ holdings overlap with fund $i$ and peer $i''$ has $35\%$,
the correct ranking puts $i'$ ahead of $i''$.\\

Let $H_{ii'}$ be the later holdings overlap between fund $i$ and
peer $i'$. We collect the comparisons for fund $i$ in the set
\[
\mathcal D_i
=
\bigl\{(i',i'') \mid i',i''\in\mathcal P_i,\ 
H_{ii'}>H_{ii''}\bigr\}.
\]
We count each comparison once, writing the peer with the greater
later overlap first. We skip comparisons where both peers have
the same later overlap.\\

Let $s_{ii'}$ be the score that a ranking method gives peer $i'$
for fund $i$. A higher score places the peer higher in the ranking.
The method earns one point if it ranks $i'$ ahead of $i''$, half a
point if it gives them the same score, and zero points if it ranks
$i''$ ahead of $i'$. We first calculate the average points earned for each focal fund.
We then average across the set $\mathcal I$ of focal funds with
at least one comparison and multiply by $100$ to express the result
as a percentage.
\begin{align}
    \mathrm{Accuracy}
=
\frac{100}{|\mathcal I|}
\sum_{i\in\mathcal I}
\frac{1}{|\mathcal D_i|}
\sum_{(i',i'')\in\mathcal D_i}
\left[
\mathbf 1\{s_{ii'}>s_{ii''}\}
+\frac12\,\mathbf 1\{s_{ii'}=s_{ii''}\}
\right].
\label{eq:accuracy}
\end{align}

Here $\mathbf 1\{\cdot\}$ equals one when the condition inside the
braces is true and zero otherwise. The denominator $|\mathcal D_i|$
counts the comparisons for fund $i$, and $|\mathcal I|$ counts the
focal funds. Averaging within each fund first means a fund with
10 comparisons counts just as much as a fund with 100.

\paragraph{Spearman rank correlation.} Additionally, we use Spearman rank correlation to measure
how closely each method's full peer ranking agrees with the ranking
based on later holdings overlap. For each focal fund $i$, we rank
the eligible peers in $\mathcal P_i$ twice. We first rank them by
their similarity scores $s_{ii'}$ and then by their later holdings
overlap $H_{ii'}$. In both rankings, the largest value receives
rank one. If two peers tie for second and third place, for example,
we give each a rank of $2.5$.\\

Let $R_{ii'}^{s}$ and $R_{ii'}^{H}$ denote the two ranks of peer $i'$
for fund $i$. The Spearman rank correlation for fund $i$ is the
Pearson correlation between these two sets of ranks,
\[
r_i^{\mathrm{S}}
=
\operatorname{Corr}_{i'\in\mathcal P_i}
\left(R_{ii'}^{s},R_{ii'}^{H}\right).
\]
A value of one indicates that the two rankings agree exactly.
We use the same focal funds as in the pairwise accuracy comparison
and give each fund equal weight,
\[
\overline r^{\mathrm{S}}
=
\frac{1}{|\mathcal I|}
\sum_{i\in\mathcal I}r_i^{\mathrm{S}}.
\]
For the random benchmark, we report the expected Spearman
correlation when all orderings of the eligible peers are equally
likely. This expected correlation is zero because each ordering
and its reverse have correlations of opposite signs.

\paragraph{Holdings overlap with the highest-ranked peers.}
We compare shortlists of $x=3$, $5$ and $10$ peers. For each focal
fund $i$, we select the $x$ eligible peers that the method ranks
highest. If fewer than $x$ peers are eligible, we select all of
them. Let $k_i(x)=\min\{x,|\mathcal P_i|\}$ be the number of peers
selected, and let $\mathcal T_i(x)$ be the resulting shortlist.\\

We use the later holdings reports to measure how much each selected
peer had in common with fund $i$. For example, if the top three peers
have later holdings overlaps of $60\%$, $45\%$ and $30\%$ with fund
$i$, the average for that fund is $45\%$. We then average across the
focal funds in $\mathcal I$, giving each fund equal weight.
\[
\mathrm{Top}\text{-}x\ \mathrm{overlap}
=
\frac{100}{|\mathcal I|}
\sum_{i\in\mathcal I}
\frac{1}{k_i(x)}
\sum_{i'\in\mathcal T_i(x)} H_{ii'}.
\]

If two peers have the same similarity score and one place remains
on the shortlist, we calculate the average once with each peer in
that place and then average the two results. When more peers or
places are involved in a tie, we give equal weight to each shortlist
that can result from breaking the tie.

\subsubsection{Results: Peer rankings in the development sample}
\label{subsec:development-peer-results}

We first ask whether PM can identify peers with similar later
holdings among the funds used to estimate the model. For each
development fund, we rank eligible peers from other development
families using the membership similarity score
\(s_{ii'}^{\mathrm{PM,dev}}\) in Section \ref{subsec:rank_develop}. This score uses the
membership weights from the joint development fit. The funds'
historical returns enter the fit, and their later holdings reports
are used to evaluate the rankings.\\

We compare PM with long-only Sharpe, signed Sharpe, historical
return correlation and random ranking. We evaluate the rankings
using the two measures of later holdings overlap defined in
Section~\ref{subsec:holdings-overlap}. The eligible pairs can differ
between the two measures because they require different information
from the holdings reports.\\

Table~\ref{tab:development-peer-rankings} shows that PM has the
highest peer-ordering accuracy and Spearman rank correlation in every
quarter under both measures of holdings overlap. When holdings are
grouped by company size and industry, PM correctly orders
\(72.74\%\) to \(76.90\%\) of comparisons, leading long-only Sharpe
by \(4.02\) to \(5.55\) percentage points. When we measure overlap
stock by stock, PM correctly orders \(71.33\%\) to \(74.46\%\) of
comparisons, leading long-only Sharpe by \(2.98\) to \(3.33\)
percentage points.\\

As a check on the \(1/2\)-point rule in Equation~\eqref{eq:accuracy},
we repeat the analysis after dropping any comparison in which PM or
long-only Sharpe gives two peers the same score. We calculate both
methods' accuracies using the same remaining comparisons. PM remains
ahead in every quarter under both measures of holdings overlap.

\begin{table}[H]
\centering
\footnotesize
\setlength{\tabcolsep}{4pt}
\begin{tabular}{@{}lcccccc@{}}
\toprule
 & \multicolumn{3}{c}{Size and industry}
 & \multicolumn{3}{c}{Exact stocks} \\
\cmidrule(lr){2-4}\cmidrule(lr){5-7}
 & 2025 Q1 & 2025 Q2 & 2026 Q1 & 2025 Q1 & 2025 Q2 & 2026 Q1 \\
\midrule
Eligible development funds & 138 & 138 & 136 & 144 & 142 & 140 \\
Eligible fund pairs & 3,299 & 3,265 & 3,157 & 3,394 & 3,293 & 3,221 \\
Focal funds scored & 138 & 138 & 136 & 144 & 142 & 140 \\
\midrule
\multicolumn{7}{@{}l}{\textit{Panel A. Correct peer ordering (\%)}} \\
PM & \textbf{73.06} & \textbf{72.74} & \textbf{76.90}
   & \textbf{71.49} & \textbf{71.33} & \textbf{74.46} \\
Sharpe (long-only)      & 68.99 & 68.72 & 71.35 & 68.30 & 68.01 & 71.48 \\
Sharpe (signed weights) & 57.63 & 57.36 & 58.48 & 58.54 & 58.09 & 60.27 \\
Return correlation     & 68.53 & 67.89 & 69.63 & 67.35 & 67.17 & 68.32 \\
Random ranking         & 50.00 & 50.00 & 50.00 & 50.00 & 50.00 & 50.00 \\
\midrule
\multicolumn{7}{@{}l}{\textit{Panel B. Spearman rank correlation}} \\
PM & \textbf{0.615} & \textbf{0.607} & \textbf{0.698}
   & \textbf{0.540} & \textbf{0.537} & \textbf{0.610} \\
Sharpe (long-only)      & 0.523 & 0.518 & 0.582 & 0.470 & 0.465 & 0.552 \\
Sharpe (signed weights) & 0.219 & 0.213 & 0.241 & 0.222 & 0.213 & 0.275 \\
Return correlation     & 0.495 & 0.481 & 0.519 & 0.429 & 0.426 & 0.451 \\
Random ranking         & 0.000 & 0.000 & 0.000 & 0.000 & 0.000 & 0.000 \\
\bottomrule
\end{tabular}
\caption{Accuracy of peer rankings within the development sample.
Within each quarter and measure of holdings overlap, all methods use
the same eligible fund pairs.}
\label{tab:development-peer-rankings}
\end{table}

Table~\ref{tab:development-peer-shortlists} shows how much the
highest-ranked peers held in common with the focal fund. Historical
return correlation gives the highest later overlap for the top three
peers in all three quarters under both measures. Its lead over PM
ranges from \(0.21\) to \(1.20\) percentage points. For the top five
peers, PM leads in five of the six comparisons. The exception is
exact-stock overlap in 2026 Q1, where return correlation achieves
\(21.96\%\) and PM achieves \(21.89\%\). PM leads in all six
comparisons for the top ten peers.

\begin{table}[H]
\centering
\footnotesize
\setlength{\tabcolsep}{4pt}
\begin{tabular}{@{}lcccccc@{}}
\toprule
 & \multicolumn{3}{c}{Size and industry}
 & \multicolumn{3}{c}{Exact stocks} \\
\cmidrule(lr){2-4}\cmidrule(lr){5-7}
 & 2025 Q1 & 2025 Q2 & 2026 Q1 & 2025 Q1 & 2025 Q2 & 2026 Q1 \\
\midrule
\multicolumn{7}{@{}l}{\textit{Panel A. Top three peers}} \\
PM                      & 53.47 & 53.06 & 53.28 & 22.48 & 22.54 & 23.77 \\
Sharpe (long-only)      & 52.04 & 51.85 & 53.23 & 21.83 & 21.96 & 23.39 \\
Sharpe (signed weights) & 42.31 & 41.99 & 44.03 & 16.57 & 16.76 & 19.27 \\
Return correlation     & \textbf{53.78} & \textbf{53.27} & \textbf{54.48}
                       & \textbf{22.81} & \textbf{22.98} & \textbf{24.46} \\
Random ranking         & 25.91 & 25.82 & 25.92 & 7.52 & 7.55 & 8.06 \\
\midrule
\multicolumn{7}{@{}l}{\textit{Panel B. Top five peers}} \\
PM & \textbf{50.08} & \textbf{49.84} & \textbf{50.73}
   & \textbf{20.40} & \textbf{20.56} & 21.89 \\
Sharpe (long-only)      & 48.91 & 48.64 & 50.10 & 19.68 & 19.81 & 21.36 \\
Sharpe (signed weights) & 39.60 & 39.39 & 39.95 & 14.54 & 14.64 & 16.62 \\
Return correlation     & 49.93 & 49.44 & 50.36 & 20.34 & 20.46 & \textbf{21.96} \\
Random ranking         & 25.91 & 25.82 & 25.92 & 7.52 & 7.55 & 8.06 \\
\midrule
\multicolumn{7}{@{}l}{\textit{Panel C. Top ten peers}} \\
PM & \textbf{44.84} & \textbf{44.61} & \textbf{45.89}
   & \textbf{17.05} & \textbf{17.04} & \textbf{18.78} \\
Sharpe (long-only)      & 43.74 & 43.55 & 45.18 & 16.60 & 16.60 & 18.67 \\
Sharpe (signed weights) & 34.64 & 34.53 & 35.85 & 12.00 & 12.09 & 14.42 \\
Return correlation     & 43.94 & 43.58 & 44.42 & 16.67 & 16.64 & 18.01 \\
Random ranking         & 25.91 & 25.82 & 25.92 & 7.52 & 7.55 & 8.06 \\
\bottomrule
\end{tabular}
\caption{Average later holdings overlap with the highest-ranked peers
in the development sample (\%). We use the same focal funds as in
Table~\ref{tab:development-peer-rankings}.}
\label{tab:development-peer-shortlists}
\end{table}

These results show that PM's rankings track later holdings among
the funds whose returns were used to estimate the patterns. We next
examine whether the patterns can rank peers from fund families held
out of the model fit.

\subsubsection{Results: Peer rankings in the held-out sample}

Table~\ref{tab:peer-ranking-results} shows that PM orders peers
more accurately than the other methods based on historical returns
in all three quarters under both measures of overlap. When we group
holdings by company size and industry, PM correctly orders between
$68.43\%$ and $71.42\%$ of peer comparisons. Its accuracy exceeds
that of long-only Sharpe by $4.62$, $4.69$ and $5.48$ percentage
points in 2025 Q1, 2025 Q2 and 2026 Q1, respectively. When we
measure overlap stock by stock, PM correctly orders between
$66.66\%$ and $69.96\%$ of comparisons. PM also has the highest
average Spearman rank correlation in every quarter under both
measures of overlap.\\

As a check on the $\frac{1}{2}$-point rule in Equation~\eqref{eq:accuracy},
we repeat the analysis for both measures of holdings overlap,
dropping any comparison in which PM or long-only Sharpe gives
the two peers the same score. We calculate both methods'
accuracies using the same remaining comparisons. PM remains
ahead in all three quarters.

\begin{table}[H]
\centering
\footnotesize
\setlength{\tabcolsep}{4pt}
\begin{tabular}{@{}lcccccc@{}}
\toprule
 & \multicolumn{3}{c}{Size and industry}
 & \multicolumn{3}{c}{Exact stocks} \\
\cmidrule(lr){2-4}\cmidrule(lr){5-7}
 & 2025 Q1 & 2025 Q2 & 2026 Q1 & 2025 Q1 & 2025 Q2 & 2026 Q1 \\
\midrule
Eligible test funds & 155 & 154 & 141 & 164 & 161 & 147 \\
Eligible fund pairs & 3,681 & 3,290 & 2,917 & 4,128 & 3,623 & 3,163 \\
Focal funds scored  & 155 & 154 & 141 & 162 & 159 & 145 \\
\midrule
\multicolumn{7}{@{}l}{\textit{Panel A. Correct peer ordering (\%)}} \\
PM & \textbf{69.00} & \textbf{68.43} & \textbf{71.42}
   & \textbf{67.22} & \textbf{66.66} & \textbf{69.96} \\
Sharpe (long-only)      & 64.38 & 63.73 & 65.95 & 62.69 & 62.37 & 65.10 \\
Sharpe (signed weights) & 56.02 & 55.99 & 54.39 & 55.39 & 55.96 & 55.23 \\
Return correlation     & 64.96 & 64.61 & 62.32 & 63.22 & 62.85 & 62.50 \\
Random ranking         & 50.00 & 50.00 & 50.00 & 50.00 & 50.00 & 50.00 \\
\midrule
\multicolumn{7}{@{}l}{\textit{Panel B. Spearman rank correlation}} \\
PM & \textbf{0.506} & \textbf{0.489} & \textbf{0.562}
   & \textbf{0.453} & \textbf{0.435} & \textbf{0.504} \\
Sharpe (long-only)      & 0.399 & 0.378 & 0.430 & 0.343 & 0.332 & 0.397 \\
Sharpe (signed weights) & 0.177 & 0.170 & 0.126 & 0.150 & 0.162 & 0.142 \\
Return correlation     & 0.391 & 0.379 & 0.320 & 0.342 & 0.328 & 0.315 \\
Random ranking         & 0.000 & 0.000 & 0.000 & 0.000 & 0.000 & 0.000 \\
\bottomrule
\end{tabular}
\caption{Accuracy of peer rankings based on historical returns.
Within each quarter and measure of holdings overlap, all methods
use the same eligible fund pairs.}
\label{tab:peer-ranking-results}
\end{table}

Table~\ref{tab:peer-shortlist-results} shows how much the selected
peers actually held in common with the focal fund. For the top
three peers, historical return correlation gives the highest
size-and-industry overlap in all three quarters. Using exact
stocks, return correlation leads in 2025 Q1 and PM leads in
2025 Q2 and 2026 Q1. For the top five and top ten peers, PM gives
the highest average overlap in every quarter under both measures.

\begin{table}[H]
\centering
\footnotesize
\setlength{\tabcolsep}{4pt}
\begin{tabular}{@{}lcccccc@{}}
\toprule
 & \multicolumn{3}{c}{Size and industry}
 & \multicolumn{3}{c}{Exact stocks} \\
\cmidrule(lr){2-4}\cmidrule(lr){5-7}
 & 2025 Q1 & 2025 Q2 & 2026 Q1 & 2025 Q1 & 2025 Q2 & 2026 Q1 \\
\midrule
\multicolumn{7}{@{}l}{\textit{Panel A. Top three peers}} \\
PM                      & 52.24 & 49.96 & 48.40
                        & 20.60 & \textbf{20.30} & \textbf{21.31} \\
Sharpe (long-only)      & 51.11 & 48.12 & 46.44 & 19.82 & 19.11 & 19.94 \\
Sharpe (signed weights) & 40.89 & 38.06 & 36.05 & 14.77 & 14.45 & 14.18 \\
Return correlation     & \textbf{53.05} & \textbf{50.41} & \textbf{49.22}
                        & \textbf{20.84} & 20.25 & 20.67 \\
Random ranking         & 26.37 & 26.10 & 25.65 & 7.34 & 7.79 & 7.96 \\
\midrule
\multicolumn{7}{@{}l}{\textit{Panel B. Top five peers}} \\
PM & \textbf{49.83} & \textbf{47.19} & \textbf{45.96}
   & \textbf{19.15} & \textbf{18.80} & \textbf{19.53} \\
Sharpe (long-only)      & 47.55 & 44.91 & 43.64 & 17.61 & 17.23 & 18.58 \\
Sharpe (signed weights) & 37.85 & 35.97 & 34.55 & 13.48 & 13.36 & 13.44 \\
Return correlation     & 49.39 & 46.37 & 45.46 & 18.77 & 18.07 & 18.71 \\
Random ranking         & 26.37 & 26.10 & 25.65 & 7.34 & 7.79 & 7.96 \\
\midrule
\multicolumn{7}{@{}l}{\textit{Panel C. Top ten peers}} \\
PM & \textbf{43.92} & \textbf{41.28} & \textbf{40.39}
   & \textbf{16.09} & \textbf{15.58} & \textbf{16.32} \\
Sharpe (long-only)      & 41.63 & 38.92 & 38.25 & 14.65 & 14.32 & 14.96 \\
Sharpe (signed weights) & 34.00 & 32.72 & 31.51 & 11.48 & 11.45 & 11.64 \\
Return correlation     & 42.91 & 40.11 & 37.67 & 15.49 & 14.92 & 14.91 \\
Random ranking         & 26.37 & 26.10 & 25.65 & 7.34 & 7.79 & 7.96 \\
\bottomrule
\end{tabular}
\caption{Average later holdings overlap with the highest-ranked
peers (\%). We use the same focal funds as in
Table~\ref{tab:peer-ranking-results}.}
\label{tab:peer-shortlist-results}
\end{table}

\paragraph{Where do PM and Sharpe disagree?}
We compare the peer rankings from PM and long-only Sharpe in the
2026 Q1 held-out sample. For focal fund $i$, let $|\mathcal P_i|$
denote the number of eligible peers and let $R_{ii'}^{m}$ denote
peer $i'$'s rank under method $m$. Rank one denotes the most
similar peer. Tied scores receive the average of the ranks they
occupy. To compare rankings across focal funds with different
numbers of peers, we convert ranks to percentiles:
\begin{equation}
    p_{ii'}^{m}
    =
    100\,\frac{|\mathcal P_i|-R_{ii'}^{m}+\tfrac12}{|\mathcal P_i|},
    \qquad
    m\in\{\mathrm{PM},\mathrm{Sharpe}\}.
    \label{eq:peer-rank-percentile}
\end{equation}

\begin{figure}[H]
    \centering
    \includegraphics[width=0.7\linewidth]{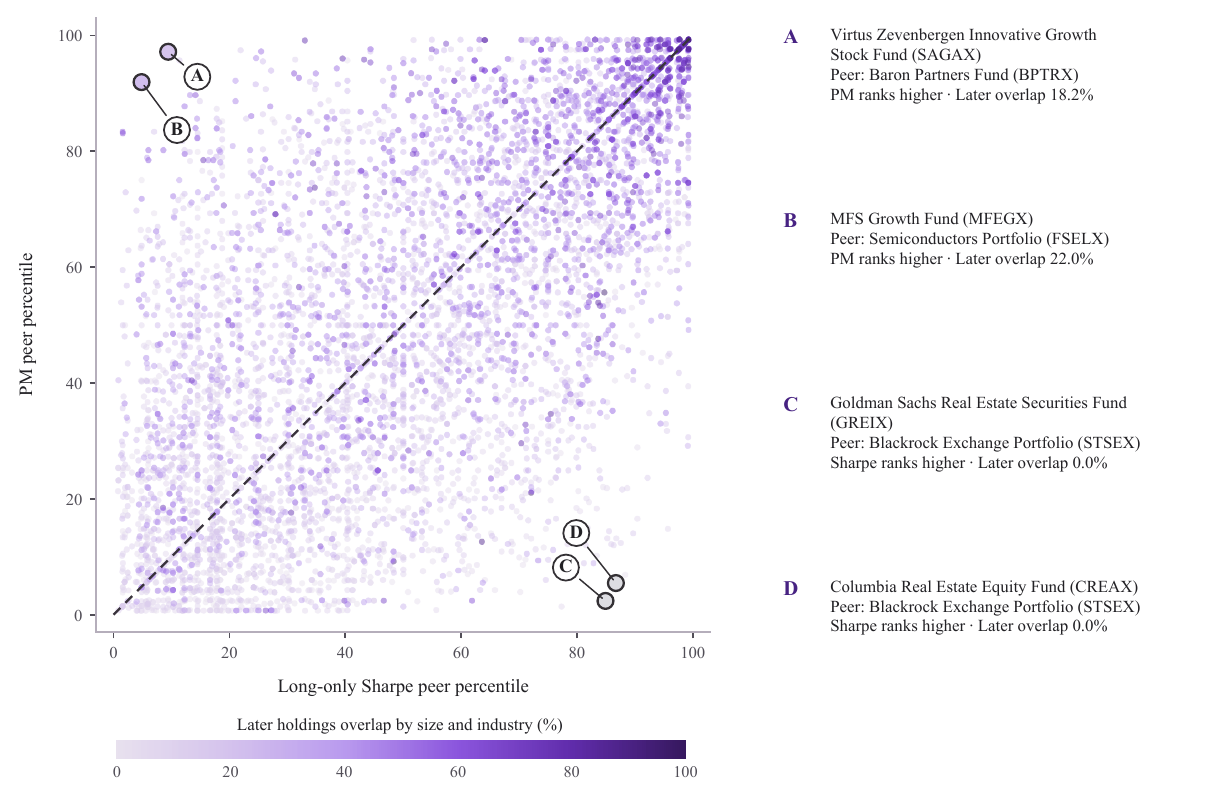}
    \caption{Peer ranking disagreements between PM and long-only
    Sharpe in 2026 Q1. Each point represents a focal fund and one
    eligible peer. Higher percentiles indicate greater similarity.
    Colour shows later holdings overlap by company size and industry.
Labels A and B mark the two peers ranked furthest above their
Sharpe percentiles by PM. Labels C and D mark the two peers
ranked furthest above their PM percentiles by Sharpe.}
    \label{fig:pm-sharpe-disagreement-2026q1}
\end{figure}

When scores are distinct, $|\mathcal P_i|-R_{ii'}^{m}$ counts the
candidates ranked below peer $i'$. Adding $\tfrac12$ places the
peer at the midpoint of its rank position. For example, long-only
Sharpe gives BlackRock Exchange Portfolio rank $10$ among the
$63$ eligible peers of Goldman Sachs Real Estate Securities Fund
(case C in Figure~\ref{fig:pm-sharpe-disagreement-2026q1}). Its
percentile is $100\,\frac{63-10+\tfrac12}{63}\approx 84.9$.\\

Figure~\ref{fig:pm-sharpe-disagreement-2026q1} plots these
percentiles against each other. Above the diagonal, PM ranks the
peer as more similar. Below it, long-only Sharpe does. For example,
PM places Baron Partners Fund at the $97.2$ percentile among
eligible peers of Virtus Zevenbergen Innovative Growth Stock
Fund, compared with $9.4$ under Sharpe (case A). The two funds
subsequently had $18.2\%$ holdings overlap by size and industry.

\begin{figure}[H]
    \centering
    \includegraphics[width=\linewidth]{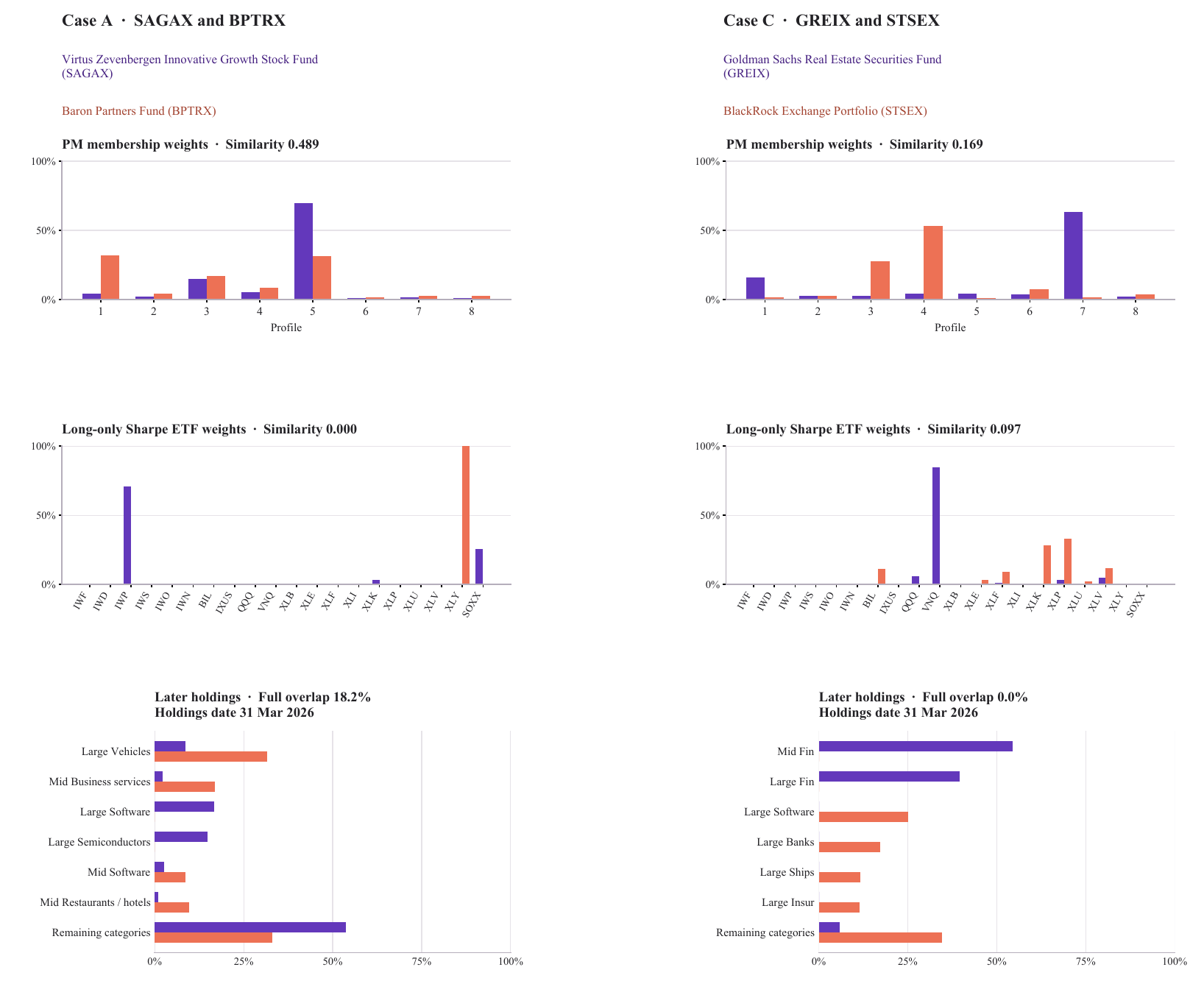}
    \caption{PM memberships, long-only Sharpe ETF weights, and later
    holdings for cases A and C in 2026 Q1. The PM bars show posterior
    mean weights on the eight profiles. The PM similarity score
    averages membership overlap across posterior draws, as described
    in Section~\ref{subsec:membership-overlap}. The holdings panels
    show the six categories with the largest combined weights and
    group the remainder. Reported overlap uses all original categories.}
    \label{fig:pm-sharpe-closeups-2026q1}
\end{figure}

\paragraph{What produces these differences?}
Figure~\ref{fig:pm-sharpe-closeups-2026q1} examines cases A and C
from Figure~\ref{fig:pm-sharpe-disagreement-2026q1}. These are the
largest percentile gaps in opposite directions. For each pair,
we compare the weights underlying the two similarity scores with
what the funds subsequently held.\\

The PM bars show each fund's posterior mean membership
weights on the eight learned profiles. We compute these
means for display. The similarity score used to rank held-out
peers is calculated using the
draw-by-draw overlap procedure in
Section~\ref{subsec:membership-overlap}. The Sharpe bars
show the estimated weights on the twenty ETF benchmarks.
The holdings bars show the six size-and-industry categories
with the largest combined weights across the two funds,
with the remaining categories grouped for display.
The reported holdings overlap uses every original category.\\

In case A, Virtus Zevenbergen Innovative Growth Stock Fund and
Baron Partners Fund both put weight on PM profiles 3 and 5.
PM ranks Baron Partners near the top of the focal fund's peer
list, and long-only Sharpe ranks it near the bottom. Their
later holdings overlap is $18.2\%$. In case C, long-only Sharpe places BlackRock Exchange Portfolio
at percentile $84.9$ among the peers of Goldman Sachs Real Estate
Securities Fund, compared with $2.4$ under PM. The two funds put
most of their PM weight on different profiles, and their later
holdings overlap by size and industry is zero. In case C, the long-only Sharpe similarity score is only $0.097$,
yet it places BlackRock Exchange Portfolio at percentile $84.9$
among the focal fund's eligible peers. PM places the same peer
at percentile $2.4$. 

\paragraph{What if earlier holdings reports are available?}
If an investor can obtain sufficiently recent and detailed holdings
reports for both the focal fund and its candidate peers at the time
of selection, they can rank peers directly by reported holdings
overlap. For fund pairs with usable reports already public at the
decision date, this approach correctly orders $92.07\%$ to $93.61\%$
of comparisons when holdings are grouped by company size and industry,
and $87.55\%$ to $88.60\%$ when overlap is measured stock by stock.
Table~\ref{tab:public-holdings-benchmark} shows that it also gives the
highest Spearman rank correlation and the highest later holdings
overlap for shortlists of three, five and ten peers. This advantage
holds in all three quarters under both measures of overlap.

\begin{table}[H]
\centering
\footnotesize
\setlength{\tabcolsep}{4pt}
\begin{tabular}{@{}lcccccc@{}}
\toprule
 & \multicolumn{3}{c}{Size and industry}
 & \multicolumn{3}{c}{Exact stocks} \\
\cmidrule(lr){2-4}\cmidrule(lr){5-7}
 & 2025 Q1 & 2025 Q2 & 2026 Q1 & 2025 Q1 & 2025 Q2 & 2026 Q1 \\
\midrule
\multicolumn{7}{@{}l}{\textit{Panel A. Ranking by previously public holdings}} \\
Correct peer ordering (\%) & 93.61 & 92.07 & 92.67 & 88.60 & 87.55 & 88.49 \\
Spearman rank correlation  & 0.967 & 0.947 & 0.950 & 0.869 & 0.858 & 0.863 \\
Top-three overlap (\%)     & 61.76 & 59.29 & 58.91 & 27.12 & 26.40 & 26.33 \\
Top-five overlap (\%)      & 59.26 & 56.38 & 55.99 & 25.07 & 24.28 & 24.37 \\
Top-ten overlap (\%)       & 52.99 & 50.11 & 49.04 & 20.94 & 20.42 & 20.26 \\
\midrule
\multicolumn{7}{@{}l}{\textit{Panel B. Best result among the return-based methods}} \\
Correct peer ordering (\%) & 68.99 & 68.22 & 71.29 & 67.22 & 66.66 & 69.96 \\
Spearman rank correlation  & 0.506 & 0.484 & 0.559 & 0.453 & 0.435 & 0.504 \\
Top-three overlap (\%)     & 53.07 & 50.62 & 49.23 & 20.84 & 20.30 & 21.31 \\
Top-five overlap (\%)      & 49.66 & 47.39 & 46.12 & 19.15 & 18.80 & 19.53 \\
Top-ten overlap (\%)       & 43.83 & 41.38 & 40.34 & 16.09 & 15.58 & 16.32 \\
\bottomrule
\end{tabular}
\caption{Peer rankings when earlier holdings reports are available.
Within each quarter and measure of overlap, all methods use the same
eligible fund pairs.}
\label{tab:public-holdings-benchmark}
\end{table}

\subsection{Selecting peers with less holdings overlap}
\label{subsec:least-similar-peers}
An investor who already owns a fund may want a second fund
that holds different investments. We use the same peer list
as in Section~\ref{subsec:peer-ranking-results} and now
select the peer at the bottom of each method's ranking.
The later reports tell us how much that choice would
duplicate the focal fund's holdings. We compare the choices
first for development funds and then for funds from held-out
families.

\subsubsection{How we select the peers}

\paragraph{Selection using historical returns.}
For each focal fund $i$, we use the eligible peers $\mathcal P_i$ from
Section~\ref{subsec:peer-ranking-results}. The analysis uses the same
scores $s_{ii'}$ for PM, long-only Sharpe, signed Sharpe and historical
return correlation. We now choose the peer with the \emph{lowest}
score. For signed Sharpe, this is the peer whose fitted ETF weights
have the largest sum of absolute differences from the focal fund's
weights. \\

Let $\mathcal L_i$ be the set of peers with the lowest score
for fund $i$.
\begin{equation}
    \mathcal L_i
    =
    \bigl\{i'\in\mathcal P_i :
    s_{ii'}=\min_{p\in\mathcal P_i}s_{ip}\bigr\}.
    \nonumber
\end{equation}
If one peer has the lowest score, we select that peer. If several
peers share the lowest score, we calculate each outcome for each of
these peers and average the results. For PM and long-only Sharpe, this is equivalent to choosing the
peer with the lowest percentile in
Equation~\eqref{eq:peer-rank-percentile}. For the random ranking, every
peer is equally likely to be selected, so $\mathcal L_i=\mathcal P_i$.

\paragraph{Selection using earlier holdings.}
When both funds have usable holdings reports that were public at
the decision date, we also select the peer with the least overlap
in those reports. We select the reports as described in
Section~\ref{subsec:peer-information} and compare all methods using
the same eligible pairs. We report this benchmark separately for the
held-out sample.

\subsubsection{How we evaluate the selected peers}

For each selected peer $i'$, we measure its later holdings overlap
$H_{ii'}$ with focal fund $i$ using the two measures defined in
Section~\ref{subsec:holdings-overlap}. For each measure, let
$\mathcal I_{\mathrm{sel}}$ be the set of focal funds with at least
one eligible peer. We calculate average later holdings overlap in
percentage terms as follows.
\begin{equation}
    \overline H_{\mathrm{least}}
    =
    \frac{100}{|\mathcal I_{\mathrm{sel}}|}
    \sum_{i\in\mathcal I_{\mathrm{sel}}}
    \frac{1}{|\mathcal L_i|}
    \sum_{i'\in\mathcal L_i} H_{ii'}.
    \label{eq:least-similar-peer-overlap}
\end{equation}
When $\mathcal L_i$ contains a single peer, the inner average is
that peer's later overlap with fund $i$. When several peers are
equally likely to be selected, it is the average of their overlaps
with fund $i$. The outer average gives each focal fund equal
weight. A smaller value means the selected peers had less in
common with their focal funds.

\subsubsection{Results: Peer selection in the development sample}
\label{subsec:least-peer-development}

Table~\ref{tab:least-peer-development-overlap} shows that PM
selects peers with the least later holdings overlap in every
quarter under both definitions. When we group holdings by size
and industry, the selected peers have an average overlap of
$9.61\%$ to $10.20\%$ with the focal fund. This is $3.02$ to $5.37$
percentage points below long-only Sharpe. When we compare exact
stocks, the overlap for PM ranges from $1.61\%$ to $1.86\%$.

\begin{table}[H]
\centering
\footnotesize
\setlength{\tabcolsep}{4pt}
\begin{tabular}{@{}lcccccc@{}}
\toprule
 & \multicolumn{3}{c}{Size and industry}
 & \multicolumn{3}{c}{Exact stocks} \\
\cmidrule(lr){2-4}\cmidrule(lr){5-7}
 & 2025 Q1 & 2025 Q2 & 2026 Q1 & 2025 Q1 & 2025 Q2 & 2026 Q1 \\
\midrule
Eligible focal funds & 138 & 138 & 136 & 144 & 142 & 140 \\
Eligible fund pairs & 3,299 & 3,265 & 3,157 & 3,394 & 3,293 & 3,221 \\
\midrule
PM & \textbf{9.61} & \textbf{9.71} & \textbf{10.20} & \textbf{1.79} & \textbf{1.86} & \textbf{1.61} \\
Sharpe (long-only) & 14.97 & 14.85 & 13.22 & 2.90 & 3.05 & 2.09 \\
Sharpe (signed weights) & 26.19 & 27.02 & 26.67 & 10.16 & 10.15 & 10.09 \\
Return correlation & 20.89 & 21.70 & 21.77 & 5.28 & 5.17 & 7.34 \\
Random ranking & 25.91 & 25.82 & 25.92 & 7.52 & 7.55 & 8.06 \\
\bottomrule
\end{tabular}
\caption{Average later holdings overlap with the lowest-ranked peer in the development sample (\%). All methods use the same eligible pairs within each column.}
\label{tab:least-peer-development-overlap}
\end{table}

\subsubsection{Results: Peer selection in the held-out sample}
\label{subsec:least-peer-held-out}

PM also selects the peers with the least later holdings overlap
among the returns-based methods in the held-out sample.
Table~\ref{tab:least-peer-held-out-overlap} shows that PM's average
size-and-industry overlap is $13.67\%$, $13.88\%$ and $9.76\%$
in the three quarters. These values are $4.73$, $3.16$ and $4.38$
percentage points below long-only Sharpe, respectively. PM also
gives the lowest overlap when we compare the funds stock by stock.

\begin{table}[H]
\centering
\footnotesize
\setlength{\tabcolsep}{4pt}
\begin{tabular}{@{}lcccccc@{}}
\toprule
 & \multicolumn{3}{c}{Size and industry}
 & \multicolumn{3}{c}{Exact stocks} \\
\cmidrule(lr){2-4}\cmidrule(lr){5-7}
 & 2025 Q1 & 2025 Q2 & 2026 Q1 & 2025 Q1 & 2025 Q2 & 2026 Q1 \\
\midrule
Eligible focal funds & 155 & 154 & 141 & 164 & 161 & 147 \\
Eligible fund pairs & 3,681 & 3,290 & 2,917 & 4,128 & 3,623 & 3,163 \\
\midrule
PM & \textbf{13.67} & \textbf{13.88} & \textbf{9.76} & \textbf{2.95} & \textbf{3.25} & \textbf{1.61} \\
Sharpe (long-only) & 18.40 & 17.03 & 14.13 & 4.00 & 4.41 & 3.26 \\
Sharpe (signed weights) & 21.99 & 20.90 & 19.26 & 4.20 & 4.09 & 3.28 \\
Return correlation & 21.85 & 21.12 & 25.36 & 4.41 & 4.68 & 6.45 \\
Random ranking & 26.37 & 26.10 & 25.65 & 7.25 & 7.69 & 7.85 \\
\bottomrule
\end{tabular}
\caption{Average later holdings overlap with the lowest-ranked peer in the held-out sample (\%). All methods use the same eligible pairs within each column.}
\label{tab:least-peer-held-out-overlap}
\end{table}

\begin{figure}[H]
    \centering
    \includegraphics[width=0.7\linewidth]{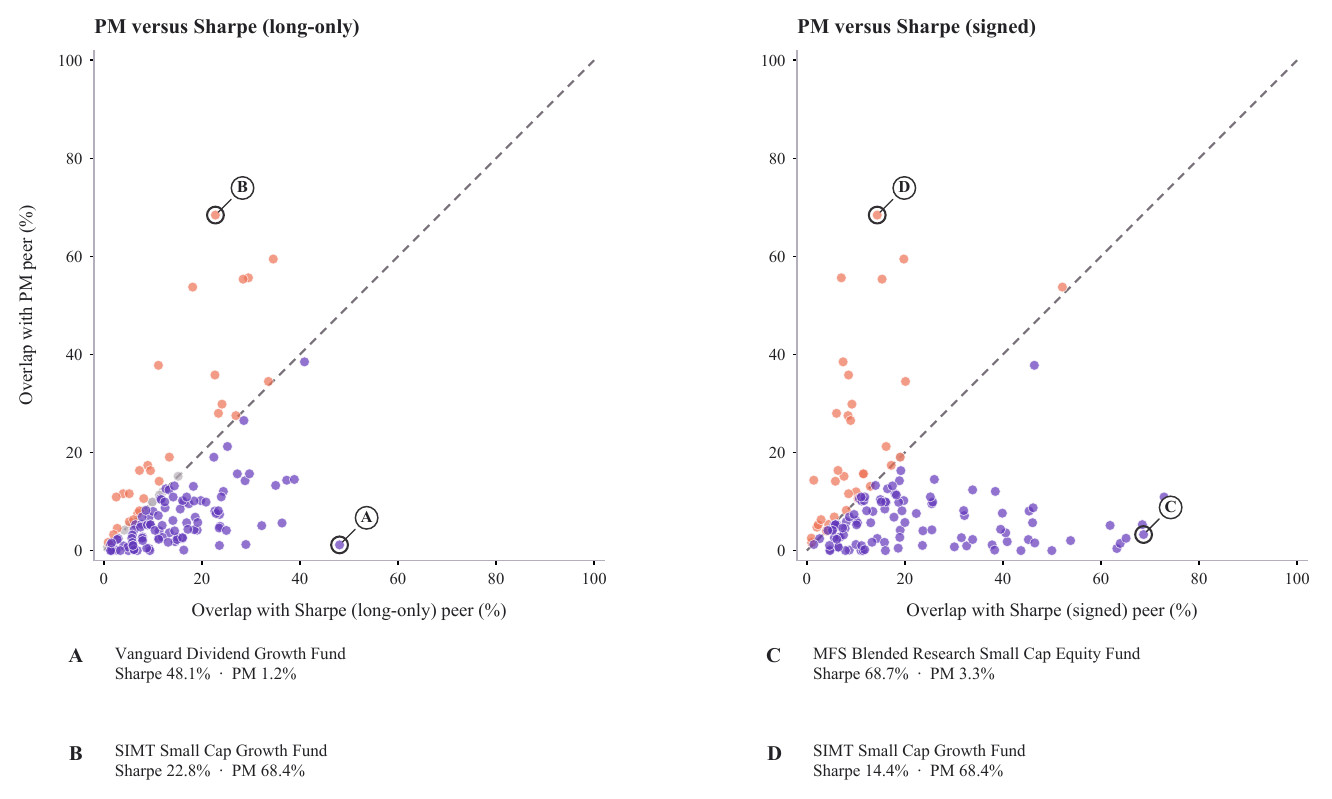}
    \caption{Later holdings overlap with the least similar peers
    selected by PM and Sharpe in the 2026 Q1 held-out sample.
    Each point represents one focal fund. We measure overlap by
    company size and industry.}
    \label{fig:least-peer-scatter-2026q1}
\end{figure}

\paragraph{Where do PM and Sharpe disagree?}
Figure~\ref{fig:least-peer-scatter-2026q1} plots one point for
each of the 141 held-out focal funds in 2026 Q1. Let
$\mathcal L_i^m$ denote the set of peers selected for focal fund
$i$ by method $m$. The coordinates of the point for fund $i$ are
\[
    x_i =
    \frac{100}{|\mathcal L_i^{\mathrm{Sharpe}}|}
    \sum_{i'\in\mathcal L_i^{\mathrm{Sharpe}}} H_{ii'},
    \qquad
    y_i =
    \frac{100}{|\mathcal L_i^{\mathrm{PM}}|}
    \sum_{i'\in\mathcal L_i^{\mathrm{PM}}} H_{ii'}.
\]
The left panel uses long-only Sharpe and the right panel uses
signed Sharpe. Each sum averages the individual holdings overlaps
when several peers tie for selection. Points below the diagonal
have $y_i<x_i$, so PM selects peers with lower later holdings
overlap for those focal funds.\\

Equation~\eqref{eq:least-similar-peer-overlap} averages these
coordinates across focal funds. In each panel, the mean of the
$x_i$ values gives the Sharpe result in Table~10, and the mean
of the $y_i$ values gives the PM result.

\begin{figure}[H]
    \centering
    \includegraphics[width=\linewidth]{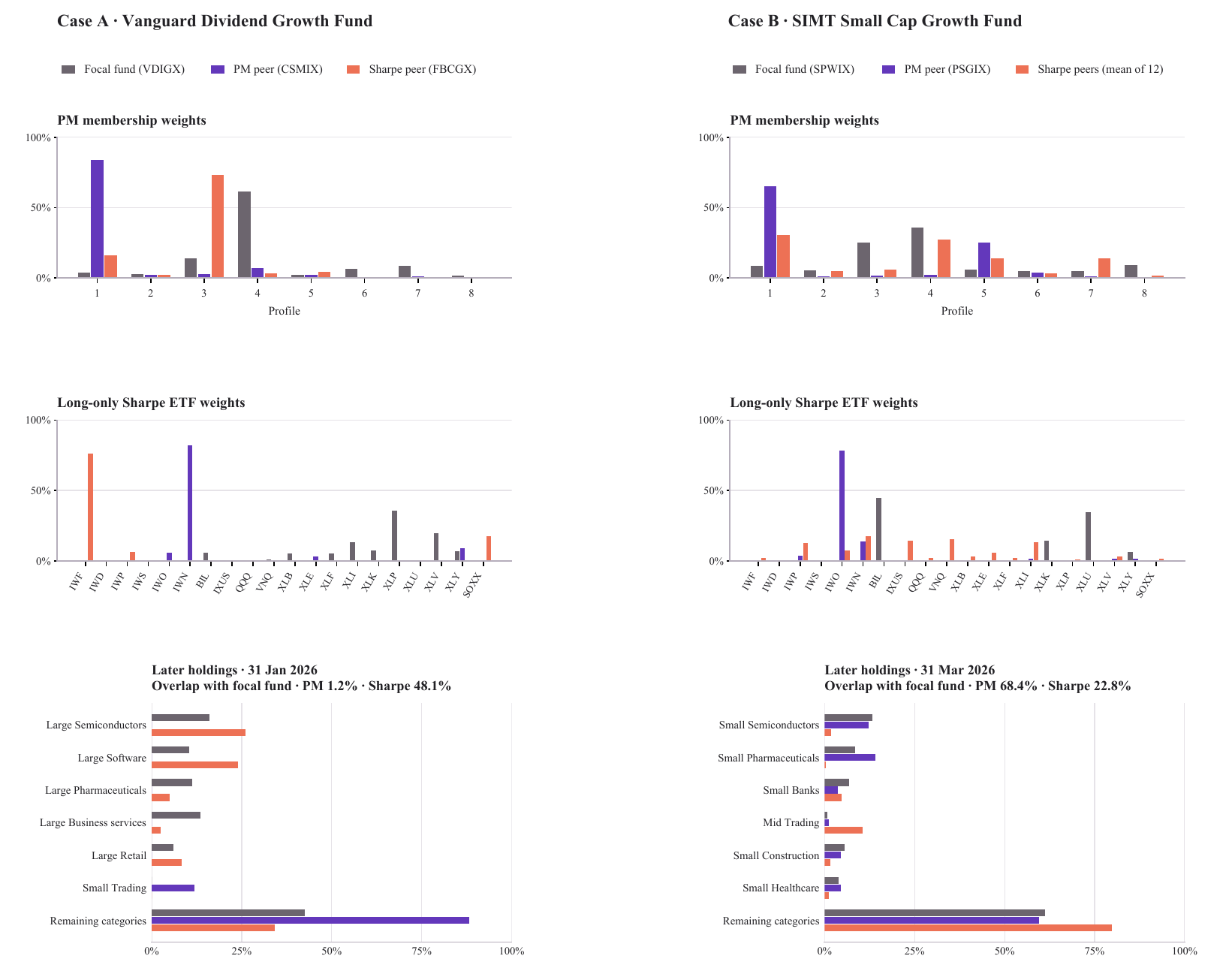}
    \caption{PM memberships, long-only Sharpe ETF weights, and later
    holdings for the focal funds and their selected peers in cases A
    and B. PM bars show posterior mean membership weights. In case B,
    the Sharpe-selected bars show average weights across the twelve
    tied peers. The reported $22.8\%$ is the average of their individual
    overlaps with the focal fund. The holdings panels show the six
    largest combined categories and group the remainder. Reported
    overlaps use all original categories.}
    \label{fig:least-peer-closeups-2026q1}
\end{figure}

\paragraph{What produces these differences?}
Figure~\ref{fig:least-peer-closeups-2026q1} examines cases A and B,
the largest differences in opposite directions in the long-only
Sharpe comparison. For Vanguard Dividend Growth Fund (case A),
PM selects Columbia Small Cap Value Fund I, with $1.2\%$ later
holdings overlap. Sharpe selects Fidelity Blue Chip Growth K6 Fund,
with $48.1\%$ overlap. For SIMT Small Cap Growth Fund (case B),
PM selects BlackRock Advantage Small Cap Growth Fund, with
$68.4\%$ overlap. The twelve peers tied for the lowest long-only
Sharpe score have an average overlap of $22.8\%$.

\paragraph{What if earlier holdings reports are available?}
If an investor can obtain sufficiently recent and detailed reports
for both funds at the decision date, selecting peers using those
reports gives the lowest later overlap in all three quarters.
Table~\ref{tab:least-peer-public-holdings} compares that approach
with the best result from the return-based methods on the same
eligible pairs. Selecting peers from earlier reports gives a
later overlap of $2.28\%$ to $2.86\%$ by size and industry and
$0.17\%$ to $0.21\%$ stock by stock.

\begin{table}[H]
\centering
\footnotesize
\setlength{\tabcolsep}{4pt}
\begin{tabular}{@{}lcccccc@{}}
\toprule
 & \multicolumn{3}{c}{Size and industry}
 & \multicolumn{3}{c}{Exact stocks} \\
\cmidrule(lr){2-4}\cmidrule(lr){5-7}
 & 2025 Q1 & 2025 Q2 & 2026 Q1 & 2025 Q1 & 2025 Q2 & 2026 Q1 \\
\midrule
Eligible focal funds & 154 & 152 & 139 & 164 & 161 & 147 \\
Eligible fund pairs & 3,643 & 3,219 & 2,840 & 4,128 & 3,623 & 3,163 \\
\midrule
Previously public holdings & \textbf{2.28} & \textbf{2.86} & \textbf{2.69} & \textbf{0.17} & \textbf{0.21} & \textbf{0.17} \\
Best returns-based method (PM) & 13.68 & 14.07 & 9.88 & 2.95 & 3.25 & 1.61 \\
\bottomrule
\end{tabular}
\caption{Average later holdings overlap (\%) when earlier holdings reports are available. Both rows use the same eligible pairs within each column.}
\label{tab:least-peer-public-holdings}
\end{table}

Appendix~\ref{app:peer-concentration} reports the holdings
concentration of the two-fund portfolios formed using these peers.

\input{Section_5_Three_Forecast_Questions}

\section*{Conclusion}

When an analyst has to choose peers from their return
histories, the way those histories are summarised matters.
Among families excluded from learning the latent return patterns,
PM gave the most accurate ordering of peers among the
return-based methods we tested. This held whether we
compared investments by company size and industry or
required the funds to own the same stocks. PM also gave
the highest average overlap for shortlists of five or ten highest-ranked
peers. Historical return correlation performed best
for three-peer shortlists evaluated by size and industry.\\

When each method selected its least similar peer, the
funds chosen by PM had the lowest average later holdings
overlap among the return-based methods. This gives an
analyst a way to identify funds with less duplication of
investments. Low overlap does not imply diversification, however. In the held-out sample, two-fund portfolios formed with these peers were more concentrated than those formed using return correlation (Appendix D). Assessing the risk of the combined portfolios would require an additional evaluation.\\

A ranking alone cannot tell an analyst whether two funds
are likely to share 20\% or 60\% of their holdings.
Historical reports from a subset of development funds
allowed us to estimate the relationship between the return
scores and the amount of overlap. Adding PM similarity to
five conventional scores reduced root mean squared
forecast error in our linear regressions for the same
historical fitting pairs, for other development funds,
and for funds from held-out families.\\

The size and direction of the forecasting gain depended
in part on the regression specification. In 2026~Q1,
adding PM lowered the root mean squared error of the
linear size-and-industry forecast for held-out families
from 17.75 to 16.39 percentage points. Under the spline
specification, the same addition raised that error by
0.65 points.\\

The practical question is what the analyst already knows.
In 2026~Q1, among held-out pairs with usable earlier reports,
carrying their previously reported size-and-industry overlap
forward gave a root mean squared error of 3.63 percentage
points. The best returns-only linear forecast on those
same pairs had an error of 16.47 points. PM's clearest use
in this study is therefore to compare funds whose recent
holdings cannot be compared directly.\\

Our evidence covers two decision dates, and most evaluated
held-out pairs had usable earlier reports. Further work
could follow more decision dates and examine funds for
which comparable holdings are unavailable in practice.
It could also test whether the value of the return scores
changes as the most recent public report grows older.

\appendix

\input{Fund_Portfolio_Roster_Appendix}

\section{Fitted PM parameters and latent return patterns}
\label{app:pm-return-patterns}

We report the two PM fits used in the peer analysis. Marginal WAIC
selected $K=11$ for the 2025 evaluations and $K=8$ for the 2026
evaluation. The entries below are posterior means from 800 retained
draws per fit, rounded to two decimal places. We align the profile
labels across draws before averaging and express the scales relative
to the final profile, so that $\rho_K=1$ in each fit.

\paragraph{2025 evaluations ($K=11$):}
\[
\begin{aligned}
\widehat{\boldsymbol a}
&=(0.83,\,0.87,\,0.68,\,0.21,\,0.24,\,0.52,\,0.23,\,0.26,\,0.30,\,0.42,\,0.56)^\top,\\
\widehat{\boldsymbol\rho}
&=(1.37,\,1.39,\,1.46,\,1.06,\,0.95,\,0.92,\,0.77,\,0.93,\,1.10,\,1.35,\,1.00)^\top.
\end{aligned}
\]

\paragraph{2026 evaluation ($K=8$):}
\[
\begin{aligned}
\widehat{\boldsymbol a}
&=(0.78,\,0.43,\,0.41,\,0.78,\,0.47,\,0.28,\,0.24,\,0.28)^\top,\\
\widehat{\boldsymbol\rho}
&=(2.98,\,1.40,\,3.71,\,3.14,\,2.05,\,1.35,\,1.94,\,1.00)^\top.
\end{aligned}
\]

\begin{figure}[H]
    \centering
    \includegraphics[width=0.7\linewidth]{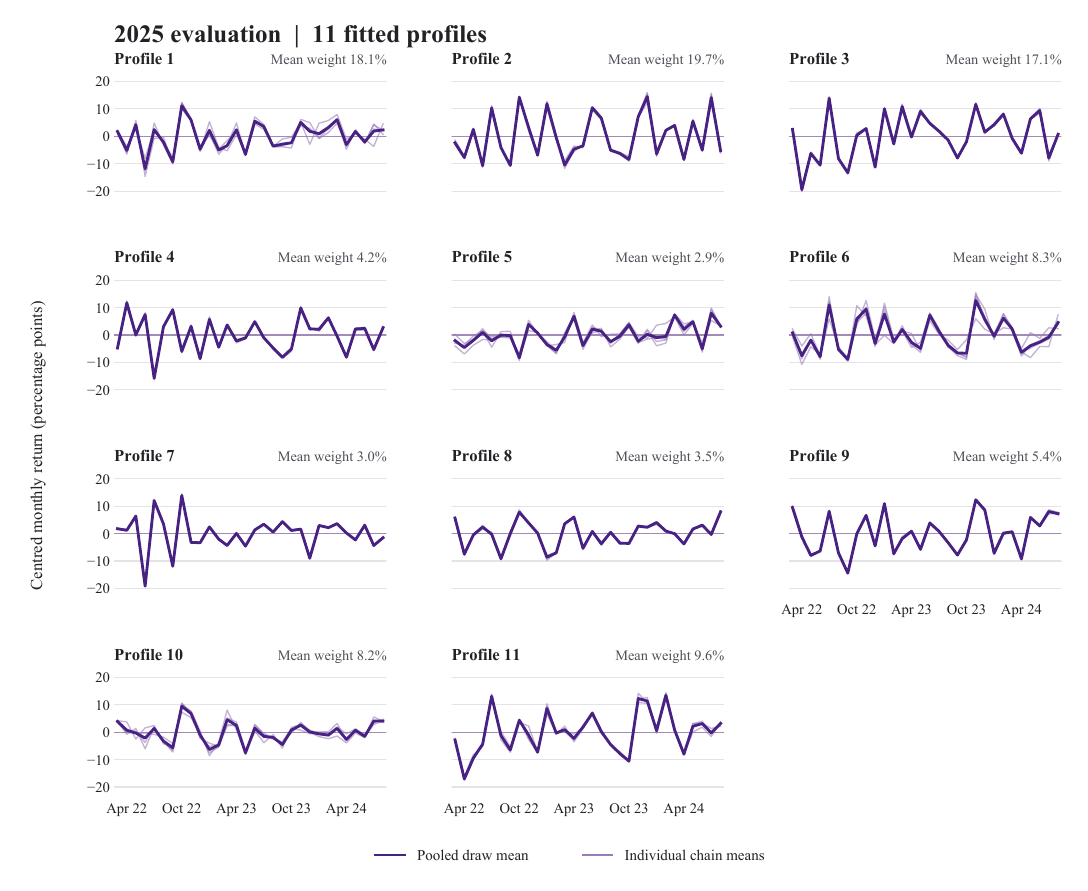}
    \caption{Estimated PM latent return patterns for the 2025 evaluations.
    The fit uses monthly returns for 145 development funds from
    March 2022 to August 2024.}
    \label{fig:pm-return-patterns-2025}
\end{figure}

\begin{figure}[H]
    \centering
    \includegraphics[width=0.7\linewidth]{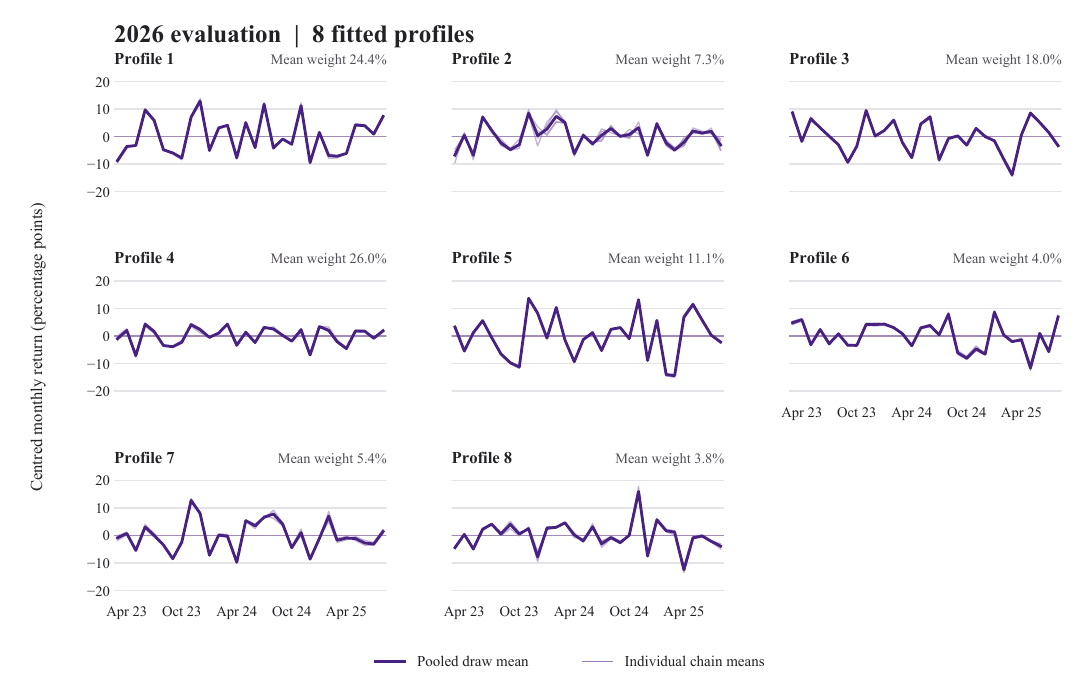}
    \caption{Estimated PM latent return patterns for the 2026 evaluation.
    The fit uses monthly returns for 144 development funds from
    March 2023 to August 2025.}
    \label{fig:pm-return-patterns-2026}
\end{figure}

Figures~\ref{fig:pm-return-patterns-2025} and
\ref{fig:pm-return-patterns-2026} show the estimated latent return patterns.
Each panel shows one profile $k$ and plots its monthly centred returns
$\lambda_{kj}$ across the 30-month estimation window. The dark line
shows the posterior mean across all four chains, and each thin line
shows the mean from one chain. Profile numbers refer to the profiles
within each fit.\\

The mean weight printed in each panel is the average of the
development funds' posterior mean weights on that profile:
\[
\bar{\tau}_k^{\mathrm{dev}}
=
\frac{1}{N_{\mathrm{dev}}}
\sum_{i\in\mathcal I_{\mathrm{dev}}}\widehat{\tau}_{ik},
\qquad
\widehat{\tau}_{ik}
=
\frac{1}{S_{\mathrm{dev}}}
\sum_{s=1}^{S_{\mathrm{dev}}}\tau_{ik}^{(s)}.
\]
Here, $\mathcal I_{\mathrm{dev}}$ contains the $N_{\mathrm{dev}}$
development funds used in that fit, and $S_{\mathrm{dev}}=800$.
For example, Profile~1 in the 2026 fit has a mean weight of $24.4\%$,
averaged across the 144 development funds.

\section{PM and Sharpe weights for held-out funds}
\label{app:held-out-fund-weights}

We show the weights estimated for the 2026 Q1 evaluation. The figures
include all 155 held-out funds with complete monthly returns from
March 2023 to August 2025. For each fund $i$, we show its eight posterior
mean PM membership weights $\widehat{\tau}_{ik}$ and its 20 long-only
Sharpe ETF weights $\widehat{w}_{i\ell}$. Each set of weights sums to one.

\subsection{Fund-by-fund comparison}

\begin{figure}[H]
    \centering
    \includegraphics[
        width=\linewidth,
        height=0.95\textheight,
        keepaspectratio
    ]{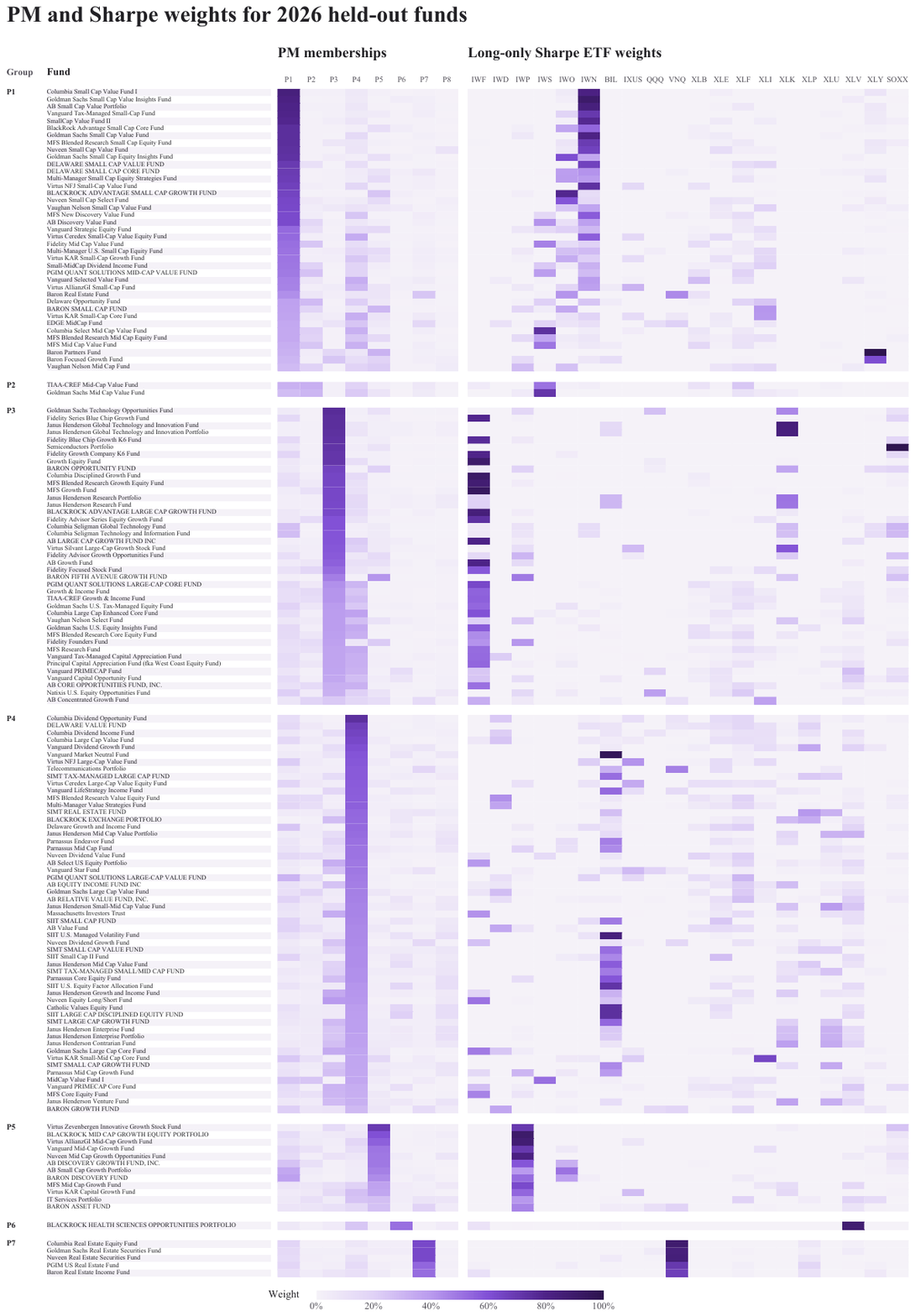}
    \caption{PM membership weights and long-only Sharpe ETF weights
    for the 155 held-out funds in the 2026 Q1 evaluation. The group
    label gives the profile with the largest PM membership weight
    for the funds in that group.}
    \label{fig:held-out-weight-heatmap}
\end{figure}

Figure~\ref{fig:held-out-weight-heatmap} shows both sets of weights
side by side. Each row corresponds to the same fund in both panels,
with its name listed on the left. We group funds by the profile on
which they have their largest PM membership weight. Within each
group, we order funds from highest to lowest on that weight.
The Sharpe panel follows the same order, so we can see whether
funds that place their largest PM weight on the same profile also
place weight on the same ETFs.

\subsection{Comparing the largest weight}

\begin{figure}[H]
    \centering
    \includegraphics[width=0.6\linewidth]
        {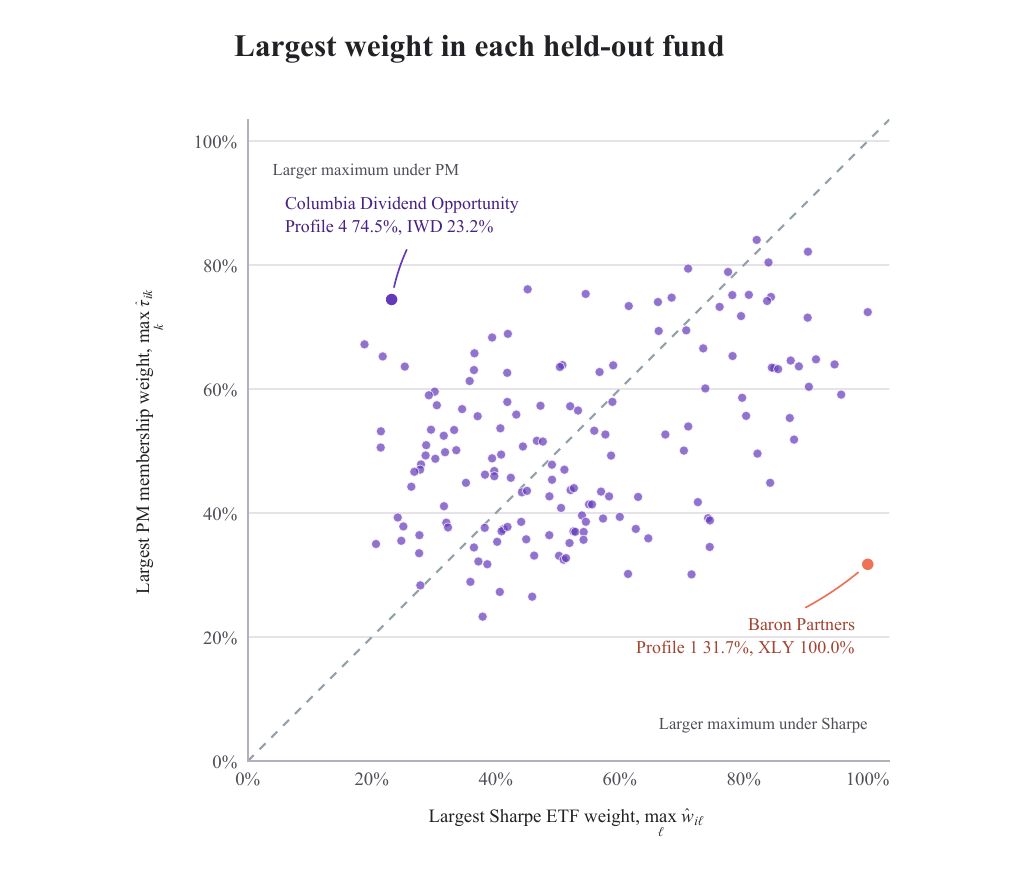}
    \caption{Largest PM membership weight and largest long-only
    Sharpe ETF weight for each held-out fund in the 2026 Q1 evaluation.
    Each point represents one fund. The dashed line marks equality,
    and the labels identify the largest gap in each direction.}
    \label{fig:held-out-largest-weight}
\end{figure}

Figure~\ref{fig:held-out-largest-weight} compares the largest
weight under each method for the same fund. The horizontal axis
shows $\max_{\ell=1,\ldots,20}\widehat{w}_{i\ell}$, the fund's largest
Sharpe ETF weight. The vertical axis shows
$\max_{k=1,\ldots,8}\widehat{\tau}_{ik}$, its largest PM membership
weight. Points on the diagonal have equal largest weights.
Above the diagonal, PM assigns a larger weight to its leading
profile. Below it, Sharpe assigns a larger weight to its leading ETF.\\

The labelled funds have the largest gaps in opposite directions: for Baron Partners Fund, Sharpe puts $100.0\%$ on XLY, while PM's
largest weight is $31.7\%$ on Profile~1. For Columbia Dividend
Opportunity Fund, PM puts $74.5\%$ on Profile~4, while Sharpe's
largest weight is $23.2\%$ on IWD. These examples show how differently
the two methods can distribute weights for the same fund.

\section{Holdings concentration of two-fund portfolios}
\label{app:peer-concentration}

\subsection{Measuring concentration}

We use the peers selected in Section~\ref{subsec:least-similar-peers}
to measure how evenly the combined portfolio is spread across its
holdings. Let $\omega$ be the share of money invested in focal fund $i$
and $1-\omega$ the share invested in peer $i'$. We evaluate 25/75, 50/50
and 75/25 allocations, with the focal fund's share listed first. Each
method uses the same peer selection for all three allocations. For
signed Sharpe, the ETF weights used to score peers may be negative.
The two funds receive positive allocations in every portfolio.\\

Let $h_{ig}$ and $h_{i'g}$ be the weights in the later holdings reports
for the two funds. Here $g$ indexes a size-and-industry category or
an individual stock, depending on the comparison. A fund's weight
is zero if it has no position in $g$. We calculate the Herfindahl
concentration index by squaring each combined weight and adding
the results.
\begin{equation}
    C_{ii'}(\omega)
    =
    \sum_{g=1}^{G}
    \left[\omega h_{ig}+(1-\omega)h_{i'g}\right]^2 .
    \nonumber
\end{equation}
Lower values indicate that the portfolio is spread more evenly.
A peer can hold entirely different stocks and still increase
concentration. For example, suppose the focal fund holds ten stocks
at $10\%$ each and the peer holds one different stock. A 50/50
portfolio holds $50\%$ in the peer's stock and $5\%$ in each of the
other ten stocks. Its concentration is
$0.50^2+10(0.05)^2=0.275$, compared with $0.10$ for the focal fund
on its own.\\

Using the notation in Section~\ref{subsec:least-similar-peers}, we
average across the equally likely peers in $\mathcal L_i$ and then
give each focal fund in $\mathcal I_{\mathrm{sel}}$ equal weight.
For the random ranking, all eligible peers are equally likely.
\begin{equation}
    \overline C(\omega)
    =
    \frac{1}{|\mathcal I_{\mathrm{sel}}|}
    \sum_{i\in\mathcal I_{\mathrm{sel}}}
    \frac{1}{|\mathcal L_i|}
    \sum_{i'\in\mathcal L_i} C_{ii'}(\omega).
    \nonumber
\end{equation}

\subsection{Results}

Table~\ref{tab:least-peer-development-concentration} shows that
return correlation produces the least concentrated portfolios for
all three allocations in both 2025 quarters, under both holdings
definitions. In 2026 Q1, the lowest concentration depends on the
allocation and the definition of holdings.

\begin{table}[H]
\centering
\footnotesize
\setlength{\tabcolsep}{4pt}
\begin{tabular}{@{}lcccccc@{}}
\toprule
 & \multicolumn{3}{c}{Size and industry}
 & \multicolumn{3}{c}{Exact stocks} \\
\cmidrule(lr){2-4}\cmidrule(lr){5-7}
 & 2025 Q1 & 2025 Q2 & 2026 Q1 & 2025 Q1 & 2025 Q2 & 2026 Q1 \\
\midrule
\multicolumn{7}{@{}l}{\textit{Panel A. 25/75 allocation}} \\
PM & 0.1282 & 0.1328 & 0.1132 & 0.0254 & 0.0263 & 0.0246 \\
Sharpe (long-only) & 0.0903 & 0.0932 & 0.0974 & 0.0209 & 0.0221 & 0.0208 \\
Sharpe (signed weights) & 0.0707 & 0.0657 & \textbf{0.0651} & 0.0210 & 0.0201 & 0.0220 \\
Return correlation & \textbf{0.0581} & \textbf{0.0549} & 0.0815 & \textbf{0.0164} & \textbf{0.0159} & 0.0223 \\
Random ranking & 0.0663 & 0.0666 & 0.0672 & 0.0175 & 0.0176 & \textbf{0.0184} \\
\midrule
\multicolumn{7}{@{}l}{\textit{Panel B. 50/50 allocation}} \\
PM & 0.0813 & 0.0838 & 0.0743 & 0.0173 & 0.0178 & 0.0172 \\
Sharpe (long-only) & 0.0652 & 0.0667 & 0.0680 & 0.0155 & 0.0161 & 0.0156 \\
Sharpe (signed weights) & 0.0611 & 0.0584 & 0.0590 & 0.0171 & 0.0166 & 0.0179 \\
Return correlation & \textbf{0.0514} & \textbf{0.0500} & 0.0639 & \textbf{0.0136} & \textbf{0.0134} & 0.0173 \\
Random ranking & 0.0578 & 0.0580 & \textbf{0.0585} & 0.0147 & 0.0148 & \textbf{0.0155} \\
\midrule
\multicolumn{7}{@{}l}{\textit{Panel C. 75/25 allocation}} \\
PM & 0.0690 & 0.0701 & 0.0674 & 0.0175 & 0.0177 & 0.0180 \\
Sharpe (long-only) & 0.0655 & 0.0662 & \textbf{0.0663} & 0.0172 & 0.0174 & \textbf{0.0177} \\
Sharpe (signed weights) & 0.0679 & 0.0671 & 0.0681 & 0.0187 & 0.0186 & 0.0196 \\
Return correlation & \textbf{0.0625} & \textbf{0.0622} & 0.0675 & \textbf{0.0167} & \textbf{0.0168} & 0.0189 \\
Random ranking & 0.0661 & 0.0663 & 0.0669 & 0.0174 & 0.0175 & 0.0184 \\
\bottomrule
\end{tabular}
\caption{Average concentration of the focal fund and its lowest-ranked peer in the development sample. The first number in each allocation is the share invested in the focal fund. Lower values indicate less concentration.}
\label{tab:least-peer-development-concentration}
\end{table}

In the held-out sample, return correlation gives the lowest
concentration in ten of the eighteen comparisons, and signed Sharpe
gives the lowest in the other eight
(Table~\ref{tab:least-peer-held-out-concentration}). For example,
in 2025 Q1 the peers selected by PM had less size-and-industry
overlap with their focal funds than those selected by signed Sharpe
($13.67\%$ versus $21.99\%$). The PM-selected peers had higher
concentration on their own ($0.1972$ versus $0.0793$), which helps
explain why the 50/50 portfolios were more concentrated under PM
($0.0817$ versus $0.0505$).

\begin{table}[H]
\centering
\footnotesize
\setlength{\tabcolsep}{4pt}
\begin{tabular}{@{}lcccccc@{}}
\toprule
 & \multicolumn{3}{c}{Size and industry}
 & \multicolumn{3}{c}{Exact stocks} \\
\cmidrule(lr){2-4}\cmidrule(lr){5-7}
 & 2025 Q1 & 2025 Q2 & 2026 Q1 & 2025 Q1 & 2025 Q2 & 2026 Q1 \\
\midrule
\multicolumn{7}{@{}l}{\textit{Panel A. 25/75 allocation}} \\
PM & 0.1238 & 0.1280 & 0.0944 & 0.0250 & 0.0260 & 0.0352 \\
Sharpe (long-only) & 0.0928 & 0.1071 & 0.1018 & 0.0280 & 0.0293 & 0.0404 \\
Sharpe (signed weights) & 0.0562 & \textbf{0.0543} & 0.0519 & 0.0170 & 0.0180 & \textbf{0.0140} \\
Return correlation & \textbf{0.0517} & 0.0549 & \textbf{0.0495} & \textbf{0.0122} & \textbf{0.0132} & 0.0216 \\
Random ranking & 0.0665 & 0.0680 & 0.0658 & 0.0199 & 0.0212 & 0.0224 \\
\midrule
\multicolumn{7}{@{}l}{\textit{Panel B. 50/50 allocation}} \\
PM & 0.0817 & 0.0845 & 0.0650 & 0.0182 & 0.0191 & 0.0233 \\
Sharpe (long-only) & 0.0684 & 0.0756 & 0.0709 & 0.0199 & 0.0211 & 0.0263 \\
Sharpe (signed weights) & 0.0505 & \textbf{0.0498} & \textbf{0.0478} & 0.0148 & 0.0157 & \textbf{0.0141} \\
Return correlation & \textbf{0.0484} & 0.0505 & 0.0484 & \textbf{0.0125} & \textbf{0.0134} & 0.0178 \\
Random ranking & 0.0581 & 0.0596 & 0.0574 & 0.0166 & 0.0177 & 0.0188 \\
\midrule
\multicolumn{7}{@{}l}{\textit{Panel C. 75/25 allocation}} \\
PM & 0.0708 & 0.0731 & 0.0637 & 0.0198 & 0.0210 & 0.0228 \\
Sharpe (long-only) & 0.0679 & 0.0711 & 0.0672 & 0.0206 & 0.0218 & 0.0240 \\
Sharpe (signed weights) & 0.0622 & \textbf{0.0629} & \textbf{0.0607} & 0.0191 & 0.0201 & \textbf{0.0206} \\
Return correlation & \textbf{0.0615} & 0.0634 & 0.0621 & \textbf{0.0183} & \textbf{0.0195} & 0.0218 \\
Random ranking & 0.0663 & 0.0681 & 0.0657 & 0.0199 & 0.0211 & 0.0225 \\
\bottomrule
\end{tabular}
\caption{Average concentration of the focal fund and its lowest-ranked peer in the held-out sample. The first number in each allocation is the share invested in the focal fund. Lower values indicate less concentration.}
\label{tab:least-peer-held-out-concentration}
\end{table}

\paragraph{Selection using earlier public holdings.}
On the held-out subset with usable earlier reports, we also measure
the concentration of portfolios formed using the peer with the
least overlap in those reports. A returns-based method produces
lower later concentration for every allocation, quarter and
holdings definition
(Table~\ref{tab:least-peer-public-concentration}).

\begin{table}[H]
\centering
\footnotesize
\setlength{\tabcolsep}{4pt}
\begin{tabular}{@{}lcccccc@{}}
\toprule
 & \multicolumn{3}{c}{Size and industry}
 & \multicolumn{3}{c}{Exact stocks} \\
\cmidrule(lr){2-4}\cmidrule(lr){5-7}
 & 2025 Q1 & 2025 Q2 & 2026 Q1 & 2025 Q1 & 2025 Q2 & 2026 Q1 \\
\midrule
Eligible focal funds & 154 & 152 & 139 & 164 & 161 & 147 \\
Eligible fund pairs & 3,643 & 3,219 & 2,840 & 4,128 & 3,623 & 3,163 \\
\midrule
\multicolumn{7}{@{}l}{\textit{Panel A. Selection using previously public holdings}} \\
Concentration (25/75) & 0.1301 & 0.1380 & 0.1285 & 0.0305 & 0.0328 & 0.0323 \\
Concentration (50/50) & 0.0797 & 0.0837 & 0.0789 & 0.0202 & 0.0216 & 0.0219 \\
Concentration (75/25) & 0.0669 & 0.0683 & 0.0663 & 0.0200 & 0.0212 & 0.0223 \\
\midrule
\multicolumn{7}{@{}l}{\textit{Panel B. Best result among the return-based methods}} \\
Concentration (25/75) & \textbf{0.0515} & \textbf{0.0541} & \textbf{0.0496} & \textbf{0.0122} & \textbf{0.0132} & \textbf{0.0140} \\
Concentration (50/50) & \textbf{0.0484} & \textbf{0.0494} & \textbf{0.0478} & \textbf{0.0125} & \textbf{0.0134} & \textbf{0.0141} \\
Concentration (75/25) & \textbf{0.0617} & \textbf{0.0618} & \textbf{0.0607} & \textbf{0.0183} & \textbf{0.0195} & \textbf{0.0206} \\
\bottomrule
\end{tabular}
\caption{Average combined holdings concentration on the held-out sample with usable earlier reports. Both panels use the same eligible pairs within each column. Panel B reports the lowest concentration among the returns-based methods for each allocation and quarter.}
\label{tab:least-peer-public-concentration}
\end{table}

\input{Appendix_Spline_Ridge_Three_Forecast_Questions}
\bibliographystyle{unsrtnat}

\bibliography{main}

\end{document}

%% file: Section_5_Three_Forecast_Questions.tex
\section{Predicting later holdings overlap}
\label{sec:holdings-overlap-prediction}

Section~\ref{sec:pmfund-results} asked which peer would hold
more or less in common with a fund. The same ranking could
be correct whether the two peers share 20\% and 10\% with
the fund, or 70\% and 60\%. Here we ask whether the scores
can also tell us \emph{how much} the funds will hold in
common.\\

Suppose we have monthly returns for many funds, but usable
historical holdings reports for only some of them. Can we
learn the shared latent return patterns from all those funds, use the reports
we do have to learn what PM similarity means for holdings
overlap, and then forecast overlap for i) the same pairs,
ii) for other development funds, and iii) for funds from held-out
families?\\

Take the 2025 forecasts as an example. We had monthly returns
for 148 development funds from March 2020 to February 2022,
so all 148 could help us learn the PM latent return patterns. Of
those funds, 60 formed pairs for which we could measure holdings
overlap on 31 March 2022. Those 60 funds supplied the 1,592
pairs used to fit the regression. For each pair, we knew two
things: how similar the funds looked from their earlier returns
and how much they actually held in common on 31 March. The
regression used these examples to estimate how the similarity
scores related to holdings overlap.\\

Now consider two funds from held-out families. At the December
2024 decision date, we took their similarity scores from
Section~\ref{subsec:peer-ranking-results}, calculated using
their March 2022-August 2024 returns. We put those scores
into the fitted regression to forecast how much the two funds
would hold in common. We checked that forecast against their
2025~Q1 and Q2 holdings reports.\\

We evaluate the forecasts first for pairs that also appeared
in the historical regression fit
(Section~\ref{subsec:overlap-forecast-development}), then for
pairs of development funds where neither fund appeared in that
fit (Section~\ref{subsec:overlap-forecast-other-development}),
and finally for pairs from held-out families
(Section~\ref{subsec:overlap-forecast-returns}).
\phantomsection
\label{subsec:overlap-forecast-method}

\paragraph{What we predict.}
For funds $i$ and $i'$ in quarter $t$, let $H_{ii',t}$ be their
later holdings overlap. We fit one regression for each measure in
Section~\ref{subsec:holdings-overlap}, using
$H_{ii',t}^{\mathrm{group}}$ for size-and-industry overlap and
$H_{ii',t}^{\mathrm{stock}}$ for exact-stock overlap. Each row in
the regression records the overlap for one fund pair in one quarter.
We count each pair once per quarter. If a pair appears in two evaluation
quarters, we assess its forecast against each quarter's overlap. We use the pair eligibility
rules from Section~\ref{subsec:peer-ranking-results}, including
the requirement that both holdings reports cover the same date.

\paragraph{The scores we put into the regression.}
We take the long-only Sharpe similarity score
$s_{ii'}^{\mathrm{Sharpe}}$ and the correlation of observed monthly
returns from Section~\ref{subsec:peer-ranking-results}. We also use
three scores based on the same return window. Let $\boldsymbol z_i$
be fund $i$'s centred monthly returns,
$\widehat{\boldsymbol\mu}_i^{\mathrm{Sharpe}}$ its fitted centred
returns, and
$\boldsymbol e_i^{\mathrm{Sharpe}}
=\boldsymbol z_i-\widehat{\boldsymbol\mu}_i^{\mathrm{Sharpe}}$
the return left over after the Sharpe fit. The five conventional
scores are
\[
\begin{array}{@{}ll@{}}
\text{Overlap of the long-only Sharpe ETF weights}
  & s_{ii'}^{\mathrm{Sharpe}} \\[2pt]
\text{Negative distance between Sharpe fitted returns}
  & -\|\widehat{\boldsymbol\mu}_i^{\mathrm{Sharpe}}
      -\widehat{\boldsymbol\mu}_{i'}^{\mathrm{Sharpe}}\|_2/\sqrt J \\[2pt]
\text{Correlation of observed returns}
  & \operatorname{corr}(\boldsymbol z_i,\boldsymbol z_{i'}) \\[2pt]
\text{Negative distance between observed returns}
  & -\|\boldsymbol z_i-\boldsymbol z_{i'}\|_2/\sqrt J \\[2pt]
\text{Correlation of Sharpe residuals}
  & \operatorname{corr}(\boldsymbol e_i^{\mathrm{Sharpe}},
                         \boldsymbol e_{i'}^{\mathrm{Sharpe}}).
\end{array}
\]
Let $J$ be the number of months in the return window.
Dividing the Euclidean distance by $\sqrt J$ gives the root
mean squared difference across months. Its negative is higher
for two funds with closer returns.\\

The model with PM adds membership overlap as a sixth score.
We use $s_{ii'}^{\mathrm{PM,dev}}$ for development pairs and
$s_{ii'}^{\mathrm{PM,test}}$ for held-out pairs, as in the peer
rankings in Section~\ref{subsec:peer-ranking-results}. We also fit
three models that each use one score. The scores are PM similarity,
long-only Sharpe similarity and historical return correlation. Our simplest
benchmark averages the observed holdings overlaps of the development
pairs used to fit the regression and forecasts that average for every
pair in the evaluation.

\paragraph{How we fit the regression.}
Let $\boldsymbol x_{ii',t}$ contain the scores for pair $(i,i')$ in
quarter $t$. Let $\mathcal D_{\mathrm{fit}}$ contain the development
observations used to fit the regression, with
$n_{\mathrm{fit}}=|\mathcal D_{\mathrm{fit}}|$. We use ordinary
least squares (OLS) to estimate the intercept $\alpha$ and the
coefficients $\boldsymbol\gamma$,
\begin{equation}
(\widehat\alpha,\widehat{\boldsymbol\gamma})
=
\underset{\alpha,\boldsymbol\gamma}{\arg\min}
\frac{1}{n_{\mathrm{fit}}}
\sum_{(i,i',t)\in\mathcal D_{\mathrm{fit}}}
\left(H_{ii',t}-\alpha-
\boldsymbol x_{ii',t}^{\top}\boldsymbol\gamma\right)^2 .
\nonumber
\end{equation}
Each score has one coefficient. We fit a separate set of coefficients
for each model, holdings measure and decision date.

\paragraph{What data we use at each decision date.}
Table~\ref{tab:overlap-forecast-timeline} shows which data we use
to fit the regressions and which data we use to check their
forecasts. We start with the development sample from
Section~\ref{subsec:peer-ranking-results}. Every development fund
with complete returns in the earlier window helps us estimate the
PM return patterns. The regression uses a subset of those funds
because we also need to know how much each pair held in common.
We use the same cross-family pairing rule as in
Section~\ref{subsec:peer-ranking-results}: a pair enters the
regression if the two funds come from different development
families and both have usable reports showing what they held on
the specified March date.\\

For the 2025 forecasts, we estimate PM using the returns of 148
development funds from March 2020 to February 2022. Of those
funds, 60 form the 1,592 pairs for which we can measure holdings
overlap on 31 March 2022. The reports were filed between 23 and
31 May 2022. For the 2026 forecast, we estimate PM using the
returns of 147 development funds from March 2020 to February 2023.
Of those funds, 50 form the 1,097 pairs for which we can measure
holdings overlap on 31 March 2023. The reports were filed between
22 and 26 May 2023.

\begin{table}[H]
\centering
\small
\setlength{\tabcolsep}{4pt}
\begin{tabular}{@{}ccccc@{}}
\toprule
& \multicolumn{2}{c}{%
  $\overbrace{\hspace{0.33\linewidth}}^{\text{\small\bfseries Fit the regression}}$}
& \multicolumn{2}{c@{}}{%
  $\overbrace{\hspace{0.35\linewidth}}^{\text{\small\bfseries Forecast with the fitted regression}}$} \\[2pt]
\shortstack{Decision\\date}
& \shortstack{Returns used\\to calculate scores}
& \shortstack{Holdings date\\for fitting}
& \shortstack{Returns used\\to calculate scores}
& \shortstack{Holdings quarters\\for evaluation} \\
\midrule
31 Dec.\ 2024
& \shortstack{Mar.\ 2020--Feb.\ 2022\\24 months, $K=6$}
& 31 Mar.\ 2022
& \shortstack{Mar.\ 2022--Aug.\ 2024\\30 months, $K=11$}
& 2025 Q1 and Q2 \\[4pt]
31 Dec.\ 2025
& \shortstack{Mar.\ 2020--Feb.\ 2023\\36 months, $K=11$}
& 31 Mar.\ 2023
& \shortstack{Mar.\ 2023--Aug.\ 2025\\30 months, $K=8$}
& 2026 Q1 \\
\bottomrule
\end{tabular}
\caption{Return windows and holdings dates for fitting and forecasting.
The two return windows in each row have no months in common.
At the December 2024 decision date, we make one forecast per pair
and check it against holdings in both 2025 quarters whenever the
pair is eligible.}
\label{tab:overlap-forecast-timeline}
\end{table}

Each eligible historical pair contributes one row to the regression.
Its inputs are the similarity scores calculated from the earlier
return window. For PM, we use the development pair's membership
overlap score, $s_{ii'}^{\mathrm{PM,dev}}$, as in
Section~\ref{subsec:peer-ranking-results}. The outcome is the
pair's holdings overlap on the March date, one month after the
return window ends. At each decision date, we fit each regression
separately for size-and-industry overlap and exact-stock overlap.
For a given regression and holdings measure, we use the same
fitted coefficients for all three evaluations. Each pair
supplies its own similarity scores.\\

For each earlier return window, we choose the number of PM patterns
by minimising marginal WAIC over $K=2,\ldots,15$ using the
development returns in that window. This gives $K=6$ for the
24-month window ending in February 2022 and $K=11$ for the
36-month window ending in February 2023. To make the forecasts,
we use the scores already calculated in
Section~\ref{subsec:peer-ranking-results}. Those PM scores use
$K=11$ for March 2022-August 2024 and $K=8$ for
March 2023-August 2025.

\begin{figure}[H]
    \centering
    \includegraphics[width=0.7\linewidth]{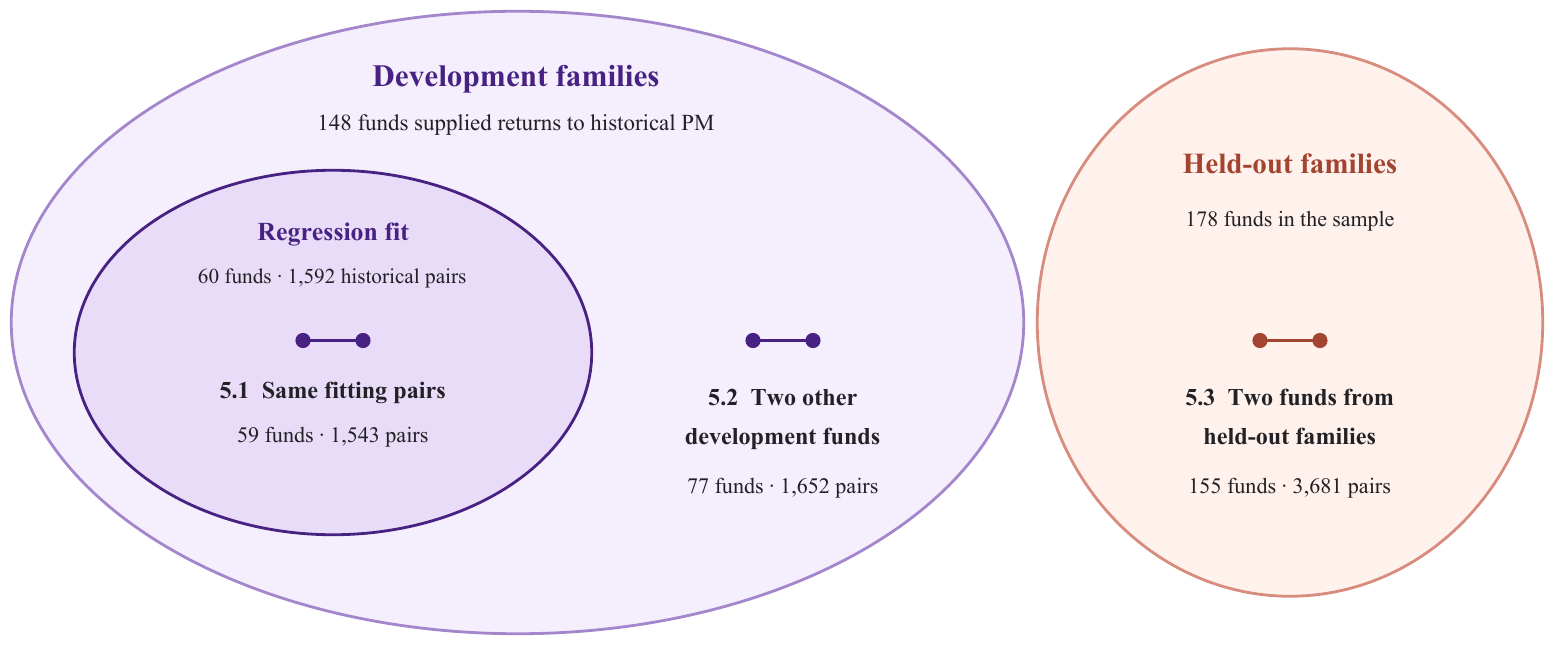}
    \caption{Which fund pairs enter the three forecast evaluations?
    Each pair of connected dots represents two funds from different
    families. Section~\ref{subsec:overlap-forecast-development}
    follows pairs that appeared together in the historical regression
    fit. Section~\ref{subsec:overlap-forecast-other-development}
    uses pairs of development funds where neither fund appeared in
    that fit. Section~\ref{subsec:overlap-forecast-returns} uses
    pairs from held-out families. Evaluation counts are for
    size-and-industry holdings overlap in 2025~Q1.}
    \label{fig:overlap-forecast-groups}
\end{figure}

\paragraph{Which pairs enter each evaluation.}
We use the same development and held-out families as in
Section~\ref{subsec:peer-ranking-results}.
Figure~\ref{fig:overlap-forecast-groups} uses the 2025~Q1
size-and-industry comparison to show where each group of pairs
comes from. We first follow the same pairs used to fit the
regression, then consider pairs of two other development funds,
and finally consider pairs from held-out families.
Table~\ref{tab:overlap-forecast-sample-counts} gives the number
of funds and pairs in each group for all three quarters and
both holdings measures.

\emph{First, can we forecast later overlap for the same pairs used
to fit the regression?} We follow a pair only if the same two
funds appeared together in the historical regression fit and have
eligible holdings reports for the later quarter. For example, in
2025~Q1, 59 of the 60 funds used to fit the regression can be
compared again with at least one of their original partners.
They form 1,543 pairs that appear in both fitting and evaluation.\\

\emph{Second, can we forecast overlap for two other development
funds?} Here, neither fund in the pair appeared in any pair used
to fit that decision date's regression. Their returns could still
have helped us learn the latent PM patterns. A pair with one fund
used to fit the regression and one other development fund falls
outside both the first and second evaluations.\\

\emph{Third, can we forecast overlap for funds from held-out
families?} Here, both funds come from families held out when we
learned the PM patterns and fitted the regression. We use each
fund's own past returns to estimate its membership weights on the
development patterns, as described in
Section~\ref{subsec:held-out-memberships}. We calculate the pair's
PM score as in Section~\ref{subsec:membership-overlap} and use
its later holdings reports to check the forecast.

\begin{table}[H]
\centering
\small
\setlength{\tabcolsep}{4pt}
\begin{tabular}{@{}ccccc@{}}
\toprule
\shortstack{Evaluation\\quarter}
& \shortstack{Holdings\\measure}
& \shortstack{Same pairs\\used in fitting}
& \shortstack{Other\\development funds}
& \shortstack{Funds from\\held-out families} \\
\midrule
2025 Q1 & Size and industry & 59 (1,543) & 77 (1,652) & 155 (3,681) \\
        & Exact stocks      & 59 (1,543) & 83 (1,747) & 164 (4,128) \\
\addlinespace
2025 Q2 & Size and industry & 58 (1,495) & 78 (1,668) & 154 (3,290) \\
        & Exact stocks      & 58 (1,495) & 82 (1,696) & 161 (3,623) \\
\addlinespace
2026 Q1 & Size and industry & 49 (1,050) & 77 (1,617) & 141 (2,917) \\
        & Exact stocks      & 49 (1,050) & 81 (1,681) & 147 (3,163) \\
\bottomrule
\end{tabular}
\caption{Funds and pairs used to evaluate the three forecast
questions. Each entry gives the number of distinct funds, with
the number of eligible pairs in parentheses. A fund is counted
once per entry even if it appears in several pairs.}
\label{tab:overlap-forecast-sample-counts}
\end{table}

\paragraph{How we make and check a forecast.}
We apply the fitted coefficients to each evaluation pair's scores.
Holdings overlap ranges from $0$ to $1$, so we set forecasts below
$0$ to $0$ and those above $1$ to $1$,
\[
\widehat H_{ii',t}=
\min\left\{1,\max\left\{0,\widehat\alpha+
\boldsymbol x_{ii',t}^{\top}\widehat{\boldsymbol\gamma}
\right\}\right\}.
\]
We then compare $\widehat H_{ii',t}$ with the overlap $H_{ii',t}$
in the later reports. Let $\mathcal E_t$ be the eligible evaluation
pairs in quarter $t$ for the chosen sample and holdings measure. We
give each pair equal weight and report the root mean squared error
(RMSE),
\begin{equation}
\operatorname{RMSE}_t
=
100\sqrt{\frac{1}{|\mathcal E_t|}
\sum_{(i,i')\in\mathcal E_t}
\bigl(\widehat H_{ii',t}-H_{ii',t}\bigr)^2}.
\nonumber
\end{equation}
We also report changes in mean absolute error (MAE), which averages
$100|\widehat H_{ii',t}-H_{ii',t}|$ over the same pairs. Both errors
are in percentage points of overlap. Squaring the errors gives larger
misses more weight in RMSE. \\

Appendix~\ref{app:overlap-spline-ridge}
repeats the comparisons using quadratic splines fitted by ridge
regression.

\subsection{Can we forecast later overlap for the same fund pairs?}
\label{subsec:overlap-forecast-development}

We forecast overlap for the exact pairs whose earlier holdings
we used to estimate the regression coefficients. For example,
suppose a pair contributed its March 2023 holdings overlap to
the regression fit. We take that pair's updated similarity scores
from Section~\ref{subsec:peer-ranking-results}, based on March
2023-August 2025 returns, and compare the forecast with what
the same two funds reported in 2026~Q1.\\

Adding PM to the five conventional scores lowers RMSE and MAE
for both holdings measures in all three quarters
(Tables~\ref{tab:overlap-forecast-development}
and~\ref{tab:overlap-forecast-sensitivity}). The 2025 RMSE
reductions range from $0.08$ to $0.27$ percentage points. In
2026~Q1, RMSE falls from $15.78$ to $14.62$ points for size
and industry and from $9.25$ to $8.92$ points for exact stocks.
For exact-stock overlap in both 2025 quarters, long-only Sharpe
alone gives the lowest RMSE across the models.

\begin{table}[!htbp]
\centering
\small
\setlength{\tabcolsep}{4pt}
\begin{tabular}{@{}lcccccc@{}}
\toprule
& \multicolumn{3}{c}{Size and industry} & \multicolumn{3}{c}{Exact stocks} \\
\cmidrule(lr){2-4}\cmidrule(lr){5-7}
& 2025 Q1 & 2025 Q2 & 2026 Q1 & 2025 Q1 & 2025 Q2 & 2026 Q1 \\
\midrule
Evaluation pairs & 1,543 & 1,495 & 1,050 & 1,543 & 1,495 & 1,050 \\
\midrule
Development mean & 19.93 & 20.10 & 19.22 & 10.78 & 11.20 & 10.55 \\
Long-only Sharpe only & 16.10 & 16.34 & 15.39 & \textbf{9.66} & \textbf{10.11} & 9.28 \\
Return correlation only & 19.54 & 19.90 & 18.65 & 10.74 & 11.18 & 10.48 \\
PM only & 17.02 & 17.32 & 15.08 & 10.05 & 10.50 & 9.41 \\
Conventional returns & 15.86 & 16.12 & 15.78 & 9.84 & 10.29 & 9.25 \\
Conventional returns $+$ PM & \textbf{15.59} & \textbf{15.86} & \textbf{14.62} & 9.74 & 10.22 & \textbf{8.92} \\
\bottomrule
\end{tabular}
\caption{OLS forecasts of later holdings overlap for the same fund pairs used to fit the regression.
Values below the pair counts are RMSEs in percentage
points. Each evaluation pair receives equal weight. Bold marks the
lowest RMSE in each column.}
\label{tab:overlap-forecast-development}
\end{table}

\subsection{Can we forecast later overlap for other development funds?}
\label{subsec:overlap-forecast-other-development}

Here both funds come from the development sample used in
Section~\ref{subsec:peer-ranking-results}, and neither fund
appeared in a pair used to estimate the regression coefficients.
Their returns can contribute to learning the shared PM patterns.
We apply the fitted equations to these pairs' Section~\ref{subsec:peer-ranking-results}
scores and check the forecasts against their later holdings reports.\\

Adding PM lowers both errors for both holdings measures in all
three quarters. In 2026~Q1, size-and-industry RMSE falls by
$2.07$ percentage points and exact-stock RMSE falls by $0.39$
points.
The conventional scores plus PM give the lowest RMSE in all
six comparisons for this group (Table~\ref{tab:overlap-forecast-other-development}).

\begin{table}[H]
\centering
\small
\setlength{\tabcolsep}{4pt}
\begin{tabular}{@{}lcccccc@{}}
\toprule
& \multicolumn{3}{c}{Size and industry} & \multicolumn{3}{c}{Exact stocks} \\
\cmidrule(lr){2-4}\cmidrule(lr){5-7}
& 2025 Q1 & 2025 Q2 & 2026 Q1 & 2025 Q1 & 2025 Q2 & 2026 Q1 \\
\midrule
Evaluation pairs & 1,652 & 1,668 & 1,617 & 1,747 & 1,696 & 1,681 \\
\midrule
Development mean & 21.03 & 20.94 & 21.76 & 14.26 & 14.18 & 15.40 \\
Long-only Sharpe only & 16.81 & 16.78 & 15.99 & 13.03 & 12.94 & 13.41 \\
Return correlation only & 20.55 & 20.48 & 21.07 & 14.21 & 14.12 & 15.25 \\
PM only & 17.71 & 17.67 & 15.49 & 13.22 & 13.12 & 13.58 \\
Conventional returns & 16.69 & 16.68 & 15.91 & 13.08 & 12.99 & 13.22 \\
Conventional returns $+$ PM & \textbf{16.33} & \textbf{16.31} & \textbf{13.85} & \textbf{12.95} & \textbf{12.86} & \textbf{12.83} \\
\bottomrule
\end{tabular}
\caption{OLS forecasts of later holdings overlap for pairs of other development funds.
Values below the pair counts are RMSEs in percentage
points. Bold marks the
lowest RMSE in each column.}
\label{tab:overlap-forecast-other-development}
\end{table}

\subsection{Can we forecast later overlap for held-out families?}
\label{subsec:overlap-forecast-returns}

We apply the same fitted regressions to held-out pairs using
their scores from Section~\ref{subsec:peer-ranking-results}.
To obtain $s_{ii'}^{\mathrm{PM,test}}$, we use each fund's own
past returns to estimate its membership weights on the latent PM patterns
learned from the development funds. We then average membership
overlap across draws as in Section~\ref{subsec:membership-overlap}.
The held-out families supply the returns used to score their pairs
and the later reports used to check their forecasts. The
development families still supply the shared PM parameters and the
regression coefficients.\\

PM alone has lower RMSE than long-only Sharpe alone for both
holdings measures in all three quarters
(Table~\ref{tab:overlap-forecast-returns}). Adding PM to the five
conventional scores lowers size-and-industry RMSE from $19.90$
to $18.90$ points in 2025~Q1, from $20.71$ to $19.93$ points in
2025~Q2, and from $17.75$ to $16.39$ points in 2026~Q1. For exact
stocks, RMSE falls by $0.36$, $0.41$ and $0.41$ points,
respectively. For the exact-stock forecasts in 2025, MAE rises
slightly even as RMSE falls
(Table~\ref{tab:overlap-forecast-sensitivity}).

\begin{table}[!htbp]
\centering
\small
\setlength{\tabcolsep}{4pt}
\begin{tabular}{@{}lcccccc@{}}
\toprule
& \multicolumn{3}{c}{Size and industry} & \multicolumn{3}{c}{Exact stocks} \\
\cmidrule(lr){2-4}\cmidrule(lr){5-7}
& 2025 Q1 & 2025 Q2 & 2026 Q1 & 2025 Q1 & 2025 Q2 & 2026 Q1 \\
\midrule
Evaluation pairs & 3,681 & 3,290 & 2,917 & 4,128 & 3,623 & 3,163 \\
\midrule
Development mean & 20.03 & 20.34 & 20.58 & 11.40 & 12.12 & 12.34 \\
Long-only Sharpe only & 18.08 & 18.67 & 17.72 & 10.78 & 11.54 & 11.30 \\
Return correlation only & 22.68 & 23.30 & 20.37 & 11.74 & 12.54 & 12.27 \\
PM only & \textbf{17.79} & \textbf{18.23} & 17.37 & 10.63 & 11.32 & 11.10 \\
Conventional returns & 19.90 & 20.71 & 17.75 & 10.84 & 11.60 & 11.22 \\
Conventional returns $+$ PM & 18.90 & 19.93 & \textbf{16.39} & \textbf{10.48} & \textbf{11.18} & \textbf{10.81} \\
\bottomrule
\end{tabular}
\caption{OLS forecasts of later holdings overlap for pairs from held-out families.
Values below the pair counts are RMSEs in percentage
points. Bold marks the
lowest RMSE in each column.}
\label{tab:overlap-forecast-returns}
\end{table}

\begin{table}[H]
\centering
\small
\setlength{\tabcolsep}{4pt}
\begin{tabular}{@{}llcrr@{}}
\toprule
Evaluation & Holdings measure & Quarter & $\Delta$RMSE & $\Delta$MAE \\
\midrule
Same fitting pairs & Size and industry & 2025 Q1 & $-0.27$ & $-0.21$ \\
 &  & 2025 Q2 & $-0.27$ & $-0.23$ \\
 &  & 2026 Q1 & $-1.15$ & $-1.54$ \\
 & Exact stocks & 2025 Q1 & $-0.10$ & $-0.23$ \\
 &  & 2025 Q2 & $-0.08$ & $-0.25$ \\
 &  & 2026 Q1 & $-0.33$ & $-0.63$ \\
\midrule
Other development funds & Size and industry & 2025 Q1 & $-0.35$ & $-0.53$ \\
 &  & 2025 Q2 & $-0.36$ & $-0.53$ \\
 &  & 2026 Q1 & $-2.07$ & $-2.44$ \\
 & Exact stocks & 2025 Q1 & $-0.13$ & $-0.22$ \\
 &  & 2025 Q2 & $-0.13$ & $-0.22$ \\
 &  & 2026 Q1 & $-0.39$ & $-0.81$ \\
\midrule
Held-out & Size and industry & 2025 Q1 & $-1.01$ & $-0.46$ \\
 &  & 2025 Q2 & $-0.78$ & $-0.29$ \\
 &  & 2026 Q1 & $-1.37$ & $-1.36$ \\
 & Exact stocks & 2025 Q1 & $-0.36$ & $+0.08$ \\
 &  & 2025 Q2 & $-0.41$ & $+0.07$ \\
 &  & 2026 Q1 & $-0.41$ & $-0.53$ \\
\bottomrule
\end{tabular}
\caption{Change in forecast error after adding PM to the five conventional
return scores in the OLS regression, in percentage points.
Negative values indicate a reduction in error.}
\label{tab:overlap-forecast-sensitivity}
\end{table}

\begin{figure}[H]
    \centering
    \includegraphics[width=0.7\linewidth]{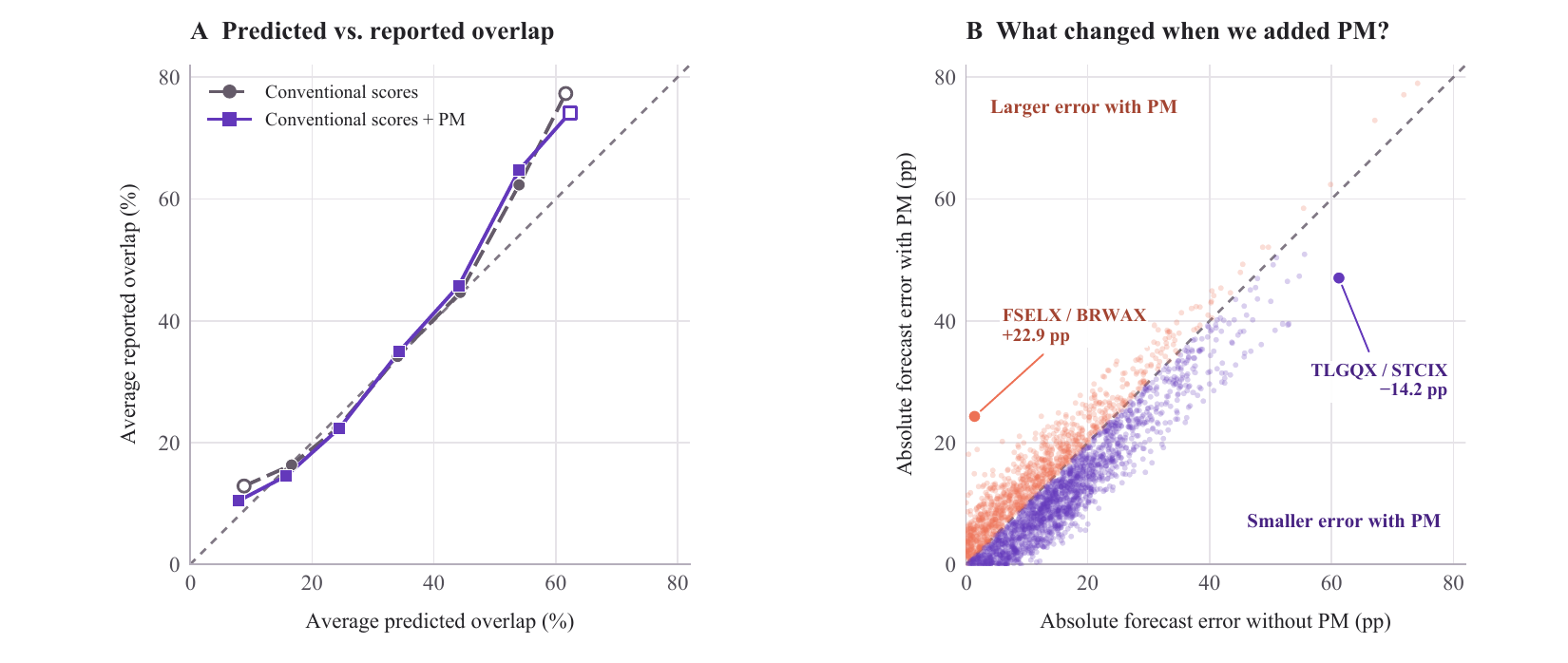}
    \caption{OLS forecasts of size-and-industry holdings overlap
    for held-out fund pairs in 2026~Q1. In Panel~A, the diagonal
    shows where average predicted and reported overlap are equal.
    Hollow markers indicate forecast bands with fewer than 25
    pairs. In Panel~B, each point represents one fund pair and
    the diagonal shows equal absolute forecast errors. The ticker
    labels identify the pairs with the largest reduction and
    largest increase in absolute error after adding PM.}
    \label{fig:overlap-forecasts-2026q1}
\end{figure}

\paragraph{Which pairs get better forecasts when we add PM?}
Figure~\ref{fig:overlap-forecasts-2026q1} shows how adding PM
changes the OLS forecasts for the 2,917 held-out fund pairs in
the 2026~Q1 size-and-industry comparison. Panel~A groups pairs
into 10-percentage-point bands based on their predicted overlap,
separately for each model. Within each band, we compare the
average forecast with the average reported overlap. Both models
underestimate overlap on average in the highest forecast band,
which contains relatively few pairs.\\

Panel~B compares the two absolute forecast errors for each
pair. Points below the diagonal show where adding PM brings the
forecast closer to the reported overlap. This occurs for 1,806
pairs ($61.9\%$), and the overall RMSE falls from $17.75$ to
$16.39$ percentage points. Among individual pairs, the largest
reduction in absolute error is $14.2$ percentage points and the
largest increase is $22.9$ percentage points.

\paragraph{Does the regression specification change the results?}
In 2026~Q1, adding PM reduces both RMSE and MAE under OLS
for both holdings measures in all three evaluation groups. The spline-ridge results
vary by evaluation group. In 2026~Q1, adding PM lowers
size-and-industry RMSE for other development funds, while it
raises that error for the same fitting pairs and for held-out
families. For held-out exact stocks, spline-ridge RMSE falls
by $0.15$ points and MAE rises by $0.09$ points.
Table~\ref{tab:overlap-forecast-2026-specification} in
Appendix~\ref{app:overlap-spline-ridge} gives the full comparison.

\paragraph{What if earlier holdings reports are available?}
\label{subsec:overlap-forecast-earlier-holdings}

For held-out pairs with usable reports at the decision date, we
compare the return-based forecasts with a forecast that carries
earlier reported overlap forward. Let $H_{ii'}^{\mathrm{early}}$
denote the overlap calculated from the reports selected in
Section~\ref{subsec:peer-information}. The corresponding forecast
is $\widehat H_{ii',t}=H_{ii'}^{\mathrm{early}}$. We score all
forecasts on the same pairs, for which both earlier and later
holdings reports are available.\\

Consider the Columbia Seligman Technology and Information Fund
(SLMCX) and the MFS Blended Research Growth Equity Fund (BRWAX).
At the 31 December 2025 decision date, we use their returns from
March 2023 to August 2025 to calculate the five conventional
scores and PM similarity. We plug these scores into the OLS
regression fitted on the historical development pairs. This
gives a forecast of $39.34\%$ overlap by size and industry.\\

The latest reports available at the decision date showed what
both funds held on 31 August 2025. MFS filed its report on
24 October 2025 and Columbia filed on 28 October 2025. Their
reported overlap was $61.35\%$, which we use as the carry-forward
forecast. The later reports showed what both funds held on 28 February
2026 and were filed on 24 April by MFS and 27 April by Columbia.
Their later overlap was $54.64\%$. The OLS forecast missed by
$15.30$ percentage points and the carry-forward forecast missed
by $6.70$ percentage points. We repeat
this comparison across all eligible held-out pairs and report
the RMSE for each forecast.\\

Earlier holdings overlap gives lower RMSE than the best
return-based OLS forecast in every quarter for both holdings
measures (Table~\ref{tab:overlap-forecast-earlier-holdings}).
For example, in 2026~Q1 the size-and-industry RMSE on this
sample is $3.63$ percentage points for the carry-forward
forecast and $16.47$ points for the best returns-only forecast.

\begin{table}[H]
\centering
\small
\setlength{\tabcolsep}{4pt}
\begin{tabular}{@{}lcccccc@{}}
\toprule
& \multicolumn{3}{c}{Size and industry} & \multicolumn{3}{c}{Exact stocks} \\
\cmidrule(lr){2-4}\cmidrule(lr){5-7}
& 2025 Q1 & 2025 Q2 & 2026 Q1 & 2025 Q1 & 2025 Q2 & 2026 Q1 \\
\midrule
Held-out pairs & 3,643 & 3,219 & 2,840 & 4,128 & 3,623 & 3,163 \\
\midrule
Earlier holdings carried forward & \textbf{3.26} & \textbf{4.34} & \textbf{3.63} & \textbf{2.39} & \textbf{2.80} & \textbf{2.69} \\
Best returns-only model & 17.84 & 18.28 & 16.47 & 10.48 & 11.18 & 10.81 \\
\bottomrule
\end{tabular}
\caption{OLS and carry-forward forecast RMSE on held-out pairs with usable
earlier and later holdings reports, in percentage points. The best
returns-only model is the one with the lowest RMSE on those same pairs.}
\label{tab:overlap-forecast-earlier-holdings}
\end{table}

%% file: Fund_Portfolio_Roster_Appendix.tex
\section{Fund-family assignments and portfolio roster}
\label{app:fund-roster}

Table~\ref{tab:fund-roster} lists the portfolios in the study
by fund family and sample assignment. Each ticker identifies
the share class selected to represent one portfolio. The
roster gives the full study cohort. Table~\ref{tab:study-timeline}
reports the numbers that satisfy the return and holdings
requirements in each evaluation period.

\begingroup
\footnotesize
\setlength{\tabcolsep}{4pt}
\begin{longtable}{@{}p{0.22\textwidth}rp{0.69\textwidth}@{}}
\toprule
Fund family & Funds & Selected share-class tickers \\
\midrule
\endfirsthead
\toprule
Fund family & Funds & Selected share-class tickers \\
\midrule
\endhead
\bottomrule
\endlastfoot
\multicolumn{3}{@{}l}{\textbf{Development sample (16 families, 148 portfolios)}} \\*
Allspring & 12 & \mbox{EIVAX}, \mbox{EKJAX}, \mbox{EKOAX}, \mbox{EVSAX}, \mbox{EVUAX}, \mbox{SCSAX}, \mbox{STNFX}, \mbox{WFDDX}, \mbox{WFEIX}, \mbox{WFSTX}, \mbox{WGFCX}, \mbox{WOFDX} \\
American Century & 12 & \mbox{ACFOX}, \mbox{AFDIX}, \mbox{ANONX}, \mbox{ASQIX}, \mbox{ASVIX}, \mbox{BEQGX}, \mbox{BIGRX}, \mbox{BULIX}, \mbox{REACX}, \mbox{TWCIX}, \mbox{TWCUX}, \mbox{TWHIX} \\
Ariel & 1 & \mbox{CAAPX} \\
Calvert & 3 & \mbox{CCAFX}, \mbox{CCVAX}, \mbox{CSIEX} \\
DWS & 10 & \mbox{DCUAX}, \mbox{DESRX}, \mbox{KDHAX}, \mbox{KTCIX}, \mbox{RRRAX}, \mbox{SDGAX}, \mbox{SGGAX}, \mbox{SSDIX}, \mbox{SUHAX}, \mbox{SUWAX} \\
Dimensional & 10 & \mbox{DFEOX}, \mbox{DFFVX}, \mbox{DFQTX}, \mbox{DFREX}, \mbox{DFSCX}, \mbox{DFSTX}, \mbox{DFSVX}, \mbox{DFUSX}, \mbox{DFVEX}, \mbox{DURPX} \\
Dodge \& Cox & 1 & \mbox{DODGX} \\
Franklin Templeton & 12 & \mbox{FCEUX}, \mbox{FKDNX}, \mbox{FRDAX}, \mbox{FREEX}, \mbox{FRSGX}, \mbox{FSGRX}, \mbox{FVRMX}, \mbox{PMVAX}, \mbox{PNOPX}, \mbox{PNSAX}, \mbox{POGAX}, \mbox{PSLAX} \\
Hartford & 12 & \mbox{HFMCX}, \mbox{HGHAX}, \mbox{HGOAX}, \mbox{HIASX}, \mbox{HIMCX}, \mbox{HMVAX}, \mbox{HQIAX}, \mbox{HSLAX}, \mbox{HSMAX}, \mbox{HSTAX}, \mbox{SCUVX}, \mbox{SMDVX} \\
Invesco & 12 & \mbox{ACGIX}, \mbox{ACSTX}, \mbox{GGHCX}, \mbox{GTSAX}, \mbox{IARAX}, \mbox{IAUTX}, \mbox{LCEAX}, \mbox{MLPEX}, \mbox{MLPRX}, \mbox{OSPPX}, \mbox{SPMHX}, \mbox{VADCX} \\
JPMorgan & 12 & \mbox{HLIEX}, \mbox{JDESX}, \mbox{JDSCX}, \mbox{JMVSX}, \mbox{JPDEX}, \mbox{JPFAX}, \mbox{JSCSX}, \mbox{JUEAX}, \mbox{SEEGX}, \mbox{VGIIX}, \mbox{VSEIX}, \mbox{VSNGX} \\
Lord Abbett & 12 & \mbox{LAFFX}, \mbox{LAGWX}, \mbox{LAMAX}, \mbox{LAMGX}, \mbox{LAVLX}, \mbox{LCFLX}, \mbox{LDFVX}, \mbox{LFVAX}, \mbox{LGLAX}, \mbox{LMGAX}, \mbox{LRSCX}, \mbox{LVOAX} \\
Neuberger Berman & 9 & \mbox{NBGNX}, \mbox{NBHAX}, \mbox{NBMIX}, \mbox{NBRIX}, \mbox{NBSRX}, \mbox{NGUAX}, \mbox{NMANX}, \mbox{NMUAX}, \mbox{NPRTX} \\
Schwab & 6 & \mbox{LGILX}, \mbox{SWANX}, \mbox{SWDSX}, \mbox{SWHFX}, \mbox{SWLSX}, \mbox{SWSCX} \\
T. Rowe Price & 12 & \mbox{OTCFX}, \mbox{PRDSX}, \mbox{PREFX}, \mbox{PRMTX}, \mbox{PRWAX}, \mbox{RPMGX}, \mbox{TILCX}, \mbox{TPLGX}, \mbox{TQSMX}, \mbox{TRBCX}, \mbox{TRSSX}, \mbox{TRVLX} \\
Victory / USAA & 12 & \mbox{GPAFX}, \mbox{MAIMX}, \mbox{MAISX}, \mbox{MGOAX}, \mbox{MNNAX}, \mbox{RSDGX}, \mbox{RSPFX}, \mbox{SSGSX}, \mbox{USAAX}, \mbox{USISX}, \mbox{USSCX}, \mbox{VETAX}\\
\hline
\newpage
\multicolumn{3}{@{}l}{\textbf{Held-out sample (18 families, 178 portfolios)}} \\*
AB & 12 & \mbox{ABASX}, \mbox{ABVAX}, \mbox{ADGAX}, \mbox{AGRFX}, \mbox{APGAX}, \mbox{AUIAX}, \mbox{AUUYX}, \mbox{CABDX}, \mbox{CHCLX}, \mbox{QUASX}, \mbox{SCAVX}, \mbox{WPSGX} \\
Baron & 10 & \mbox{BARAX}, \mbox{BDFFX}, \mbox{BFGFX}, \mbox{BFTHX}, \mbox{BGRFX}, \mbox{BIOPX}, \mbox{BPTRX}, \mbox{BREFX}, \mbox{BRIFX}, \mbox{BSCFX} \\
BlackRock & 6 & \mbox{BDSIX}, \mbox{CMGIX}, \mbox{CMVIX}, \mbox{PSGIX}, \mbox{SHSSX}, \mbox{STSEX} \\
Columbia & 12 & \mbox{CMUAX}, \mbox{CREAX}, \mbox{CSMIX}, \mbox{CZMSX}, \mbox{CZMVX}, \mbox{INDZX}, \mbox{INUTX}, \mbox{LBSAX}, \mbox{NMIAX}, \mbox{RDLAX}, \mbox{SHGTX}, \mbox{SLMCX} \\
Fidelity & 12 & \mbox{FAGAX}, \mbox{FBCGX}, \mbox{FBSOX}, \mbox{FGKFX}, \mbox{FIFNX}, \mbox{FMFMX}, \mbox{FSBDX}, \mbox{FSELX}, \mbox{FSMVX}, \mbox{FSSFX}, \mbox{FSTCX}, \mbox{FTQGX} \\
Goldman Sachs & 12 & \mbox{GCRIX}, \mbox{GCSIX}, \mbox{GCTIX}, \mbox{GITIX}, \mbox{GREIX}, \mbox{GSATX}, \mbox{GSELX}, \mbox{GSLIX}, \mbox{GSMCX}, \mbox{GSPIX}, \mbox{GSSIX}, \mbox{MMSMX} \\
Janus Henderson & 12 & \mbox{JAAGX}, \mbox{JAENX}, \mbox{JAGIX}, \mbox{JAGRX}, \mbox{JAGTX}, \mbox{JAMRX}, \mbox{JAMVX}, \mbox{JAVTX}, \mbox{JGLTX}, \mbox{JMIVX}, \mbox{JSVAX}, \mbox{JVSAX} \\
MFS & 12 & \mbox{BMSFX}, \mbox{BRSDX}, \mbox{BRUDX}, \mbox{BRWAX}, \mbox{MFEGX}, \mbox{MFRFX}, \mbox{MITTX}, \mbox{MRGAX}, \mbox{MUEAX}, \mbox{MVCAX}, \mbox{NDVAX}, \mbox{OTCAX} \\
Macquarie & 9 & \mbox{DCCAX}, \mbox{DDVAX}, \mbox{DEVLX}, \mbox{DFCIX}, \mbox{DSGDX}, \mbox{FGIPX}, \mbox{FIUSX}, \mbox{FIUTX}, \mbox{FRCEX} \\
Natixis & 4 & \mbox{NEFJX}, \mbox{NEFSX}, \mbox{VNSAX}, \mbox{VNVAX} \\
Nuveen / TIAA & 12 & \mbox{EMGRX}, \mbox{FFEIX}, \mbox{FREAX}, \mbox{FRSLX}, \mbox{FSCAX}, \mbox{NELAX}, \mbox{NSBAX}, \mbox{TIGRX}, \mbox{TIMVX}, \mbox{TLGQX}, \mbox{TLGWX}, \mbox{TPWCX} \\
PGIM & 4 & \mbox{PJEAX}, \mbox{PTMAX}, \mbox{SPRAX}, \mbox{SUVAX} \\
Parnassus & 4 & \mbox{PARMX}, \mbox{PARNX}, \mbox{PARWX}, \mbox{PRBLX} \\
Pioneer & 9 & \mbox{CVFCX}, \mbox{PCGRX}, \mbox{PEQIX}, \mbox{PGOFX}, \mbox{PIGFX}, \mbox{PIMAX}, \mbox{PINDX}, \mbox{PIODX}, \mbox{PIOTX} \\
Principal & 12 & \mbox{CMNWX}, \mbox{PCRSX}, \mbox{PEDGX}, \mbox{PESAX}, \mbox{PHASX}, \mbox{PJARX}, \mbox{PMDAX}, \mbox{PMPRX}, \mbox{PMSBX}, \mbox{PNASX}, \mbox{PRAEX}, \mbox{PSABX} \\
SEI & 12 & \mbox{CAVAX}, \mbox{SCPAX}, \mbox{SECAX}, \mbox{SEHAX}, \mbox{SETAX}, \mbox{SLPAX}, \mbox{SMVIX}, \mbox{SPGIX}, \mbox{SPWIX}, \mbox{STMSX}, \mbox{SVYAX}, \mbox{TMLCX} \\
Vanguard & 12 & \mbox{VASIX}, \mbox{VASVX}, \mbox{VDIGX}, \mbox{VGSTX}, \mbox{VHCOX}, \mbox{VMGRX}, \mbox{VMNFX}, \mbox{VPCCX}, \mbox{VPMCX}, \mbox{VSEQX}, \mbox{VTCLX}, \mbox{VTMSX} \\
Virtus & 12 & \mbox{AZBAX}, \mbox{PCVAX}, \mbox{PKSAX}, \mbox{PNBAX}, \mbox{PSGAX}, \mbox{PSTAX}, \mbox{RMDAX}, \mbox{SAGAX}, \mbox{SASVX}, \mbox{STCIX}, \mbox{SVIIX}, \mbox{VKSAX} \\
\hline
\caption{Development and held-out portfolios by fund family.}
\label{tab:fund-roster}
\end{longtable}
\endgroup

%% file: Appendix_Spline_Ridge_Three_Forecast_Questions.tex
\section{Sensitivity to spline-ridge regression}
\label{app:overlap-spline-ridge}

This appendix repeats the forecast comparisons in
Section~\ref{sec:holdings-overlap-prediction} using quadratic
splines fitted by ridge regression. We use the same scores, holdings
outcomes, historical fitting pairs and three evaluation groups as
in the main analysis. Table~\ref{tab:overlap-forecast-sample-counts}
gives the fund and pair counts for each group.
Table~\ref{tab:overlap-forecast-timeline} gives the return windows
and holdings quarters. The mean and carry-forward benchmarks use
the same forecasts as in the OLS analysis.

\subsection{Fitting and forecasting}
\label{subsec:overlap-spline-method}

The relationship between a score and later overlap can be curved.
For example, raising a score from $0.80$ to $0.90$ can have a different
effect on predicted overlap than raising it from $0.30$ to $0.40$.
We use a quadratic spline with four equally spaced knots for each
input. The knots divide the range of the development scores into
intervals so that the fitted curve can bend across the range. We
place the knots over the range of each development score and
standardise each spline column using its development mean and
standard deviation. The regression adds the fitted contributions
of the individual scores. Beyond the development range, the fitted
contribution of that score stays at the nearest endpoint.\\

Let $\boldsymbol b_{ii't}$ contain the resulting spline columns
for pair $(i,i')$ in quarter $t$. Let $\mathcal D_{\mathrm{fit}}$
be the set of development observations used to fit the regression,
with $n_{\mathrm{fit}}=|\mathcal D_{\mathrm{fit}}|$.
We estimate the intercept $\alpha$ and coefficients
$\boldsymbol\gamma$ by ridge regression,
\begin{equation}
(\widehat\alpha,\widehat{\boldsymbol\gamma})
=
\underset{\alpha,\boldsymbol\gamma}{\arg\min}
\left\{
\frac{1}{n_{\mathrm{fit}}}
\sum_{(i,i',t)\in\mathcal D_{\mathrm{fit}}}
\bigl(H_{ii',t}-\alpha-
      \boldsymbol b_{ii't}^{\top}\boldsymbol\gamma\bigr)^2
+0.01\|\boldsymbol\gamma\|_2^2
\right\}.
\nonumber
\end{equation}
Here $H_{ii',t}$ is the overlap measured in quarter $t$.
The penalty shrinks the spline coefficients towards zero and
leaves the intercept free. We use the same penalty and spline
rule for each model. For any evaluation pair, we use the fitted
regression and limit the prediction to the interval $[0,1]$, giving
\[
\widehat H_{ii',t}
=\min\bigl\{1,\max\{0,\widehat\alpha
    +\boldsymbol b_{ii't}^{\top}\widehat{\boldsymbol\gamma}\}\bigr\}.
\]

\subsection{Forecasts using historical returns}
\label{subsec:overlap-spline-returns}

We fit each spline-ridge regression to the historical development
pairs and use its fitted coefficients for all three evaluations in
Table~\ref{tab:overlap-forecast-sample-counts}. The forecast inputs
are the same scores from Section~\ref{subsec:peer-ranking-results}
that enter the main OLS analysis in Section \ref{sec:holdings-overlap-prediction}.

\paragraph{Same pairs used in fitting.}
For the pairs defined in Section~\ref{subsec:overlap-forecast-development},
adding PM lowers exact-stock RMSE in all three quarters, by
$0.10$ to $0.16$ percentage points. Size-and-industry RMSE
rises by $0.31$ to $0.35$ points in each quarter.
Table~\ref{tab:overlap-spline-development} reports errors by model.

\begin{table}[H]
\centering
\small
\setlength{\tabcolsep}{4pt}
\begin{tabular}{@{}lcccccc@{}}
\toprule
& \multicolumn{3}{c}{Size and industry} & \multicolumn{3}{c}{Exact stocks} \\
\cmidrule(lr){2-4}\cmidrule(lr){5-7}
& 2025 Q1 & 2025 Q2 & 2026 Q1 & 2025 Q1 & 2025 Q2 & 2026 Q1 \\
\midrule
Evaluation pairs & 1,543 & 1,495 & 1,050 & 1,543 & 1,495 & 1,050 \\
\midrule
Development mean & 19.93 & 20.10 & 19.22 & 10.78 & 11.20 & 10.55 \\
Long-only Sharpe only & 16.14 & 16.35 & 14.93 & 9.65 & \textbf{10.09} & 9.09 \\
Return correlation only & 17.72 & 18.13 & 17.00 & 10.14 & 10.59 & 10.23 \\
PM only & \textbf{15.79} & 16.15 & \textbf{14.81} & \textbf{9.64} & 10.12 & 9.12 \\
Conventional returns & 15.79 & \textbf{16.15} & 16.15 & 9.87 & 10.32 & 8.92 \\
Conventional returns $+$ PM & 16.10 & 16.50 & 16.49 & 9.71 & 10.18 & \textbf{8.82} \\
\bottomrule
\end{tabular}
\caption{Spline-ridge forecasts of later holdings overlap for the same fund pairs used to fit the regression.
Values below the pair counts are RMSEs in percentage
points. Bold marks the
lowest RMSE in each column.}
\label{tab:overlap-spline-development}
\end{table}

\paragraph{Other development funds.}
For the pairs defined in Section~\ref{subsec:overlap-forecast-other-development},
adding PM lowers RMSE and MAE for both holdings measures in all
three quarters. In 2026~Q1, size-and-industry RMSE falls by
$0.51$ points and exact-stock RMSE falls by $0.15$ points
(Tables~\ref{tab:overlap-spline-other-development}
and~\ref{tab:overlap-spline-sensitivity}).

\begin{table}[H]
\centering
\small
\setlength{\tabcolsep}{4pt}
\begin{tabular}{@{}lcccccc@{}}
\toprule
& \multicolumn{3}{c}{Size and industry} & \multicolumn{3}{c}{Exact stocks} \\
\cmidrule(lr){2-4}\cmidrule(lr){5-7}
& 2025 Q1 & 2025 Q2 & 2026 Q1 & 2025 Q1 & 2025 Q2 & 2026 Q1 \\
\midrule
Evaluation pairs & 1,652 & 1,668 & 1,617 & 1,747 & 1,696 & 1,681 \\
\midrule
Development mean & 21.03 & 20.94 & 21.76 & 14.26 & 14.18 & 15.40 \\
Long-only Sharpe only & 16.82 & 16.79 & 15.94 & 13.05 & 12.96 & 13.34 \\
Return correlation only & 19.02 & 19.00 & 19.23 & 13.89 & 13.79 & 14.87 \\
PM only & \textbf{16.62} & \textbf{16.57} & \textbf{15.38} & 13.19 & 13.09 & 13.16 \\
Conventional returns & 17.33 & 17.34 & 16.47 & 13.17 & 13.06 & 12.85 \\
Conventional returns $+$ PM & 17.10 & 17.10 & 15.96 & \textbf{13.02} & \textbf{12.91} & \textbf{12.69} \\
\bottomrule
\end{tabular}
\caption{Spline-ridge forecasts of later holdings overlap for pairs of other development funds.
Values below the pair counts are RMSEs in percentage
points. Bold marks the
lowest RMSE in each column.}
\label{tab:overlap-spline-other-development}
\end{table}

\paragraph{Funds from held-out families.}
For the pairs defined in Section~\ref{subsec:overlap-forecast-returns},
adding PM lowers both errors for both holdings measures in the
two 2025 quarters. In 2026~Q1, size-and-industry RMSE rises
from $22.64$ to $23.30$ points. Exact-stock RMSE falls from
$11.53$ to $11.38$ points, while exact-stock MAE rises from
$8.21$ to $8.30$ points
(Tables~\ref{tab:overlap-spline-returns}
and~\ref{tab:overlap-forecast-2026-specification}).
PM alone gives the lowest spline-ridge RMSE for both holdings
measures in the held-out 2026~Q1 evaluation, at $16.82$ points
for size and industry and $10.76$ points for exact stocks.

\begin{table}[H]
\centering
\small
\setlength{\tabcolsep}{4pt}
\begin{tabular}{@{}lcccccc@{}}
\toprule
& \multicolumn{3}{c}{Size and industry} & \multicolumn{3}{c}{Exact stocks} \\
\cmidrule(lr){2-4}\cmidrule(lr){5-7}
& 2025 Q1 & 2025 Q2 & 2026 Q1 & 2025 Q1 & 2025 Q2 & 2026 Q1 \\
\midrule
Evaluation pairs & 3,681 & 3,290 & 2,917 & 4,128 & 3,623 & 3,163 \\
\midrule
Development mean & 20.03 & 20.34 & 20.58 & 11.40 & 12.12 & 12.34 \\
Long-only Sharpe only & 17.66 & 18.19 & 18.06 & 10.72 & 11.48 & 11.36 \\
Return correlation only & 18.12 & 18.56 & 20.34 & 10.50 & 11.23 & 12.52 \\
PM only & \textbf{16.73} & \textbf{17.29} & \textbf{16.82} & 10.32 & 11.10 & \textbf{10.76} \\
Conventional returns & 17.90 & 18.50 & 22.64 & 10.70 & 11.42 & 11.53 \\
Conventional returns $+$ PM & 17.25 & 17.90 & 23.30 & \textbf{10.28} & \textbf{10.98} & 11.38 \\
\bottomrule
\end{tabular}
\caption{Spline-ridge forecasts of later holdings overlap for pairs from held-out families.
Values below the pair counts are RMSEs in percentage
points. Bold marks the
lowest RMSE in each column.}
\label{tab:overlap-spline-returns}
\end{table}

\paragraph{How the results depend on the regression.}
Table~\ref{tab:overlap-forecast-2026-specification} compares
adding PM under OLS and spline-ridge on the same fitting and
evaluation pairs. OLS RMSE and MAE fall in all six comparisons.
Under spline-ridge, both errors fall for other development
funds. For the same fitting pairs, size-and-industry RMSE
rises while MAE falls. For held-out families, adding PM
raises both size-and-industry errors and produces mixed
results for exact stocks.

\begin{table}[H]
\centering
\small
\setlength{\tabcolsep}{5pt}
\begin{tabular}{@{}llrrrr@{}}
\toprule
& & \multicolumn{2}{c}{Change in RMSE} & \multicolumn{2}{c}{Change in MAE} \\
\cmidrule(lr){3-4}\cmidrule(lr){5-6}
Evaluation & Holdings measure & OLS & Spline-ridge & OLS & Spline-ridge \\
\midrule
Same fitting pairs & Size and industry & $-1.15$ & $+0.33$ & $-1.54$ & $-0.28$ \\
 & Exact stocks & $-0.33$ & $-0.10$ & $-0.63$ & $-0.12$ \\
Other development funds & Size and industry & $-2.07$ & $-0.51$ & $-2.44$ & $-0.89$ \\
 & Exact stocks & $-0.39$ & $-0.15$ & $-0.81$ & $-0.12$ \\
Held-out & Size and industry & $-1.37$ & $+0.65$ & $-1.36$ & $+0.29$ \\
 & Exact stocks & $-0.41$ & $-0.15$ & $-0.53$ & $+0.09$ \\
\bottomrule
\end{tabular}
\caption{Change in forecast error after adding PM in 2026~Q1, in
percentage points. Each entry compares the model with PM
against the conventional model fitted by the same method.
Negative values indicate a reduction in error.}
\label{tab:overlap-forecast-2026-specification}
\end{table}
\begin{table}[H]
\centering
\small
\setlength{\tabcolsep}{4pt}
\begin{tabular}{@{}llcrr@{}}
\toprule
Evaluation & Holdings measure & Quarter & $\Delta$RMSE & $\Delta$MAE \\
\midrule
Same fitting pairs & Size and industry & 2025 Q1 & $+0.31$ & $-0.01$ \\
 &  & 2025 Q2 & $+0.35$ & $+0.04$ \\
 &  & 2026 Q1 & $+0.33$ & $-0.28$ \\
 & Exact stocks & 2025 Q1 & $-0.16$ & $-0.48$ \\
 &  & 2025 Q2 & $-0.14$ & $-0.50$ \\
 &  & 2026 Q1 & $-0.10$ & $-0.12$ \\
\midrule
Other development funds & Size and industry & 2025 Q1 & $-0.22$ & $-0.45$ \\
 &  & 2025 Q2 & $-0.24$ & $-0.46$ \\
 &  & 2026 Q1 & $-0.51$ & $-0.89$ \\
 & Exact stocks & 2025 Q1 & $-0.15$ & $-0.24$ \\
 &  & 2025 Q2 & $-0.15$ & $-0.24$ \\
 &  & 2026 Q1 & $-0.15$ & $-0.12$ \\
\midrule
Held-out & Size and industry & 2025 Q1 & $-0.65$ & $-0.63$ \\
 &  & 2025 Q2 & $-0.60$ & $-0.59$ \\
 &  & 2026 Q1 & $+0.65$ & $+0.29$ \\
 & Exact stocks & 2025 Q1 & $-0.42$ & $-0.37$ \\
 &  & 2025 Q2 & $-0.44$ & $-0.40$ \\
 &  & 2026 Q1 & $-0.15$ & $+0.09$ \\
\bottomrule
\end{tabular}
\caption{Changes in forecast error after adding PM to the five
conventional return scores in the spline-ridge regressions.
Values are in percentage points. Negative values indicate lower
forecast error.}
\label{tab:overlap-spline-sensitivity}
\end{table}

\paragraph{Sensitivity to the historical MCMC chains.}
We rebuild the PM similarity scores used to fit the OLS
regressions from one historical chain at a time and keep
the forecast scores fixed. Adding PM reduces RMSE in every
quarter, for both holdings measures and all three evaluation
groups, whichever of the four chains supplies the historical
scores.

\paragraph{Sensitivity to the held-out forecast's fitting families.}
We remove one family at a time from the historical fitting
pairs, refit the regressions, and forecast for the same held-out
pairs. Under spline-ridge, the reductions in both 2025 quarters
and the directions of the 2026 changes hold in every refit.
Under OLS, omitting a fitting family can reverse the held-out
size-and-industry RMSE gains in any of the three quarters.
The exact-stock gains hold in every refit.

\subsection{Forecasts with earlier holdings}
\label{subsec:overlap-spline-earlier-holdings}

Table~\ref{tab:overlap-spline-earlier-holdings} uses the same
held-out pairs as Table~\ref{tab:overlap-forecast-earlier-holdings}.
Carrying forward earlier reported overlap gives a lower RMSE than
the best returns-only spline-ridge forecast in all six comparisons.

\begin{table}[H]
\centering
\small
\setlength{\tabcolsep}{4pt}
\begin{tabular}{@{}lcccccc@{}}
\toprule
& \multicolumn{3}{c}{Size and industry} & \multicolumn{3}{c}{Exact stocks} \\
\cmidrule(lr){2-4}\cmidrule(lr){5-7}
& 2025 Q1 & 2025 Q2 & 2026 Q1 & 2025 Q1 & 2025 Q2 & 2026 Q1 \\
\midrule
Held-out pairs & 3,643 & 3,219 & 2,840 & 4,128 & 3,623 & 3,163 \\
\midrule
Earlier holdings carried forward & \textbf{3.26} & \textbf{4.34} & \textbf{3.63} & \textbf{2.39} & \textbf{2.80} & \textbf{2.69} \\
Best returns-only model & 16.78 & 17.37 & 16.87 & 10.28 & 10.98 & 10.76 \\
\bottomrule
\end{tabular}
\caption{Spline-ridge and carry-forward forecast RMSE on held-out pairs with usable
earlier and later holdings reports, in percentage points. The best
returns-only model is the one with the lowest RMSE on those same pairs.}
\label{tab:overlap-spline-earlier-holdings}
\end{table}

%% file: main.bib
@article{DeValpineEtAl2017,
  author  = {de Valpine, P. and Turek, D. and Paciorek, C. J. and
             Anderson-Bergman, C. and Temple Lang, D. and Bodik, R.},
  title   = {Programming with models: Writing statistical algorithms for
             general model structures with {NIMBLE}},
  journal = {Journal of Computational and Graphical Statistics},
  year    = {2017},
  volume  = {26},
  number  = {2},
  pages   = {403--413},
  doi     = {10.1080/10618600.2016.1172487}
}

@book{NgTianTang2011,
  author    = {Ng, Kai Wang and Tian, Guo-Liang and Tang, Man-Lai},
  title     = {{Dirichlet} and Related Distributions: Theory, Methods and Applications},
  publisher = {Wiley},
  year      = {2011},
  doi       = {10.1002/9781119995784}
}

@article{Sharpe1992,
  author  = {Sharpe, William F.},
  title   = {Asset allocation: Management style and performance measurement},
  journal = {The Journal of Portfolio Management},
  year    = {1992},
  volume  = {18},
  number  = {2},
  pages   = {7--19},
  doi     = {10.3905/jpm.1992.409394}
}

@misc{SEC2022SeriesClass,
  author       = {{U.S. Securities and Exchange Commission}},
  title        = {Investment Company Series and Class Information},
  year         = {2022},
  month        = jun,
  howpublished = {\url{https://www.sec.gov/data-research/sec-markets-data/investment-company-series-class-information}},
  note         = {CSV release dated June 27, 2022}
}

@misc{SECFormNPORT,
  author = {{U.S. Securities and Exchange Commission}},
  title  = {Form {N-PORT} Data Sets},
  year   = {2024},
  url    = {https://www.sec.gov/data-research/sec-markets-data/form-n-port-data-sets}
}

@misc{FamaFrench49Industries,
  author       = {Fama, Eugene F. and French, Kenneth R.},
  title        = {Detail for {49 Industry Portfolios}},
  howpublished = {Kenneth R. French Data Library},
  year         = {n.d.},
  url          = {https://mba.tuck.dartmouth.edu/pages/faculty/ken.french/Data_Library/det_49_ind_port.html}
}

@article{SeriEtAl2025,
  author  = {Seri, Emiliano and Rocci, Roberto and Murphy, Thomas Brendan},
  title   = {Partial membership models for soft clustering of multivariate
             football player performance data},
  journal = {Computational Statistics},
  year    = {2025},
  volume  = {40},
  number  = {8},
  pages   = {4825--4852},
  doi     = {10.1007/s00180-025-01655-w}
}

@misc{YahooFinanceETF,
  author       = {{Yahoo Finance}},
  title        = {Historical Price Data for the 20 Benchmark {ETFs}},
  year         = {n.d.},
  howpublished = {\url{https://finance.yahoo.com/}},
  note         = {Month-end adjusted closing prices, February 2023--August 2025}
}

@article{BrownGoetzmann1997,
  author  = {Brown, Stephen J. and Goetzmann, William N.},
  title   = {Mutual Fund Styles},
  journal = {Journal of Financial Economics},
  year    = {1997},
  volume  = {43},
  number  = {3},
  pages   = {373--399},
  doi     = {10.1016/S0304-405X(96)00898-7}
}

@techreport{AmencCurtisMartellini2003,
  author      = {Amenc, No{\"e}l and Curtis, Susan
                 and Martellini, Lionel},
  title       = {The Alpha and Omega of Hedge Fund
                 Performance Measurement},
  institution = {EDHEC},
  type        = {Working paper},
  year        = {2003},
  note        = {Version dated 27 February 2003},
  url         = {https://www.performance-measurement.org/AmencCurtisMartellini2003.pdf}
}

@article{TerHorstEtAl2004,
  author  = {ter Horst, Jenke R. and Nijman, Theo E.
             and de Roon, Frans A.},
  title   = {Evaluating Style Analysis},
  journal = {Journal of Empirical Finance},
  year    = {2004},
  volume  = {11},
  number  = {1},
  pages   = {29--53},
  doi     = {10.1016/j.jempfin.2002.12.003}
}

@article{ArtigaGonzalezEtAl2024,
  author  = {{Artiga Gonzalez}, Tanja and Dyakov, Teodor
             and Inhoffen, Justus and Wipplinger, Evert},
  title   = {Crowding of International Mutual Funds},
  journal = {Journal of Banking \& Finance},
  year    = {2024},
  volume  = {164},
  pages   = {107202},
  doi     = {10.1016/j.jbankfin.2024.107202}
}

@article{EltonGruberGreen2007,
  author  = {Elton, Edwin J. and Gruber, Martin J. and Green, T. Clifton},
  title   = {The Impact of Mutual Fund Family Membership on Investor Risk},
  journal = {Journal of Financial and Quantitative Analysis},
  year    = {2007},
  volume  = {42},
  number  = {2},
  pages   = {257--277},
  doi     = {10.1017/S0022109000003276}
}

@article{DanielEtAl1997,
  author  = {Daniel, Kent and Grinblatt, Mark and Titman, Sheridan and Wermers, Russ},
  title   = {Measuring Mutual Fund Performance with Characteristic-Based Benchmarks},
  journal = {The Journal of Finance},
  year    = {1997},
  volume  = {52},
  number  = {3},
  pages   = {1035--1058},
  doi     = {10.1111/j.1540-6261.1997.tb02724.x}
}

@article{ChanChenLakonishok2002,
  author  = {Chan, Louis K. C. and Chen, Hsiu-Lang and Lakonishok, Josef},
  title   = {On Mutual Fund Investment Styles},
  journal = {The Review of Financial Studies},
  year    = {2002},
  volume  = {15},
  number  = {5},
  pages   = {1407--1437},
  doi     = {10.1093/rfs/15.5.1407}
}

@article{DiBartolomeoWitkowski1997,
  author  = {DiBartolomeo, Dan and Witkowski, Erik},
  title   = {Mutual Fund Misclassification: Evidence Based on Style Analysis},
  journal = {Financial Analysts Journal},
  year    = {1997},
  volume  = {53},
  number  = {5},
  pages   = {32--43},
  doi     = {10.2469/faj.v53.n5.2115}
}

@article{Sensoy2009,
  author  = {Sensoy, Berk A.},
  title   = {Performance Evaluation and Self-Designated Benchmark Indexes in the Mutual Fund Industry},
  journal = {Journal of Financial Economics},
  year    = {2009},
  volume  = {92},
  number  = {1},
  pages   = {25--39},
  doi     = {10.1016/j.jfineco.2008.02.011}
}

@article{CremersPetajisto2009,
  author  = {Cremers, K. J. Martijn and Petajisto, Antti},
  title   = {How Active Is Your Fund Manager? A New Measure That Predicts Performance},
  journal = {The Review of Financial Studies},
  year    = {2009},
  volume  = {22},
  number  = {9},
  pages   = {3329--3365},
  doi     = {10.1093/rfs/hhp057}
}

@misc{SECFormADVGuide,
  author = {{U.S. Securities and Exchange Commission}},
  title  = {{Form ADV} and Investment Advisers Act Rules: A Small Entity Compliance Guide},
  year   = {n.d.},
  note   = {Amendments to Form ADV Part 1A, Information Regarding Separately Managed Accounts},
  url    = {https://www.sec.gov/divisions/investment/guidance/form-adv-iaa-rules-small-entity-compliance-guide.htm}
}

@misc{EUUCITS2009,
  author = {{European Parliament and Council of the European Union}},
  title  = {Directive 2009/65/EC on Undertakings for Collective Investment in Transferable Securities ({UCITS})},
  year   = {2009},
  note   = {Articles 68--69 and Annex I, Schedule B},
  url    = {https://eur-lex.europa.eu/legal-content/en/ALL/?uri=celex%3A32009L0065}
}

@misc{SEC2019NPORTTiming,
  author = {{U.S. Securities and Exchange Commission}},
  title  = {Amendments to the Timing Requirements for Filing Reports on {Form N-PORT}},
  year   = {2019},
  note   = {Release No. IC-33384, 84 Fed. Reg. 7980},
  url    = {https://www.sec.gov/rules-regulations/2019/02/amendments-timing-requirements-filing-reports-form-n-port}
}

@misc{SEC2025NPORTDelay,
  author = {{U.S. Securities and Exchange Commission}},
  title  = {{Form N-PORT} and {Form N-CEN} Reporting; Guidance on Open-End Fund Liquidity Risk Management Programs; Delay of Effective and Compliance Dates},
  year   = {2025},
  note   = {Release No. IC-35538},
  url    = {https://www.sec.gov/files/rules/final/2025/ic-35538.pdf}
}

@article{KacperczykSialmZheng2008,
  author  = {Kacperczyk, Marcin and Sialm, Clemens and Zheng, Lu},
  title   = {Unobserved Actions of Mutual Funds},
  journal = {The Review of Financial Studies},
  year    = {2008},
  volume  = {21},
  number  = {6},
  pages   = {2379--2416},
  doi     = {10.1093/rfs/hhl041}
}

@article{FungHsieh1997,
  author  = {Fung, William and Hsieh, David A.},
  title   = {Empirical Characteristics of Dynamic Trading Strategies: The Case of Hedge Funds},
  journal = {The Review of Financial Studies},
  year    = {1997},
  volume  = {10},
  number  = {2},
  pages   = {275--302},
  doi     = {10.1093/rfs/10.2.275}
}

@article{Cremers2017,
  author  = {Cremers, K. J. Martijn},
  title   = {{Active Share} and the three pillars of active management:
             Skill, conviction, and opportunity},
  journal = {Financial Analysts Journal},
  year    = {2017},
  volume  = {73},
  number  = {2},
  pages   = {61--79},
  doi     = {10.2469/faj.v73.n2.4}
}

@article{AgarwalEtAl2013,
  author  = {Agarwal, Vikas and Jiang, Wei and Tang, Yuehua
             and Yang, Baozhong},
  title   = {Uncovering hedge fund skill from the portfolio holdings
             they hide},
  journal = {The Journal of Finance},
  year    = {2013},
  volume  = {68},
  number  = {2},
  pages   = {739--783},
  doi     = {10.1111/jofi.12012}
}

@inproceedings{HellerEtAl2008,
  author    = {Heller, Katherine A. and Williamson, Sinead
               and Ghahramani, Zoubin},
  title     = {Statistical models for partial membership},
  booktitle = {Proceedings of the 25th International Conference
               on Machine Learning},
  year      = {2008},
  pages     = {392--399},
  publisher = {ACM},
  doi       = {10.1145/1390156.1390206}
}
